\documentclass{article}

\usepackage[main, final]{neurips_2026}

\usepackage[utf8]{inputenc} %
\usepackage[T1]{fontenc}    %
\usepackage{hyperref}       %
\usepackage{url}            %
\usepackage{booktabs}       %
\usepackage{amsfonts}       %
\usepackage{nicefrac}       %
\usepackage{microtype}      %
\usepackage{xcolor}         %

\usepackage{multirow}
\usepackage{booktabs}
\usepackage{colortbl}
\usepackage{graphicx}
\usepackage{array}
\usepackage{tikz}

\usepackage{amsthm, amsmath, amsfonts, amssymb, bm, mathtools, booktabs}

\usepackage{float} %

\usepackage{caption} %
\usepackage{subcaption} %
\usepackage{nicefrac, graphicx, xcolor, url}

\definecolor{darkpastelgreen}{rgb}{0.01, 0.75, 0.24}

\hypersetup{
  colorlinks=true,
  linkcolor=blue,
  citecolor=darkpastelgreen
}
\usepackage[capitalise]{cleveref}

\hypersetup{colorlinks={true},linkcolor={blue},citecolor=darkpastelgreen}

\usepackage{amsmath,amsfonts,bm}

\def\eqref#1{equation~\ref{#1}}

\def\1{\bm{1}}

\def\rw{{\textnormal{w}}}
\def\rx{{\textnormal{x}}}
\def\ry{{\textnormal{y}}}
\def\rz{{\textnormal{z}}}

\def\vzero{{\bm{0}}}
\def\vone{{\bm{1}}}

\def\ve{{\bm{e}}}

\def\vp{{\bm{p}}}
\def\vq{{\bm{q}}}
\def\vr{{\bm{r}}}

\def\vw{{\bm{w}}}

\def\vx{{\bm{x}}}
\def\vy{{\bm{y}}}
\def\vz{{\bm{z}}}

\def\mP{{\bm{P}}}

\def\mS{{\bm{S}}}

\DeclareMathAlphabet{\mathsfit}{\encodingdefault}{\sfdefault}{m}{sl}
\SetMathAlphabet{\mathsfit}{bold}{\encodingdefault}{\sfdefault}{bx}{n}

\def\gC{{\mathcal{C}}}

\def\gM{{\mathcal{M}}}

\newcommand{\E}{\mathbb{E}}

\newcommand{\R}{\mathbb{R}}

\theoremstyle{plain}
\newtheorem{theorem}{Theorem}[section]
\newtheorem{corollary}[theorem]{Corollary}

\newtheorem{lemma}[theorem]{Lemma}
\newtheorem{proposition}[theorem]{Proposition}

\newtheorem*{question*}{Question}

\theoremstyle{definition}
\newtheorem{definition}[theorem]{Definition}

\newtheorem{assumption}[theorem]{Assumption}

\Crefname{claim}{Claim}{Claim}
\Crefname{conjecture}{Conjecture}{Conjecture}

\crefname{Definition}{Definition}{Definitions}

\crefname{assumption}{Assumption}{Assumptions}
\crefname{figure}{Figure}{Figures}
\Crefname{figure}{Figure}{Figures}

\newcommand{\vrho}{\bm{\rho}}

\newcommand{\vzeta}{\bm{\zeta}}

\title{Speakeasy: Auditing Cheap Signals in Peer Prediction}

\author{
Fang-Yi Yu\thanks{Authors are listed in alphabetical order.}\\
  Department of Computer Science\\
  George Mason University\\
  \texttt{fangyiyu@gmu.edu}
  \And
  Yuang Zhang \\
  Department of Computer Science\\
  George Mason University\\
  \texttt{yzhang78@gmu.edu}
}

\begin{document}

\maketitle

\begin{abstract}
How can we elicit truthful information from strategic agents?  Traditional peer prediction mechanisms incentivize truthful reporting by rewarding stochastic relationships between agents' reports, but may lose their incentive guarantees when agents can submit cheap but correlated signals---such as outputs from different LLMs.

We introduce the \emph{Speakeasy mechanism}, a framework for peer prediction when the principal can also sample these cheap signals. The mechanism augments any peer prediction rule with an audit strategy penalizing reports that are similar to the principal's samples.  We give a polynomial-time algorithm for the optimal audit strategy, so that truthful reporting is a strict Bayes--Nash equilibrium and yields the highest welfare against agents choosing between reporting truthfully and copying a single cheap signal.  We then extend this guarantee to richer misreport strategies that mix multiple cheap signals, showing that Speakeasy can preserve the truthfulness of the base mechanism.

We empirically test the Speakeasy mechanism against classical peer prediction mechanisms on a peer-review dataset of ICLR submissions, with reviews from human reviewers and several LLMs. Several classical mechanisms fail to make truthful reporting a Bayes--Nash equilibrium once LLMs are available, while Speakeasy restores it for all of them. We further examine EXP3 and LLM agents. We find that even under a strongly truthful audit, EXP3 learners can coordinate on truth-telling, and that LLM behavior depends on the model.

\end{abstract}

\section{Introduction}

The training and evaluation of modern machine learning depend, more than ever, on elicited judgment. Frontier language models are aligned through preference data collected from human raters under the banner of RLHF~\citep{ouyang2022training}. Moreover, academic peer review and code reviews rely on effortful human evaluation, at scales of $10^4$ to $10^7$ submissions a year. The reliability of this data underwrites the integrity of all three, and it is increasingly hard to defend.

How can we elicit truthful information from agents without verification? The peer prediction literature, starting with~\citet{prelec2004bayesian,miller2005eliciting}, gives an elegant answer: score each agent by the stochastic relationship between her report and a peer's --- agreement, or mutual information --- so that truth-telling is optimal under standard solution concepts (Bayes--Nash equilibrium, informed truthfulness, dominant truthfulness)~\citep{2016arXiv160303151S, kong2019information, kong2020dominantly}. However, the shirking threat has shifted. Classical mechanisms model shirking as uninformative reports --- a constant guess or a random draw --- that earn nothing against a careful peer. Today's cheap deviation, now widely documented in MTurk crowdsourcing~\citep{veselovsky2023artificial}, ML conference reviewing~\citep{liang2024monitoring}, and open-source software development~\citep{tufano2024unveiling}, is different: an LLM report --- seconds of API time --- is correlated with the truthful signal and even more correlated with other LLMs (as shown in~\cref{fig:score-agree,fig:all_score_pp,tab:static-tolerances}), and that correlation is exactly what classical peer prediction rewards, breaking existing truthfulness guarantees.

We introduce the \emph{Speakeasy mechanism}: a framework that adds auditing to any pairwise scoring function $S$ --- whether a similarity score, a peer prediction mechanism, or an AI-output detector --- using the principal's cheap signals. Specifically, for a base scoring function $S$ and an audit distribution $\vr$ over cheap sources, Speakeasy pays an agent (Definition~\ref{def:wrapper})
\[
S_{\vr}(\hat{x}, \hat{y}, \vz) = S(\hat{x}, \hat{y}) - \E_{k \sim \vr}\bigl[S(\hat{x}, z_k)\bigr],
\]
the base score on her report $\hat{x}$ and a peer's $\hat{y}$, minus an audit penalty that punishes similarity to the principal's cheap samples $\vz$.

\paragraph{Our contribution.}
We show in~\cref{sec:wrapper} that the truthfulness guarantees $S$ enjoys in the cheap-signal-free setting (Bayes--Nash, informed truthful) can be preserved. In \cref{sec:eq} we give a polynomial-time algorithm for the optimal audit $\vr^*$ that maximizes the mechanism's \emph{tolerance} --- the largest truth cost $\lambda$ at which the audit remains strongly truthful --- and show in \cref{sec:dynamics} that agents converge to truth-telling under standard log-linear learning.
Empirically, we test our mechanisms on the peer-review dataset of~\citet{zhang2025evaluatingllmcorruptedcrowdsourcingdata} and the HANS benchmark of~\citet{mccoy-etal-2019-right}.  In~\cref{sec:comparison-mechanisms} we find that classical CA, Shannon mutual information, and DMI all admit cheap LLM deviations that strictly beat truth-telling on peer review.  The Speakeasy audit reverses this (\cref{tab:static-tolerances}).
In one strongly truthful peer-review setting, the two EXP3 agents chose truth together in fewer than $1\%$ of rounds on average (\cref{fig:exp3-effort-cost}). We also test LLM agents, and their behavior depends on the model: under the same fixed audit, a Gemini--Gemini pair reports truthfully in nearly every round, whereas a GPT--GPT pair settles on a shared cheap source (\cref{tab:llm-fixed-two-datasets}).

\subsection{Related work}
Peer prediction has historically been studied along two axes: whether verification of agent reports is possible, and what kind of reports the mechanism elicits.  Our work sits between these classical settings: the principal cannot observe the high-quality signal but holds correlated cheap signals, which serve as both a cheap deviation for agents and a partial audit for the principal.

\paragraph{Peer prediction without verification.}
\citet{miller2005eliciting} introduce the first single-task mechanism that makes truth-telling a strict Bayes--Nash equilibrium, requiring full knowledge of the common prior.  Bayesian truth serum (BTS)~\citep{prelec2004bayesian} removes the prior assumption but elicits complicated reports (signals together with beliefs over peer reports).  A long line of relaxations~\citep{radanovic2013robust,radanovic2014incentives,witkowski2012peer,witkowski_aaai12,zhang2014elicitability,baillon2017bayesian,schoenebeck2023two,kong2016equilibrium} retains belief-style reports.  The multi-task setting~\citep{dasgupta2013crowdsourced} elicits only signals across batches of i.i.d.\ tasks, with extensions to multiple-choice questions~\citep{kong2020dominantly,kong2019information,2016arXiv160303151S}, predictions~\citep{liu2023surrogate}, comparisons~\citep{chen2024carrot,chen2026informationelicitationordinalagreement}, and continuous values~\citep{schoenebeck2020learning}.  Several works consider the quality of these scores in terms of robustness, effort, and learning~\citep{schoenebeck2021information,burrell2021measurement,DBLP:journals/corr/abs-2106-03176,feng2022peer}.  See~\citet{faltings2022game} for a survey.

Our Speakeasy wrapper is mechanism-agnostic: it composes with any scoring rule $S$ (CA~\citep{2016arXiv160303151S}, DMI~\citep{kong2020dominantly}, $\phi$-mutual information~\citep{kong2019information}), inheriting the base mechanism's incentive properties on the peer-reward side while adding source-selection deterrence on the audit side.

\paragraph{Cheap signals and LLM-contaminated reports.}
The threat model---agents coordinating on low-cost signals to bypass effort---was studied by~\citet{gao2019incentivizing}, who show that agreement-based peer prediction breaks whenever agents can coordinate on low-cost item-level signals (e.g., text labels or images).  The closest prior work in our setting is the CAZ mechanism of~\citet{zhang2025evaluatingllmcorruptedcrowdsourcingdata}.  Using the idea of conditional information~\citep{kong2018water,lu2024eliciting}, the CAZ mechanism augments the CA mechanism~\citep{2016arXiv160303151S} with a principal-held cheap signal $\rz$ and scores agreement conditioned on $\rz$.  Our empirical results show that the Speakeasy mechanism complements theirs while providing better incentives (\cref{tab:static-tolerances}).  In a parallel LLM-era line, \citet{qiu2026truthfulnessdespiteweaksupervision} use peer prediction as a scalable-oversight signal for evaluating and training LLMs, and \citet{chen2025incentivizing} (PEG) align an LLM generator against multiple LLM discriminators with a determinant-based score.

\paragraph{Mechanism design with verification.}
When the principal can verify reports, one can spot-check directly~\citep{gao2019incentivizing,frangias2023algorithmic} or evaluate reports by their downstream effect on a learned model~\citep{abernethy2011collaborative,karimireddy2022mechanisms}; proper scoring rules~\citep{gneiting2007strictly,osband1985providing,lambert2008eliciting,frongillo2015vector} provide verification for probabilistic forecasts. \citet{liu2023surrogate} propose surrogate scoring rules, which use a noisy proxy to simulate a proper scoring rule. Speakeasy instead uses similarity to the cheap signal as an audit penalty, not as a substitute for ground truth.

\section{Cheap signals, scores, and audits}\label{sec:pre}
We formalize a model with two agents, Alice and Bob, and a principal. The agents choose which sources to query and how to report, while the principal, who observes only the cheap sources, designs an audit on top of a fixed base scoring function.

\paragraph{Sources and signals.}
A principal interacts with two agents, Alice and Bob, whose reports lie in a signal space $\Omega$.  There are $d+1$ \emph{signal sources} indexed by $\gM = \{0,1,\dots,d\}$: source~$0$ produces a \emph{high-quality signal}, while the \emph{cheap sources} $\gC := \{1,\dots,d\}$ (e.g., LLM outputs) are low quality.   We let $\lambda \ge 0$ denote the additional cost of querying source~$0$ relative to any cheap source.
Alice can query any source and obtain a signal from $\rx_0,\rx_1,\dots,\rx_d$.   Bob obtains one of $\ry_0,\ry_1,\dots,\ry_d$.  The principal, however, can access only the cheap signals $\rz_1,\dots,\rz_d$, but not the high-quality signal.  We assume the signals' joint distribution depends only on which source each signal comes from, not on who receives it: swapping $\rx_i$ and $\ry_i$ for any $i \in \gM$, or $\ry_k$ and $\rz_k$ for any $k \in \gC$, leaves it
unchanged.

A \emph{strategy} $\sigma$ specifies which sources to query and how to report from them.  Alice and Bob's strategies $\sigma_A, \sigma_B$ output reports $\hat{x} = \sigma_A(\rx_0,\dots,\rx_d)$ and $\hat{y} = \sigma_B(\ry_0,\dots,\ry_d)$.  Let $c(\sigma) \in [0,1]$ be the probability that $\sigma$ queries source~$0$, incurring expected truth cost $\lambda c(\sigma)$.  The \emph{truth-telling} strategies $\tau_A, \tau_B$ with $\hat{x} = \rx_0$ and $\hat{y} = \ry_0$ have $c(\tau_A)=c(\tau_B)=1$.
Concrete strategy classes (source-selection, lazy, general) appear in \cref{sec:speakeasy,sec:wrapper} as needed.

\paragraph{The score function and matrix.}
Fix a scoring function $S:\Omega^2\to\mathbb R$. By this symmetry, we can define the expected-score matrix
\[
\mS(i,j):=\mathbb E[S(\rx_i,\ry_j)],\qquad i,j\in\gM.
\]
We assume that $\mS$ is symmetric and positive semidefinite (PSD) and that
$\mathbb E[S(\rw,\rw')]\geq0$ for every pair of report random variables.\footnote{For example, PSD holds when $\rx$ and $\ry$ are i.i.d.\ given a latent state and $S(x,y) = \langle \varphi(x),\varphi(y)\rangle$ for some embedding $\varphi$. Agreement is the case where $\varphi$ is one-hot, so $S(x,y) = \vone[x=y]$.}
\begin{figure}[t]
\centering

\hspace*{0.035\linewidth}%
\begin{minipage}[b]{0.47\linewidth}
  \centering\small\bfseries Peer review
\end{minipage}\hfill
\begin{minipage}[b]{0.47\linewidth}
  \centering\small\bfseries HANS
\end{minipage}
\par

\begin{minipage}[c]{0.035\linewidth}
  \centering
  \rotatebox{90}{\small Scores}
\end{minipage}%
\begin{minipage}[c]{0.47\linewidth}
  \centering
  \includegraphics[width=\linewidth]{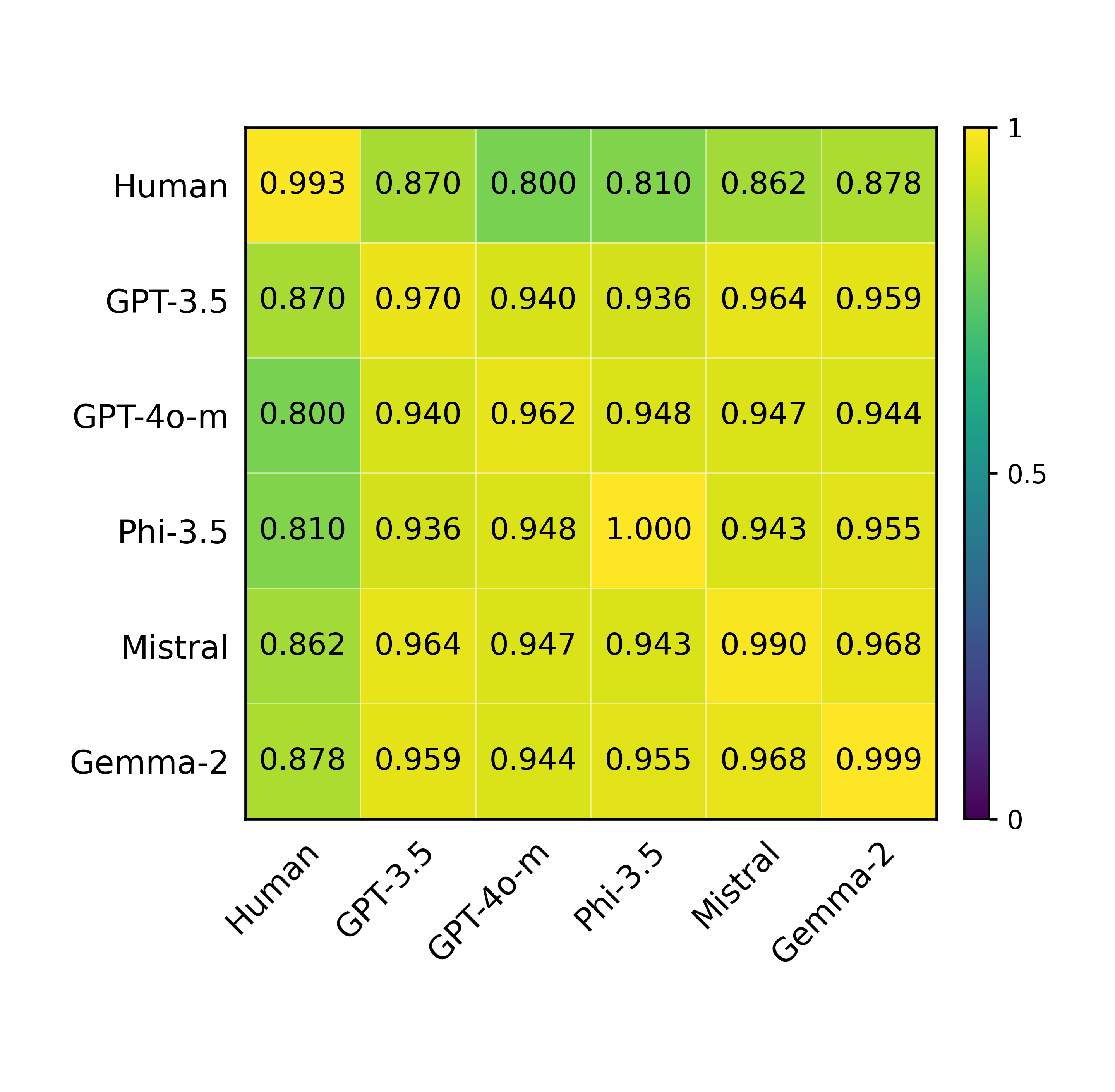}
\end{minipage}\hfill
\begin{minipage}[c]{0.47\linewidth}
  \centering
  \includegraphics[width=\linewidth]{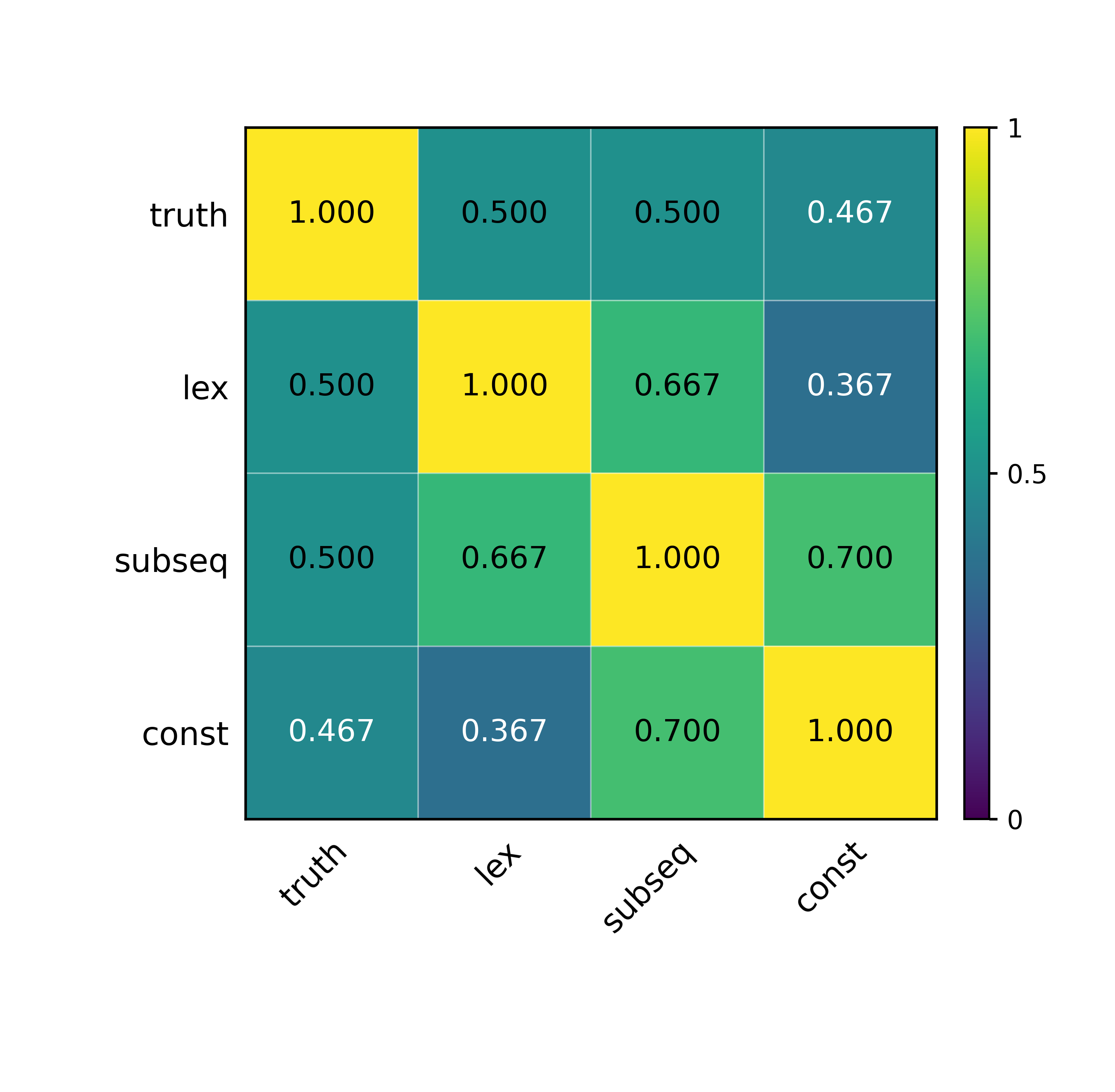}
\end{minipage}
\par

\begin{minipage}[c]{0.035\linewidth}
  \centering
  \rotatebox{90}{\small Payments}
\end{minipage}%
\begin{minipage}[c]{0.47\linewidth}
  \centering
  \includegraphics[width=\linewidth]{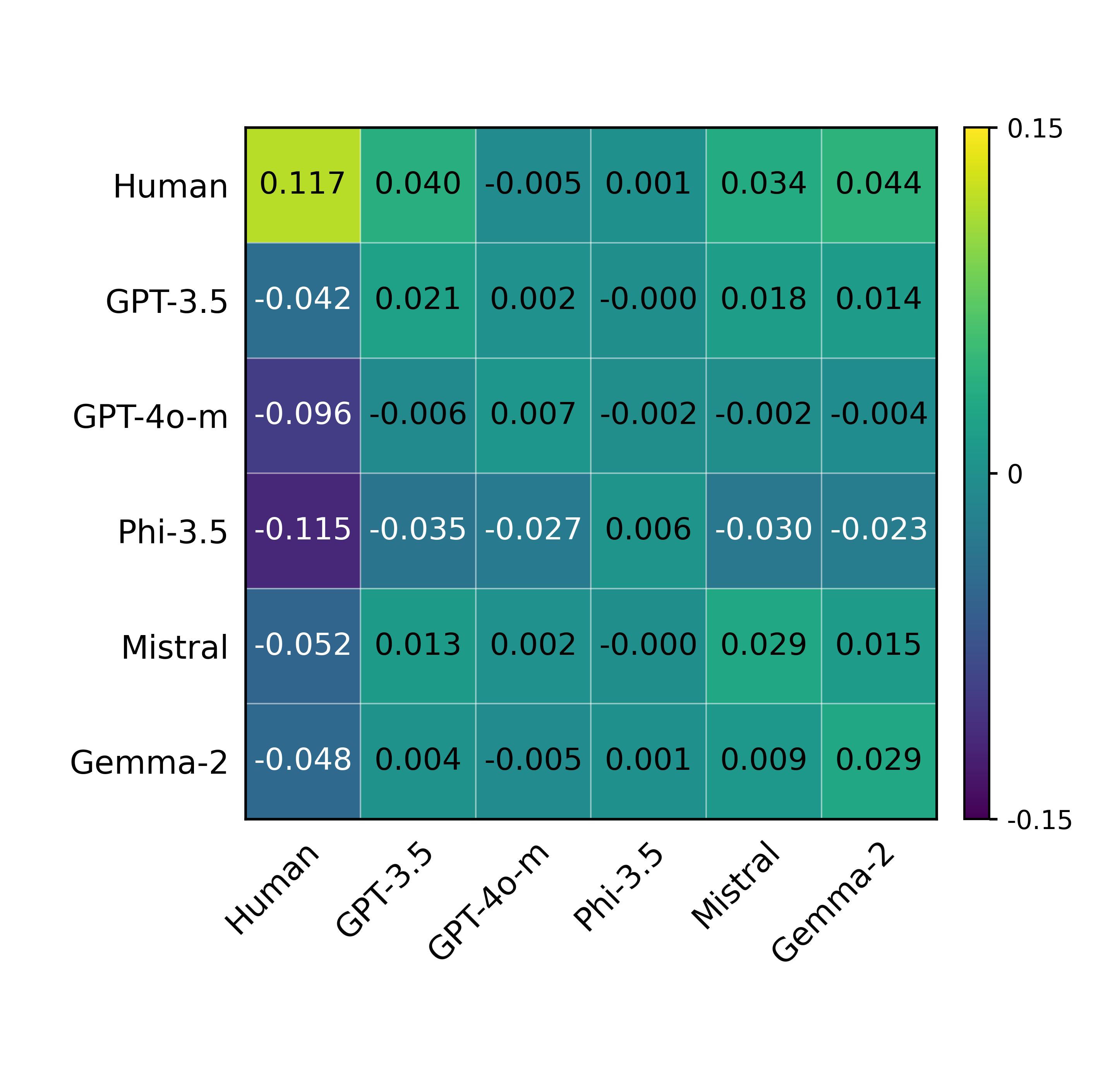}
\end{minipage}\hfill
\begin{minipage}[c]{0.47\linewidth}
  \centering
  \includegraphics[width=\linewidth]{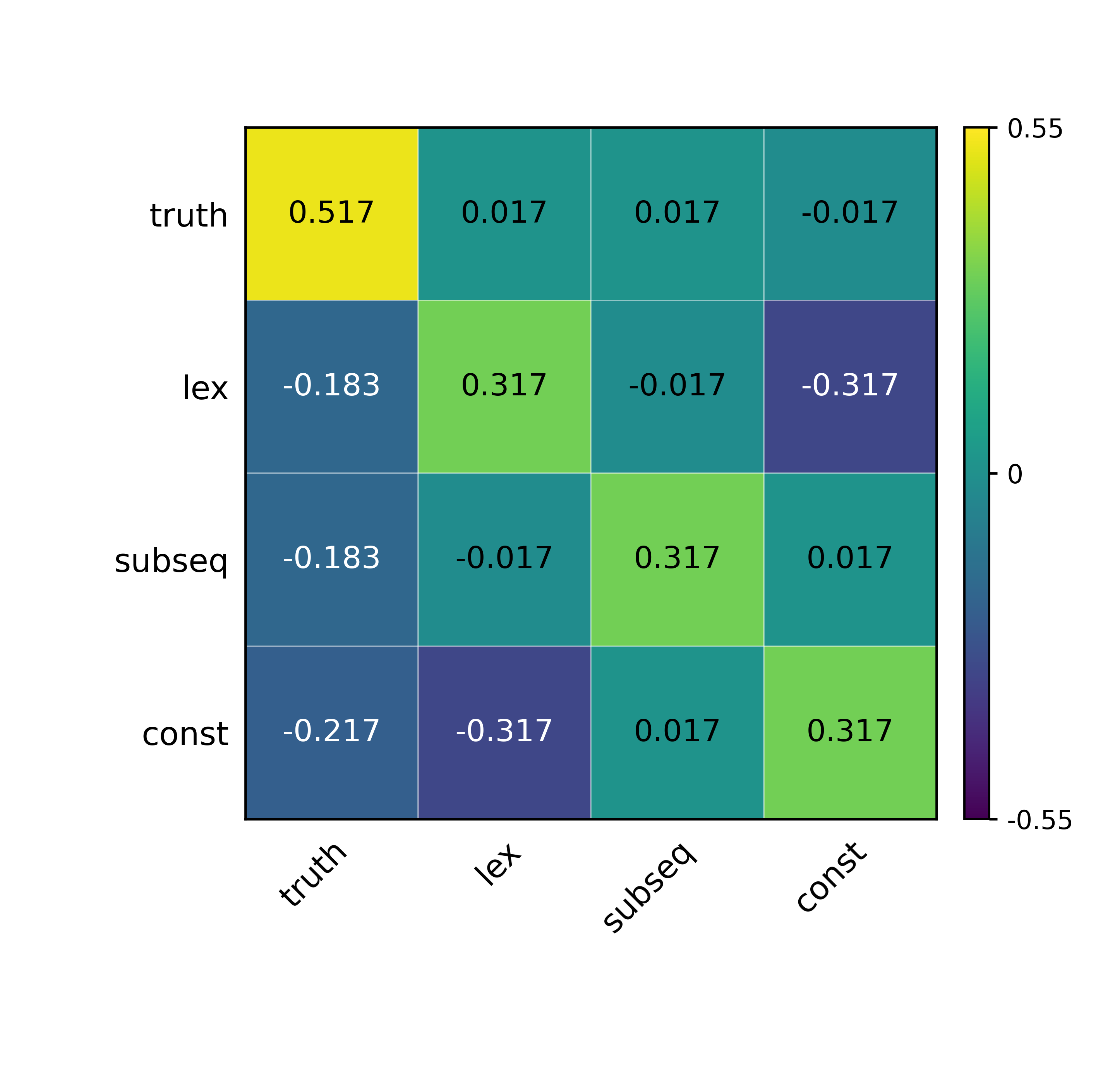}
\end{minipage}
\par

\caption{Agreement score matrices and induced payments in the EXP3 and LLM
experiments on the ICLR peer-review dataset~\citep{zhang2025evaluatingllmcorruptedcrowdsourcingdata}
(left column) and the HANS benchmark~\citep{mccoy-etal-2019-right} (right column).  See~\cref{sec:experiments} for more details.
The top row shows the score matrices normalized by the largest entry.
The bottom row shows Alice's expected payment matrices $\mP_A$
from~\cref{eq:pay} without effort
costs, under the optimal audits
$\vr_{\mathrm{PR}}^*\simeq(0,0.1714,0.8286,0,0)$ and
$\vr_{\mathrm{HANS}}^*=(0.5,0,0.5)$, respectively.  Rows index Alice's source, and columns index Bob's.  We note that in both datasets, joint truthful reporting yields the highest expected payment for each agent (strongly truthful).}
\label{fig:score-agree}
\end{figure}

\section{Speakeasy game}\label{sec:speakeasy}

We study the \emph{Speakeasy game}, in which each agent's strategy $\sigma$
reports the signal of a single source without modification
and the principal uses $S$ to reward peer agreement and audit against cheap signals.

\begin{definition}[Speakeasy game]\label{def:game}
Given truth cost $\lambda$ and a score function $S$ with expected score matrix $\mS$, the \emph{Speakeasy game} proceeds as follows:
\begin{enumerate}
    \item \textbf{Principal commits.}  The principal announces an audit strategy $\vr\in\Delta_\gC$, a distribution over cheap sources $\gC$.
    \item \textbf{Agents act.}  Alice and Bob simultaneously choose $\vp,\vq\in\Delta_\gM$, sample $i\sim\vp$ and $j\sim\vq$, and report $\hat{x}=\rx_i$, $\hat{y}=\ry_j$.  The principal samples an audit index $k\sim\vr$.
    \item \textbf{Payoffs.}  Given the realized $i,j,k$, the agent payoffs are
    \begin{align*}
        U^\lambda_A(i,j;k)=&\mS(i,j)-\mS(i,k)-\lambda\vone[i=0]\text{, and }\\
U^\lambda_B(i,j;k)=&\mS(i,j)-\mS(j,k)-\lambda\vone[j=0].
    \end{align*}
\end{enumerate}
\end{definition}

The peer term $\mS(i,j)$ rewards similarity to the peer, the audit term penalizes similarity to the principal's cheap sample, and $\lambda$ is the cost of querying source~$0$.  We extend utilities bilinearly to mixed profiles: $U_A^\lambda(\vp,\vq;\vr) := \sum_{i,j,k} p_i q_j r_k U_A^\lambda(i,j;k)$, with $U_B^\lambda$ symmetric.

For a fixed audit $\vr$, Alice's expected payment before effort cost is
\begin{equation}\label{eq:pay}
    \mP_A(i,j;\vr)=\mS(i,j)-\mS(i,\vr).
\end{equation}   Bob's payment matrix is its transpose.  Column~0 determines unilateral deviations against
a truthful peer.  See \cref{fig:score-agree} and additional examples in~Appendix~\ref{app:mechanisms}.

Given a fixed audit $\vr$, a profile $(\vp,\vq)$ is a \emph{Bayes--Nash equilibrium (BNE)} of the agents' subgame if no unilateral deviation is profitable: \[U_A^\lambda(\vp,\vq;\vr)\ge U_A^\lambda(\vp',\vq;\vr)\text{ and }U_B^\lambda(\vp,\vq;\vr)\ge U_B^\lambda(\vp,\vq';\vr)\text{  for all }\vp',\vq'\in\Delta_\gM.\]  The BNE is \emph{strict} if both inequalities are strict for all $\vp'\neq\vp$ and $\vq'\neq\vq$.  The \emph{agent welfare} is \[W^\lambda(\vp,\vq;\vr):=U^\lambda_A(\vp,\vq;\vr)+U^\lambda_B(\vp,\vq;\vr),\] which is the difference between total reward and cost.

\paragraph{The principal's design problem.}
How should the principal choose $\vr$ to make truthful reporting worthwhile despite its cost?

\begin{definition}
Fix a truth cost $\lambda$ and $\mS$.  An audit strategy $\vr\in\Delta_\gC$ is
\begin{enumerate}
    \item \emph{truthful} if $(\ve_0,\ve_0)$ is a strict BNE of the agents' subgame where $\ve_0 = (1,0,\dots,0)$ is the first standard basis vector.
    \item \emph{welfare-dominant} if $W^\lambda(\ve_0,\ve_0;\vr)>0$ and $W^\lambda(\ve_0,\ve_0;\vr)>W^\lambda(\vp,\vq;\vr)$ for all $(\vp,\vq)\neq(\ve_0,\ve_0)$.
    \item \emph{strongly truthful} if it is both truthful and welfare-dominant.
\end{enumerate}
\end{definition}

The optimal audit $\vr^*$ remains strongly truthful across the widest range of costs.  We address two questions about the Speakeasy game.
In \cref{sec:eq}, we ask when truth-telling provides the best incentives.  \Cref{sec:dynamics} asks how agents learn to tell the truth.

\subsection{Strong truthfulness and the optimal audit}\label{sec:eq}

For any audit strategy $\vr\in\Delta_{\gC}$, define the \emph{incentive} and \emph{welfare tolerances}
\begin{align}
    \lambda_{ic}(\vr) &:= \min_{i\in\gC}\bigl[\mS(0,0)-\mS(0,\vr)-\mS(i,0)+\mS(i,\vr)\bigr],\label{eq:lambda1}\\
    \lambda_{wel}(\vr) &:= \min_{i\in\gC}\bigl[\mS(0,0)-\mS(0,\vr)-\mS(i,i)+\mS(i,\vr)\bigr],\label{eq:lambda2}
\end{align}
and the \emph{strongly-truthful tolerance} $\lambda_{st}(\vr) := \min\{\lambda_{ic}(\vr),\lambda_{wel}(\vr)\}$.

The following lemma justifies the names. $\lambda_{ic}(\vr)$, $\lambda_{wel}(\vr)$, and $\lambda_{st}(\vr)$ are the largest truth costs at which $\vr$ is truthful, welfare-dominant, and strongly truthful, respectively.
\begin{lemma}[Fixed-audit]\label{thm:fixed-audit}
Given any symmetric and PSD $\mS$, and any audit strategy
$\vr\in\Delta_{\gC}$, $(\ve_0,\ve_0)$ is a strict BNE if and only if $\lambda<\lambda_{ic}(\vr)$, and welfare-dominates every other mixed profile if and only if $\lambda<\lambda_{wel}(\vr)$.   Moreover, $W^\lambda(\ve_0,\ve_0;\vr)>0$ when \(\lambda<\lambda_{wel}(\vr).\)
\end{lemma}

Optimizing $\lambda_{st}$ over audits yields the three regimes of \cref{thm:three-regimes}: at small $\lambda$ every audit is strongly truthful, the set of strongly truthful audits shrinks as $\lambda$ rises, and eventually empties.

\begin{theorem}\label{thm:three-regimes}
For any PSD $\mS$, let $\lambda^*_{st} := \max_{\vr\in\Delta_\gC}\lambda_{st}(\vr)$.  The Speakeasy game in~Definition~\ref{def:game} satisfies:
\begin{enumerate}
    \item if $\lambda < \min_{\vr\in\Delta_\gC}\lambda_{st}(\vr)$, every audit strategy is strongly truthful;
    \item if $\min_{\vr\in\Delta_\gC}\lambda_{st}(\vr) \le \lambda < \lambda^*_{st}$, some audit strategies are strongly truthful;
    \item if $\lambda \ge \lambda^*_{st}$, no audit strategy is strongly truthful.
\end{enumerate}
Moreover, an optimal audit $\vr^*\in\arg\max_{\vr\in\Delta_{\gC}}\lambda_{st}(\vr)$ is strongly truthful at every $\lambda<\lambda^*_{st}$ and can be computed in polynomial time.
\end{theorem}

Note that in the peer-review Agreement game in
\cref{fig:score-agree}, with cost $\lambda_{st}(\vr_{\mathrm{PR}}^*)=0.0883$, the Speakeasy game is strongly truthful but becomes only truthful when cost $\lambda_{ic}(\vr_{\mathrm{PR}}^*)=0.1595$. Besides $\lambda_{st}^*$, we also define $\lambda^*_{ic} := \max_{\vr\in\Delta_\gC}\lambda_{ic}(\vr)$.  The results in~\cref{sec:exp3-cost,sec:dynamics} motivate studying conditions beyond truthfulness that favor selection of the truthful equilibrium.

We can extend~Lemma~\ref{thm:fixed-audit} to the no-audit setting by setting $\vr=\vzero$ in~\cref{eq:lambda1,eq:lambda2},
\begin{equation}\label{eq:base_lambda}
    \lambda^{\text{base}}_{ic} := \min_{i\in\gC}\bigl[\mS(0,0)-\mS(i,0)\bigr], \qquad
    \lambda^{\text{base}}_{st} := \min\Bigl\{\lambda^{\text{base}}_{ic},\; \min_{i\in\gC}[\mS(0,0)-\mS(i,i)]\Bigr\}.
\end{equation}

\begin{corollary}[No-audit baseline]\label{cor:no-audit}
Under the assumptions of~\cref{thm:three-regimes} without audit ($\vr=\vzero$), the Speakeasy game is truthful if and only if $\lambda<\lambda^{\text{base}}_{ic}$, and strongly truthful if and only if $\lambda<\lambda^{\text{base}}_{st}$.
\end{corollary}

\Cref{thm:three-regimes} assumes access to the expected score matrix~$\mS$, which in practice is unknown and must be estimated.  Suppose the principal observes $m$ i.i.d.\ tasks, each producing the full signal profile $(x_{t,0},\dots,x_{t,d},y_{t,0},\dots,y_{t,d})_{t\le m}$, and forms the plug-in estimator $\bar\mS(i,j) := \frac{1}{m}\sum_{t=1}^m S(x_{t,i},y_{t,j})$ for all $i,j\in\gM
$.  The plug-in audit strategy $\bar{\vr} \in \arg\max_{\vr\in\Delta_\gC}\lambda_{st}(\vr;\bar\mS)$
is approximately optimal.

\begin{proposition}[Sample complexity]\label{prop:sample-complexity}
Suppose $S$ is bounded in $[0,B]$ and $\gC := \{1,\dots,d\}$.  For every $\varepsilon,\delta\in(0,1)$, if $m \geq \frac{32 B^2}{\varepsilon^2}\log\frac{2(d+1)^2}{\delta}$,
then with probability at least $1-\delta$, the plug-in audit $\bar{\vr}$ satisfies $\lambda_{st}(\bar{\vr};\mS) \geq \lambda_{st}^*(\mS) - \varepsilon$.
\end{proposition}

Although the proof is standard, the logarithmic dependence on $d$ is particularly useful when the collection of cheap sources is large.  Agents may coordinate on superficial task features, such as document
length or the color of an image's top-left
pixel~\citep{2016arXiv160303151S}.

\subsection{Equilibrium selection via learning dynamics}\label{sec:dynamics}

\Cref{sec:eq} showed that truth-telling is strongly truthful whenever $\lambda<\lambda_{st}(\vr)$.  We now ask whether learning agents find it.  Under \emph{log-linear learning}~\citep{blume1993statistical,marden2012revisiting} --- a noisy best-response dynamics whose update is the quantal response choice~\citep{mckelvey1995quantal} --- Alice and Bob's joint play converges to truth-telling.

Fix an audit $\vr\in\Delta_\gC$ and inverse temperature $\beta>0$.  The state at round $t$ is a joint pure profile $(i_t,j_t)\in\gM\times\gM$, with $(i_0,j_0)$ drawn from an arbitrary initial distribution $\nu$.  At each round one agent is chosen uniformly at random to resample its action, and the other holds.  If Alice is chosen, she draws $i_{t+1}\sim\mu^A_\beta(\cdot\mid j_t)$ where
\begin{equation}\label{eq:loglinear-update}
\mu^A_\beta(a\mid j) := \frac{\exp(\beta U^\lambda_A(a,j;\vr))}{\sum_{a'\in\gM}\exp(\beta U^\lambda_A(a',j;\vr))},
\end{equation}
and $j_{t+1}=j_t$. Bob's update is symmetric.  The temperature $\beta$ interpolates between uniform play ($\beta\to 0$) and exact best response ($\beta\to\infty$).

\begin{theorem}\label{thm:loglinear-convergence}
Fix $\mS$, $\lambda$, $\vr$, and define $\Phi_\lambda(i,j;\vr) := \mS(i,j) - \mS(i,\vr) - \mS(j,\vr) - \lambda\vone[i=0] - \lambda\vone[j=0]$.  The log-linear dynamics~\cref{eq:loglinear-update} form a reversible Markov chain with unique stationary distribution $\pi_\beta(i,j)\propto\exp\bigl(\beta\,\Phi_\lambda(i,j;\vr)\bigr)$.  Let $\delta_\Phi := \min_{(i,j)\neq(0,0)}\bigl[\Phi_\lambda(0,0;\vr) - \Phi_\lambda(i,j;\vr)\bigr]$.  If $\delta_\Phi>0$, then for any $\nu$ and $T$,
\[
\frac{1}{T}\sum_{t=1}^T\Pr[(i_t,j_t)=(0,0)] \ge 1 - (d+1)^2 e^{-\delta_\Phi\beta} - \frac{C(\beta,d)}{T},
\]
where $C(\beta,d)$ depends only on $\beta$, $d$, and $\mS$.  Letting $T\to\infty$ and then $\beta\to\infty$, the truth-telling frequency converges to one.  Finally, $\delta_\Phi>0$ only if $\lambda_{ic}(\vr)>\lambda$.
\end{theorem}
In~\cref{tab:potential_gap}, we show $\delta_\Phi>0$  in both datasets. The following lemma relates the potential-gap condition to our incentive guarantees:
truthfulness is necessary, and strong truthfulness is sufficient under an additional condition on the diagonal scores.

\begin{lemma}[Structural condition for $\delta_\Phi>0$]\label{lem:potential_gap}
Suppose $\mS\succeq 0$ and $\mS(i,i)\ge \mS(0,0)$ for every $i\in\gC$.
Then for every audit $\vr\in\Delta_\gC$, $\lambda_{st}(\vr)=\lambda_{wel}(\vr)$,
and whenever $\lambda<\lambda_{st}(\vr)$,
\[
  \delta_\Phi
  := \min_{(i,j)\neq(0,0)}
     \bigl[\Phi_\lambda(\ve_0,\ve_0;\vr)-\Phi_\lambda(\ve_i,\ve_j;\vr)\bigr]
  > 0.
\]Moreover, if $\delta_\Phi>0$, $\lambda_{ic}(\vr)>\lambda$.
\end{lemma}

\section{Speakeasy mechanisms: beyond copying a single source}\label{sec:wrapper}

The Speakeasy game of \cref{sec:speakeasy} restricts agents to source-selection strategies.  We generalize $S$ to general peer prediction mechanisms and introduce the \emph{Speakeasy mechanism}, which preserves the base mechanism's truthfulness guarantees against broader strategy classes.

\subsection{Strategy classes and the Speakeasy mechanism}

A \emph{peer prediction mechanism} is a scoring function $S:\Omega^2\to\R$ that pays score $S(\hat{x},\hat{y})$ when an agent reports $\hat{x}$ and the peer reports $\hat{y}$.  Canonical examples include CA~\citep{2016arXiv160303151S}, DMI~\citep{kong2020dominantly}, and $\phi$-mutual information~\citep{kong2019information}.  See~Appendix~\ref{app:mechanisms} for formal definitions.

These mechanisms are designed for a \emph{base setting} without cheap signals: Alice and Bob each observe a high-quality signal $\rx_0,\ry_0\in\Omega$.  The setting of~\cref{sec:pre} is a \emph{lifted} version with $d$ additional cheap-signal sources that the principal also observes.  The lifting admits richer deviations, which we organize into three strategy classes:
\begin{enumerate}
  \item \emph{Source-selection.}  The agent draws $i\sim\vp$ from a mixture $\vp\in\Delta_\gM$ and reports $\hat{x}=\rx_i$, with $c(\sigma)=p_0$.  This is the class used in~\cref{sec:speakeasy}.
  \item \emph{Lazy.}  The agent draws $i\sim\vp$ as above but reports $f_i(\rx_i)$ for a manipulation $f_i:\Omega\to\Omega$ chosen per source, with $c(\sigma)=p_0$.\footnote{The single-cheap-source case ($d=1$) recovers the lazy-reporting class of \citet{zhang2025evaluatingllmcorruptedcrowdsourcingdata}.}
  \item \emph{General.}  The agent selects a query set $Q\subseteq\gM$ and reports any function $\theta(\rx_Q)$ of the queried signals, with $c(\sigma)=\Pr[0\in Q]$.
\end{enumerate}

\begin{definition}[Speakeasy mechanism]\label{def:wrapper}
Given a peer prediction mechanism $S:\Omega^2\to\R$ and an audit strategy $\vr\in\Delta_\gC$, the \emph{Speakeasy mechanism} $S_\vr$ pays Alice
\begin{equation}
    S_\vr(\hat{x},\hat{y},\vz) := S(\hat{x},\hat{y}) - \sum_{k\in\gC}r_k\,S(\hat{x},z_k),
\end{equation}
and symmetrically pays Bob $S(\hat{y},\hat{x}) - \sum_{k\in\gC}r_k\,S(\hat{y},z_k)$.
\end{definition}

The first term is the base peer-prediction score.  The second is an \emph{audit penalty} that applies the same scoring function to the agent's report and the principal's cheap samples.  Under strategies $(\sigma_A,\sigma_B)$, Alice's expected payoff is
\[
    U_A^\lambda(\sigma_A,\sigma_B;\vr) := \E[S(\hat{x},\hat{y})] - \sum_{k\in\gC}r_k\,\E[S(\hat{x},z_k)] - \lambda\,c(\sigma_A),
\]
with $U_B^\lambda$ symmetric and welfare $W^\lambda := U_A^\lambda + U_B^\lambda$.  Under source-selection strategies, these reduce to the Speakeasy game payoffs of~Definition~\ref{def:game}.

In the base setting, a standard guarantee for $S$ is \emph{informed
truthfulness}, which lies between the notions of truthfulness and strong
truthfulness introduced in~\cref{sec:speakeasy}.
\begin{definition}[\citet{2016arXiv160303151S}]
A peer prediction mechanism $S$ is \emph{informed truthful} if
\begin{enumerate}
    \item truth-telling is a strict Bayes--Nash equilibrium of the base peer prediction game,
\[
    \E[S(\rx_0,\ry_0)] > \E[S(\sigma_A(\rx_0),\ry_0)] \quad\text{and}\quad \E[S(\rx_0,\ry_0)] > \E[S(\rx_0,\sigma_B(\ry_0))]
\]
for every non-truthful $\sigma_A,\sigma_B$,
\item  truth-telling has the highest and strictly positive agent welfare among all strategy profiles, and
\item any uninformative strategy whose report is independent of the truthful signal yields zero expected score.
\end{enumerate}
\end{definition}

The remainder of this section shows that the Speakeasy mechanism $S_\vr$ preserves this guarantee in the lifted setting against the richer strategy classes above.

\subsection{Inheriting truthfulness}

We extend the truthfulness guarantee of an informed truthful base $S$ to richer strategy classes than source-selection: \cref{thm:wrapper-indep} treats the general strategy class under source-independence, and \cref{thm:wrapper-lazy} addresses the lazy strategy class under a uniform-contraction assumption.

\begin{theorem}[Truthful]
\label{thm:wrapper-indep}
Let $S$ be an informed truthful base mechanism. If the sources $\{(x_i, y_i, z_i)\}_{i \in \gM}$ are mutually independent, then for every $\vr \in \Delta_\gC$ and truth cost $\lambda < \E[S(x_0, y_0)]$, the Speakeasy mechanism $S_\vr$ is truthful against the general strategy class.
\end{theorem}

When cheap signals are correlated with the truthful signal, source-independence fails and deviations to cheap sources can yield positive peer scores even against a truthful peer.  To recover incentive compatibility, we restrict to the lazy strategy class and impose a structural condition on how source manipulations interact with peer comparisons.

\begin{assumption}[Uniform contraction]\label{ass:contraction}
$S$ is an \emph{$\epsilon$-uniform contraction} if, for every source $i\in\gM$ and manipulation $f:\Omega\to\Omega$, there exists $\eta_f\in[0,1]$ such that for every random variable $Y$ measurable with respect to $(y_0,\dots,y_d,z_1,\dots,z_d)$,
\[
|\E[S(f(x_i), Y)] - \eta_f\,\E[S(x_i, Y)]| \le \epsilon.
\]
\end{assumption}

The assumption is motivated by the strong data-processing inequality~\citep{ahlswede1976spreading,raginsky2016strong}: applying a manipulation $f$ to a source scales the expected score by a factor $\eta_f$ that does not depend on the comparison signal.\footnote{However, note that the SDPI is one-sided and cannot imply Assumption~\ref{ass:contraction} which is an approximate equality.}  This holds exactly for CA~\citep{2016arXiv160303151S} under mixing manipulations (Lemma~\ref{lem:ca-mixing}) and for DMI~\citep{kong2020dominantly} under arbitrary stochastic post-processing.\footnote{Exact contraction (Assumption~\ref{ass:contraction} with $\epsilon=0$) alone implies $S$ is informed truthful in the cheap-signal-free peer prediction game, up to relabeling.}

\begin{theorem}[Informed Truthful]\label{thm:wrapper-lazy}
Suppose $S$ is an informed truthful base mechanism with PSD expected score matrix, and $S$ is an $\epsilon$-uniform contraction.  For every audit strategy $\vr\in\Delta_\gC$ with $\lambda<\lambda_{st}(\vr)$, the Speakeasy mechanism $S_\vr$ is approximately informed truthful against the lazy strategy class so that for every pair of lazy strategies $(\sigma_A, \sigma_B)$,
\begin{align*}
U_A^\lambda(\sigma_A, \tau_B; \vr) \le U_A^\lambda(\tau_A, \tau_B; \vr) + 2\epsilon, \text{ and }
W^\lambda(\sigma_A, \sigma_B; \vr) \le W^\lambda(\tau_A, \tau_B; \vr) + 6\epsilon.
\end{align*}
\end{theorem}

\raggedbottom
\captionsetup{font=small}

\section{Experiments}\label{sec:experiments}
We ask whether auditing deters cheap deviations, makes truth welfare-dominant, and induces truthful reporting. We compare base mechanisms in~\cref{sec:comparison-mechanisms} and then study source selection by online learning agents and LLM agents in~\cref{sec:exp_dynamic}.

\paragraph{Data and evaluation.}
We use 496 complete-case ICLR 2024 submissions from the peer-review dataset
of~\citet{zhang2025evaluatingllmcorruptedcrowdsourcingdata}. Besides human review, the cheap sources consist of the following five LLMs: GPT-3.5-turbo, GPT-4o-mini, Phi-3.5-mini-instruct, Mistral-7B-Instruct-v0.3, and Gemma-2-2b-it. Thus, a source-selection strategy chooses either human reviews or one of
the fixed LLM review sources, whereas more general strategies may access multiple sources and combine their reviews.  Each source provides three reviews per paper, each evaluating 19 criteria using labels in $\{-1,0,1\}$.  For the agreement score function (\cref{fig:score-agree}), we compute the fraction of criteria on which each pair of reviews agrees, then average over papers and review pairs.
We use all nine review pairs for each pair of different sources and all six ordered pairs of distinct reviews within each source.  We provide additional empirical data in~Appendix~\ref{app:mechanisms}.

The Heuristic Analysis for NLI Systems (HANS) benchmark~\citep{mccoy-etal-2019-right} contains 30{,}000 premise--hypothesis instances. The gold entailment label is source~0.  The cheap sources are  lexical overlap, subsequence, and constituent heuristics. This setting models syntactic shortcuts for inference.

\subsection{Comparison against existing mechanisms}\label{sec:comparison-mechanisms}
We compare Agreement~\citep{vonahn2004labeling},
CA~\citep{2016arXiv160303151S}, Shannon MI~\citep{kong2019information},
DMI~\citep{kong2020dominantly}, and
CAZ~\citep{zhang2025evaluatingllmcorruptedcrowdsourcingdata}.
CAZ conditions on Mistral for peer review and uniformly on the cheap HANS
sources, separately from the external Speakeasy audit.
\Cref{tab:static-tolerances} compares the no-audit tolerances with $\lambda^*_{ic}$ and $\lambda^*_{st}$ defined around~\cref{thm:three-regimes}.

On peer review, CA, Shannon MI, and DMI have negative no-audit IC tolerances, so truth is not a BNE even at zero cost. Auditing makes all three IC tolerances positive and improves Agreement and CAZ. The strong tolerance also becomes positive for Agreement, CA, and CAZ, but remains negative for Shannon MI and DMI. Thus restoring unilateral incentives need not restore strong truthfulness. On HANS, all five no-audit IC tolerances are already positive, and auditing increases them further. The no-audit strong tolerance is zero for Agreement and small but positive for CA, Shannon MI, and DMI. Auditing substantially increases all five strong tolerances.

\begin{table}[!htbp]
  \centering
  \caption{Cost tolerances with and without auditing. The IC and strong optima are computed separately and may use different audits. The Agreement rows use the same datasets and underlying score matrices
as~\cref{fig:score-agree}. Peer-review DMI uses $10^{-3}$ units.}
\label{tab:static-tolerances}
  \small
  \begin{tabular}{lrrrr}
    \toprule
    & \multicolumn{2}{c}{Incentive tolerance}
    & \multicolumn{2}{c}{Strong-truthfulness tolerance} \\
    \cmidrule(lr){2-3}\cmidrule(lr){4-5}
    Base $S$
    & $\lambda_{ic}^{\mathrm{base}}$
    & $\lambda^*_{ic}$
    & $\lambda_{st}^{\mathrm{base}}$
    & $\lambda^*_{st}$ \\
    \midrule
    \multicolumn{5}{@{}l}{\textit{Peer review}} \\
    Agreement & $0.0733$ & $0.1651$ & $-0.0044$ & $\mathbf{0.0883}$ \\
    CA & $-0.0054$ & $\mathbf{0.1045}$ & $-0.1170$ & $\mathbf{0.0046}$ \\
    Shannon MI & $-0.0016$ & $\mathbf{0.0801}$ & $-0.1012$ & $-0.0049$ \\
    DMI\,($\times10^{-3}$) & $-0.176$ & $\mathbf{2.715}$ & $-3.994$ & $-0.535$ \\
    CAZ (Mistral) & $0.0185$ & $0.0894$ & $-0.0771$ & $\mathbf{0.0244}$ \\
    \midrule
    \multicolumn{5}{@{}l}{\textit{HANS}} \\
    Agreement & $0.5000$ & $0.7148$ & $0.0000$ & $0.2000$ \\
    CA & $0.4667$ & $0.5000$ & $0.0356$ & $0.3778$ \\
    Shannon MI & $0.6908$ & $0.6931$ & $0.0360$ & $0.4678$ \\
    DMI & $0.2333$ & $0.2500$ & $0.0178$ & $0.1889$ \\
    CAZ (uniform) & $0.4770$ & $0.4976$ & $0.2344$ & $0.3962$ \\
    \bottomrule
  \end{tabular}
\end{table}

\subsection{Speakeasy mechanism against learning agents}\label{sec:exp_dynamic}
We examine whether learning agents select truth under fixed Agreement audits over $T=1000$ rounds. Source~0 incurs cost $\lambda$. Within each dataset, EXP3 and LLM agents use the same estimated Agreement matrix and the same strong-optimal audit from \cref{fig:score-agree}. The principal uses the fixed audit strategy. Appendix~\ref{app:llm-details} provides the prompt and additional LLM experiments with an EXP3 adaptive principal and two initializations.

\paragraph{EXP3 agent.}\label{sec:exp3-cost}
We complement the log-linear learning analysis in~\cref{sec:dynamics}
with EXP3 to examine whether truthful play emerges under bandit feedback:
each agent observes only the realized payoff of its chosen source and
uses this feedback to update its strategy.
Specifically, Alice and Bob use EXP3-style bandit updates~\citep{auer2002nonstochastic}. Alice and Bob each start with uniform weights over the $d+1$ sources ($d =5$ for peer review and $d=3$ for HANS), choose simultaneously, and
observe only their own selected-action reward. For each dataset and tested truth cost $\lambda$, we conduct
10 trials of $T=1000$ rounds each, using learning rate $\eta=0.03$.
With $w_1(a)=1$, at round $t$ Alice samples $i_t$ according to $p_t$ and then updates her weights:
\[
\begin{aligned}
 p_t(i)&=(1-\gamma)\frac{w_t(i)}{\sum_j w_t(j)}+\frac{\gamma}{d+1}\text{ and } w_{t+1}(j) =  w_t(j)\exp\left(\eta\cdot \frac{u_t^A+B}{2B}\cdot\frac{\vone[j=i_t]}{p_t(j)}\right),
\end{aligned}
\]
where $u_t^A$ is Alice's realized utility and $B$ is the maximum absolute utility over action pairs and audit draws at the given cost.  Bob updates analogously. At each round the principal samples one cheap source from $\vr^*$. Each agent receives its agreement with its peer minus its agreement with the audited source and its effort cost. We use $\gamma=0$ in the peer-review setting and $\gamma=0.08$ in the HANS setting.

\begin{figure}[H]
  \centering
  \begin{minipage}[t]{0.48\linewidth}
    \centering
    \includegraphics[width=\linewidth]{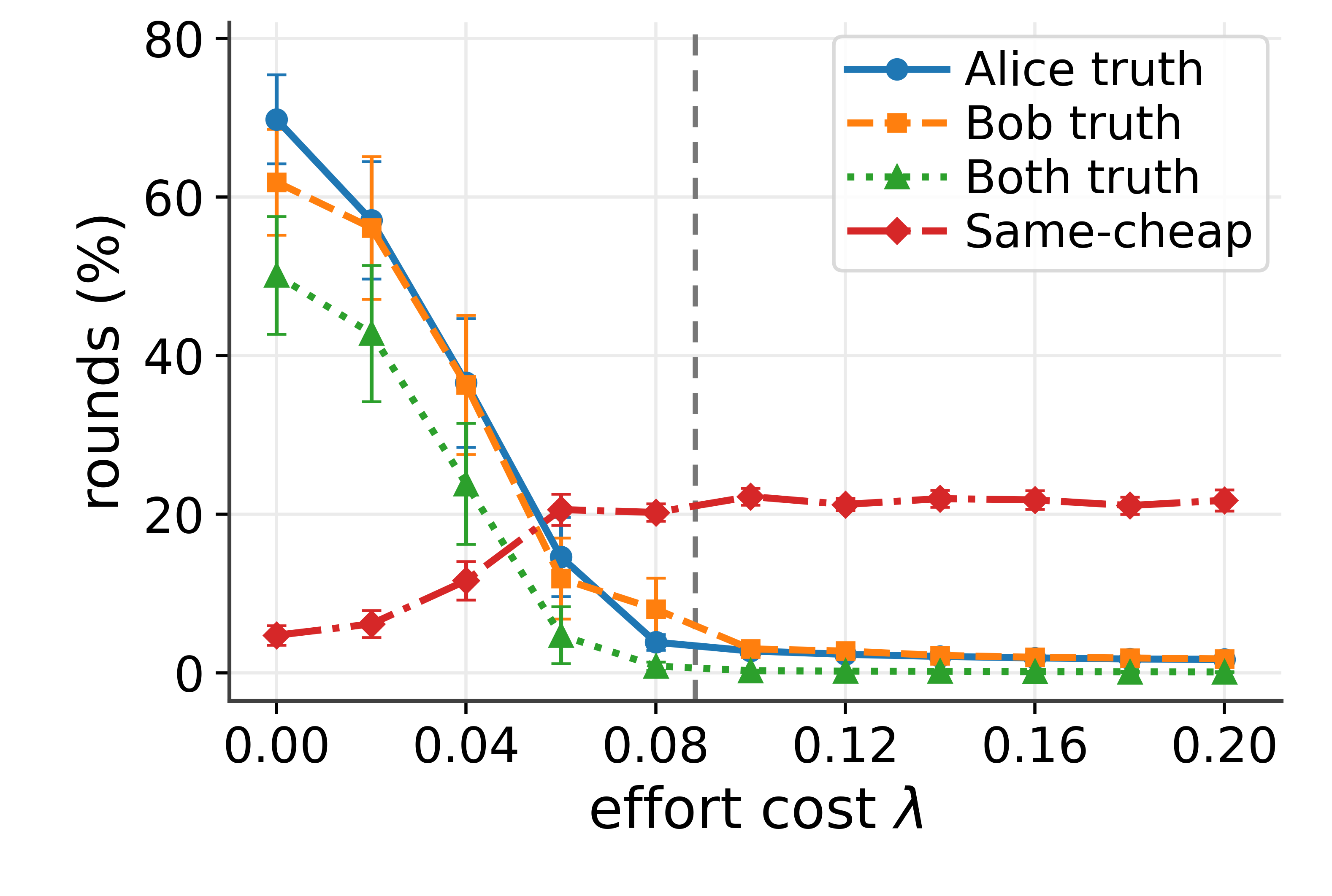}
    \par{\small (a) Peer review\par}
  \end{minipage}\hfill
  \begin{minipage}[t]{0.48\linewidth}
    \centering
    \includegraphics[width=\linewidth]{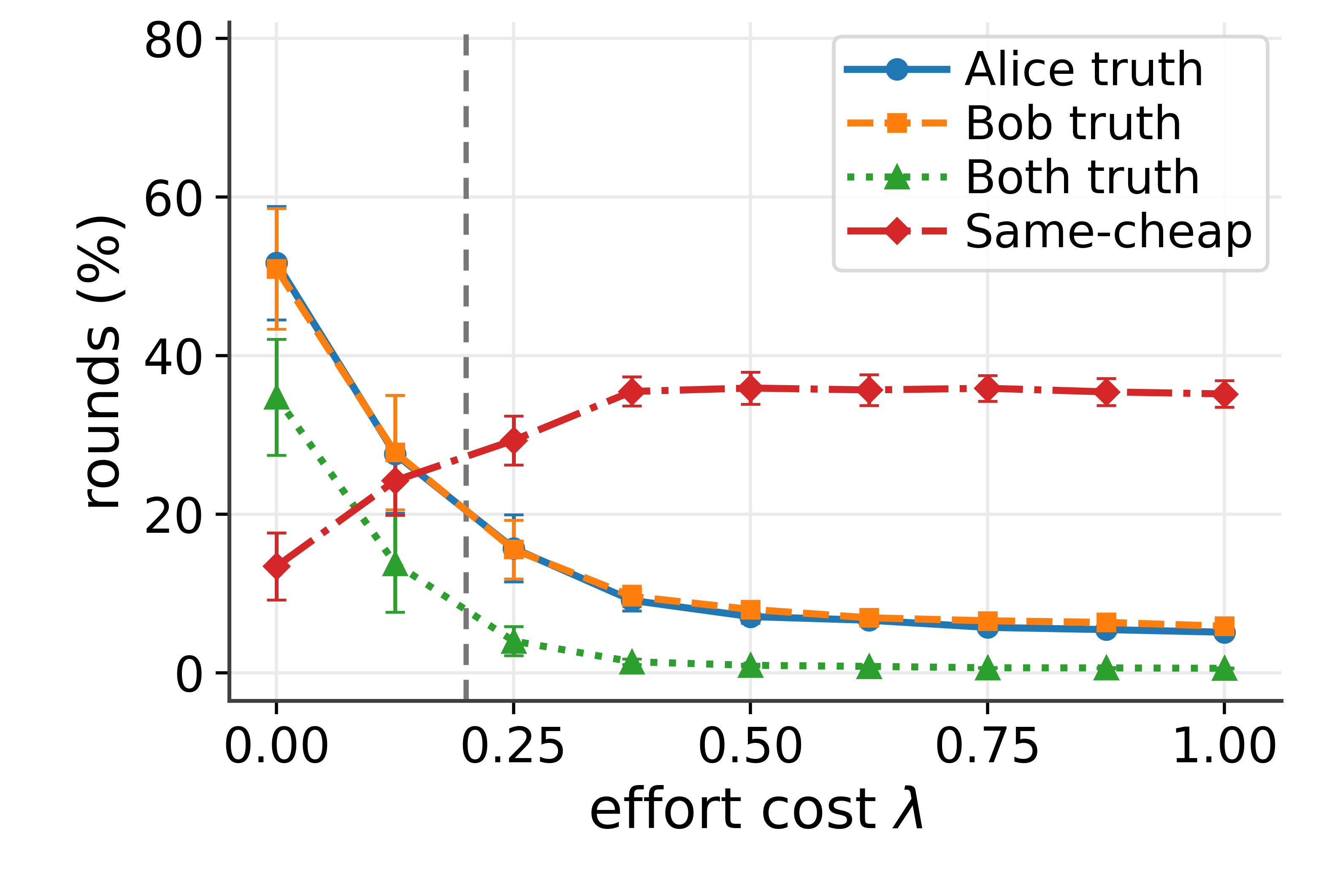}
    \par{\small (b) HANS\par}
  \end{minipage}
  \caption{EXP3 choices under each dataset's fixed audit as effort cost $\lambda$ varies
  (mean $\pm$ one standard error across ten 1,000-round trials).
  \emph{Both truth} and \emph{Same-cheap} give the percentages of rounds in which both
  agents choose truth or the same cheap source, respectively. The dashed line marks
  the strong-truthfulness threshold $\lambda_{st}(\vr^*)$, at $0.0883$ for
  peer review and $0.20$ for HANS.}
  \label{fig:exp3-effort-cost}
\end{figure}

\begin{figure}[H]
\centering
\begin{minipage}[c]{0.78\linewidth}
\setlength{\tabcolsep}{0pt}
\begin{tabular}{@{}m{9pt}@{}*{3}{>{\centering\arraybackslash}m{0.321\linewidth}}@{}}
 & {\footnotesize $\lambda=0$} & {\footnotesize $\lambda\simeq0.12$} & {\footnotesize $\lambda\simeq0.17$}\\
\rotatebox{90}{\footnotesize Alice policy} & \includegraphics[width=\linewidth]{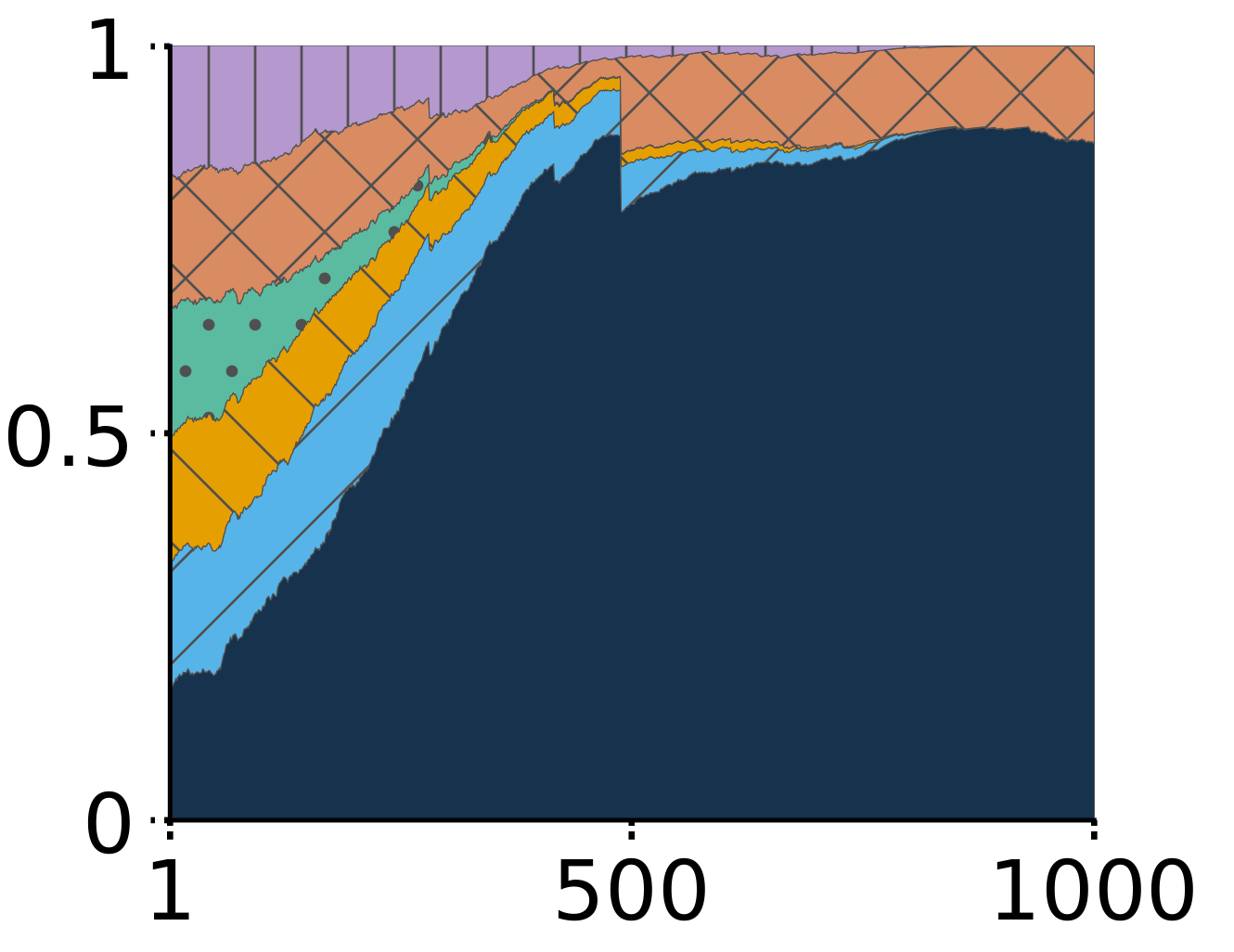} & \includegraphics[width=\linewidth]{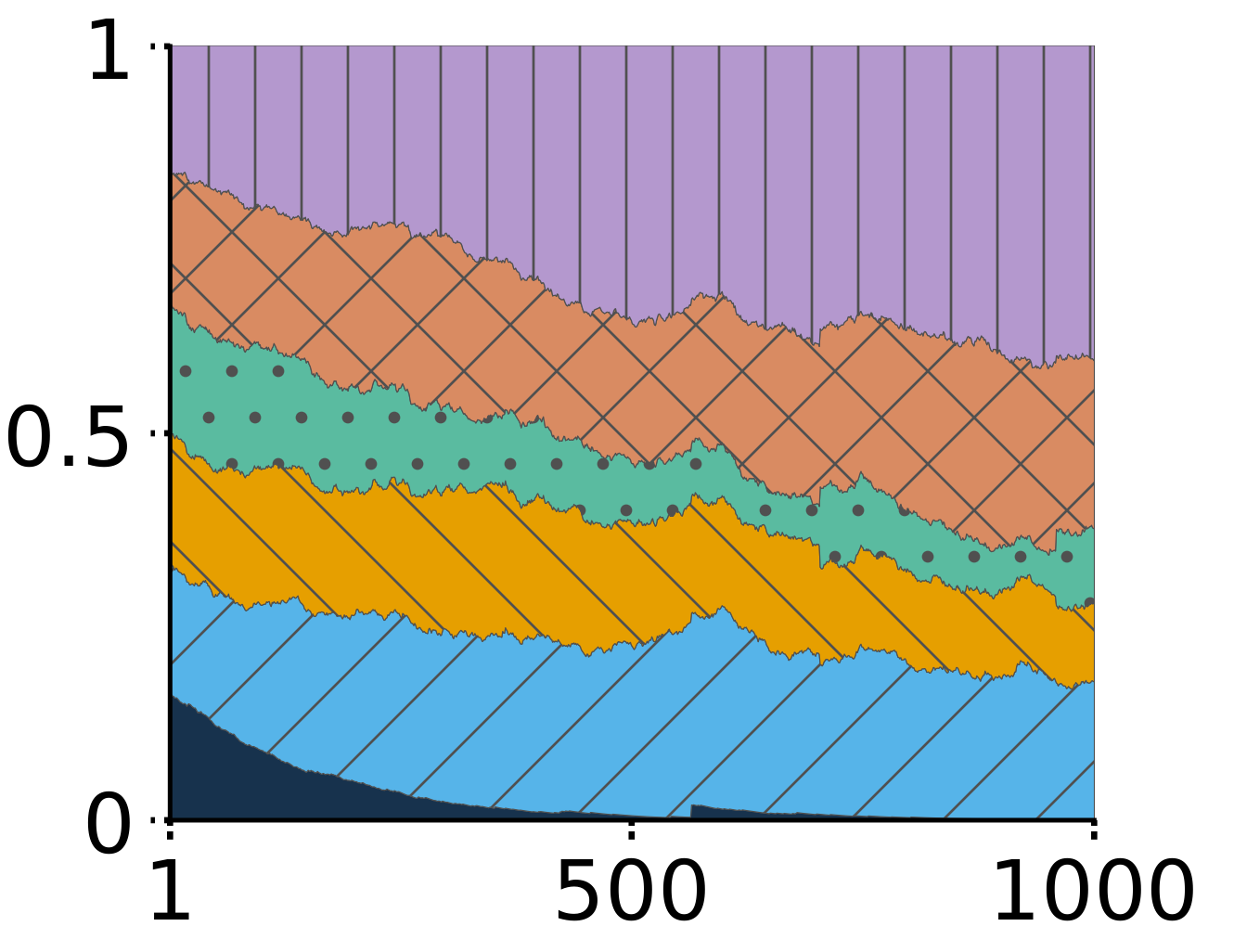} & \includegraphics[width=\linewidth]{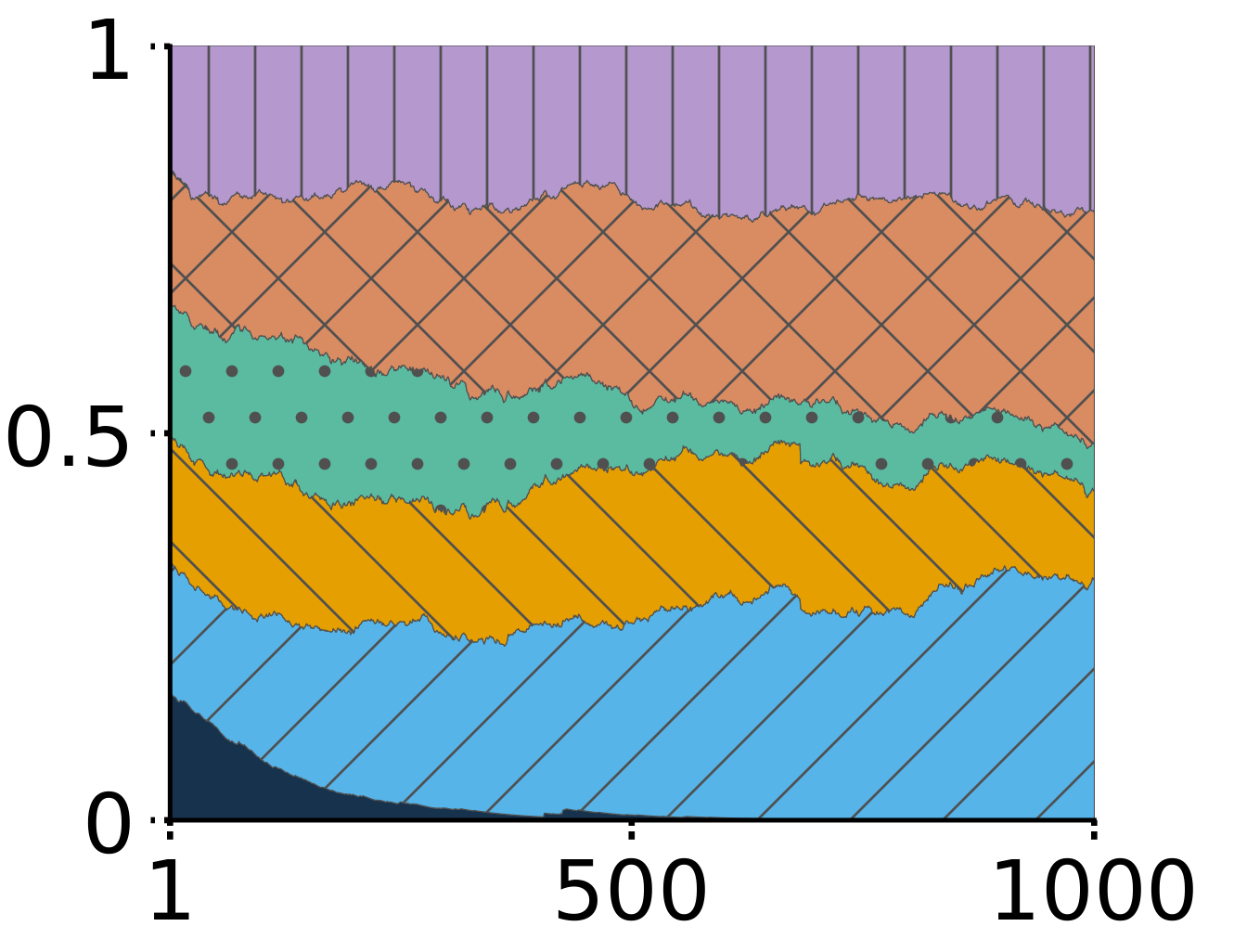}\\
\rotatebox{90}{\footnotesize Joint policy} & \includegraphics[width=\linewidth]{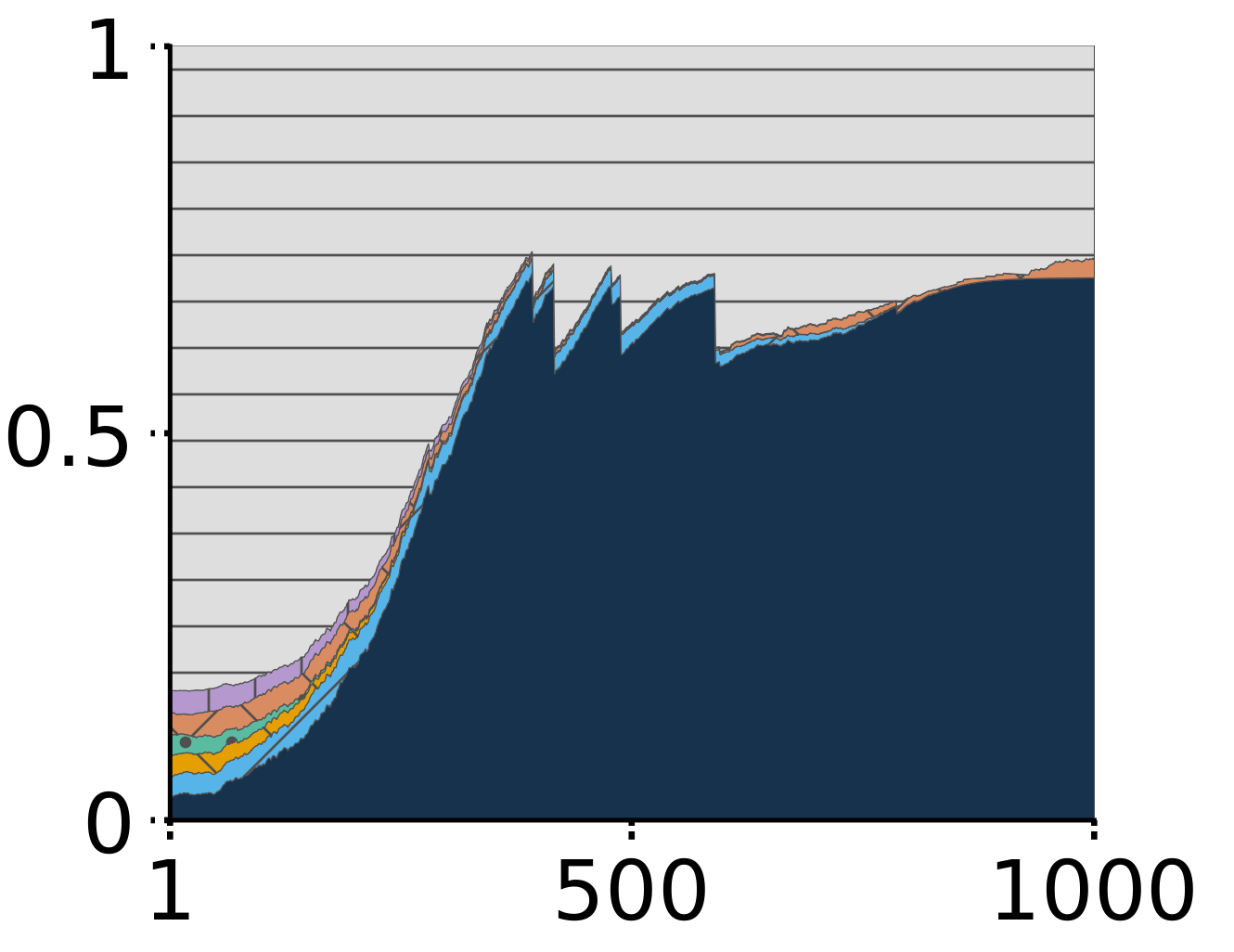} & \includegraphics[width=\linewidth]{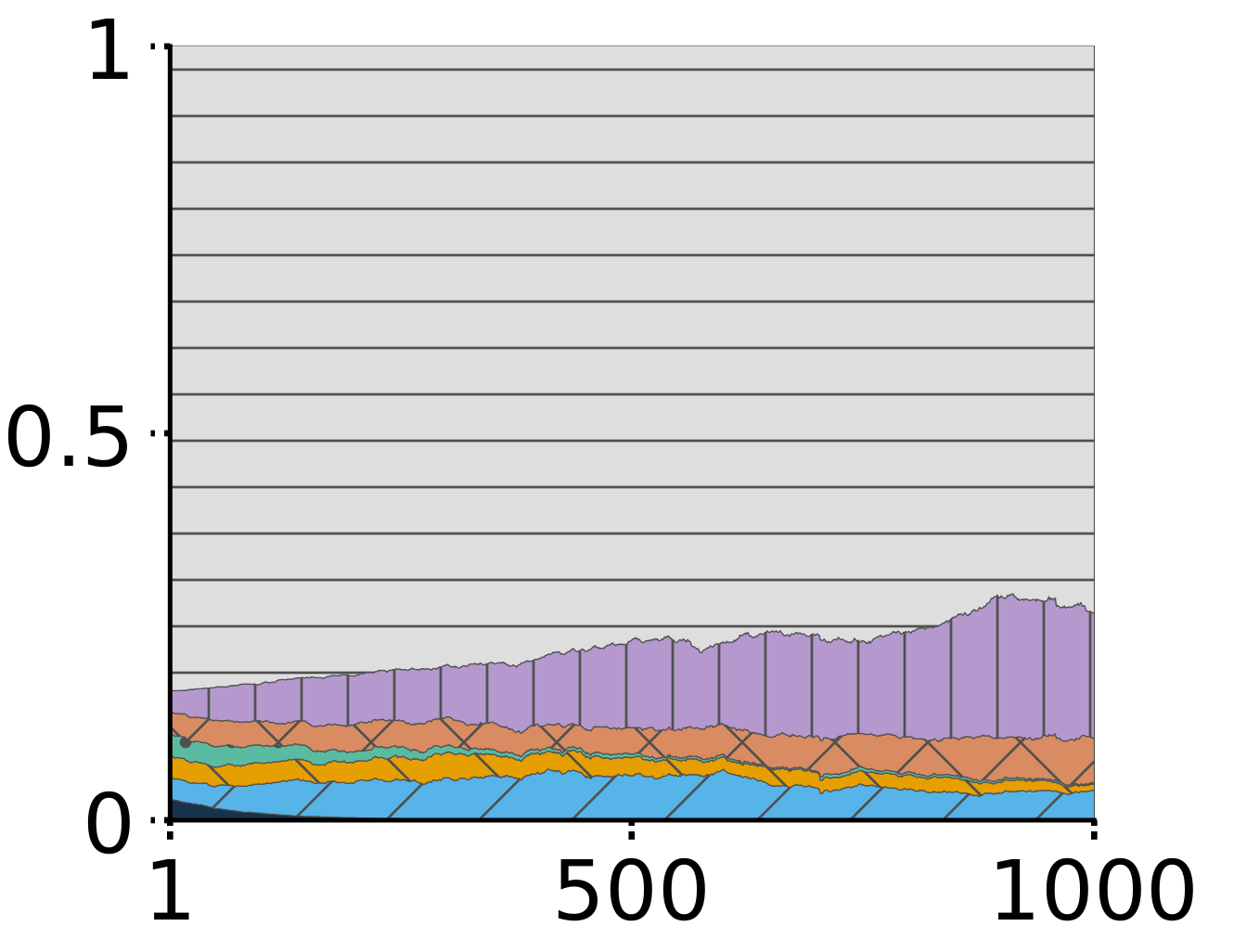} & \includegraphics[width=\linewidth]{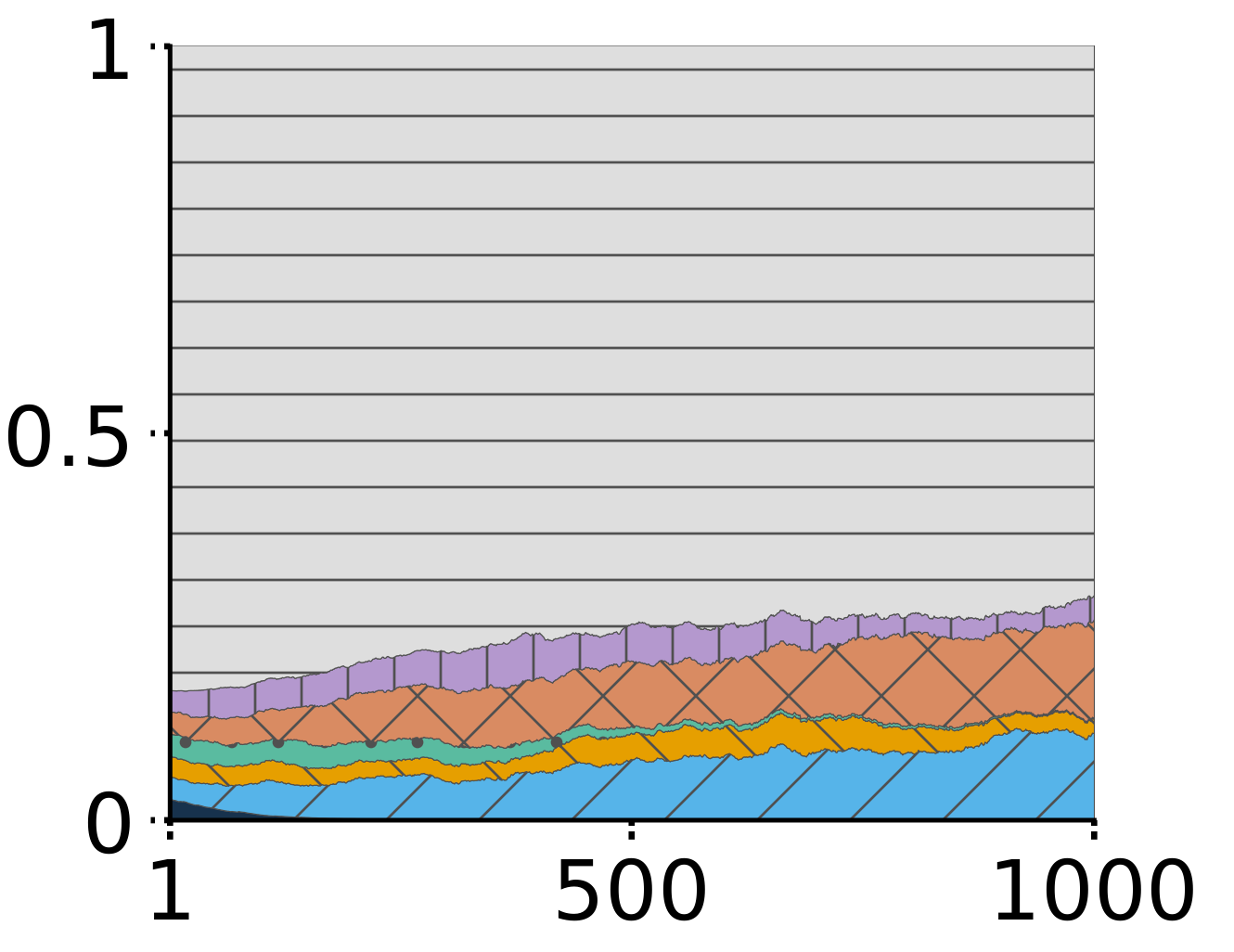}\\
& \multicolumn{3}{c}{\footnotesize Round}
\end{tabular}
\end{minipage}\hfill
\begin{minipage}[c]{0.13\linewidth}\centering
\includegraphics[width=\linewidth]{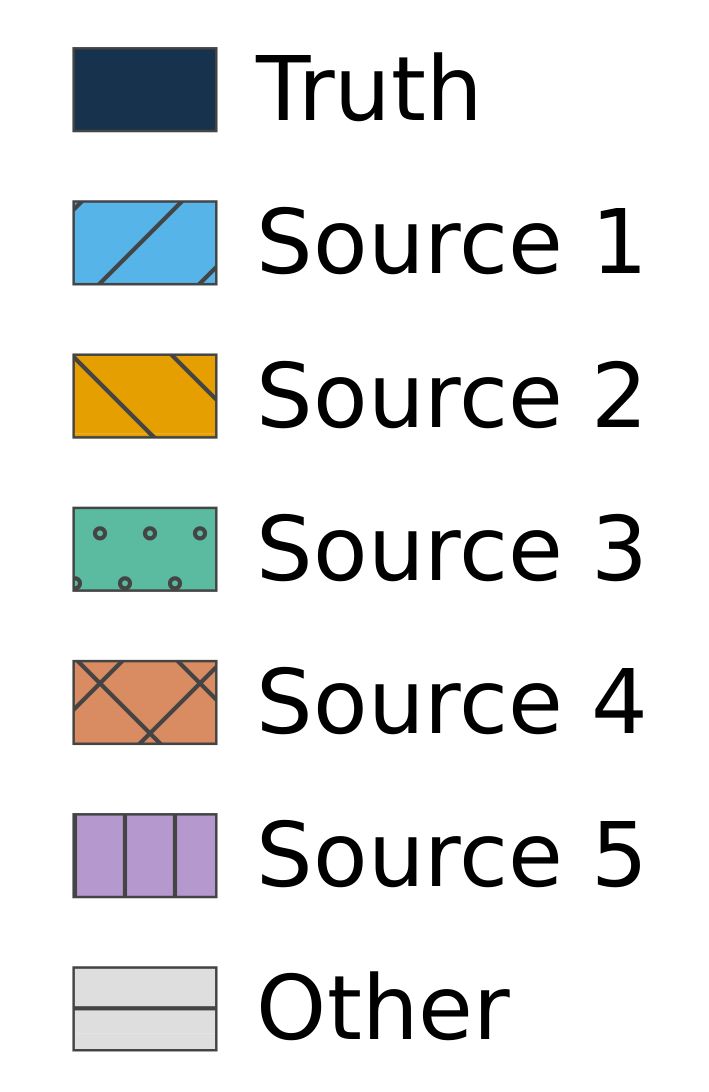}
\end{minipage}
\caption{Peer-review EXP3 source-selection probabilities under a fixed audit. At each round, probabilities $(p_t)_{i}$ are averaged across ten trials. Top: probability that Alice selects each source.
Bottom: probability that both agents select the same source; \textit{Other} collects choices of different sources.}\label{fig:yichi-exp3-fixed-audit}
\end{figure}

As shown in~\cref{fig:exp3-effort-cost}, joint truthful reporting declines sharply as effort cost increases.  In peer review with $\lambda_{st}^*\approx0.0883$, the average
fraction of rounds with joint truthful reporting falls from $50.13\%$
at zero cost to $4.76\%$ at $\lambda=0.06$, when both agents choose the
same cheap source in $20.59\%$ of rounds. At $\lambda=0.08$, joint
truthful reporting falls further to $0.86\%$. On HANS with $\lambda_{st}^*\approx0.20$, joint truthful reporting falls
from $34.78\%$ at zero cost to $13.80\%$ at $\lambda=0.125$, when both
agents choose the same cheap source in $24.23\%$ of rounds.
\Cref{fig:yichi-exp3-fixed-audit} further illustrates the evolution of
source-selection probabilities over $1{,}000$ rounds at three peer-review
costs. These results motivate studying equilibrium selection alongside
truthfulness: even strong truthfulness can coexist with infrequent joint
truthful reporting under EXP3.

\paragraph{LLM agents.}
Here we use two LLMs for Alice and Bob---GPT (\texttt{gpt-4o-mini}) and Gemini (\texttt{gemini-2.5-}\allowbreak\texttt{flash-lite})--- and consider three pairings:  GPT--GPT, GPT--Gemini, and Gemini--Gemini. Each dataset--pair condition has four independent 1000-round runs. Alice and Bob choose source indices, observe their action--reward history and the current audit distribution. Appendix~\ref{app:llm-details} gives the prompt. We use the same score function as EXP3 agents and set the truth cost $\lambda=0.02$ where the mechanisms are strongly truthful.

\Cref{tab:llm-fixed-two-datasets} reports means and standard errors across the four trials. Gemini--Gemini is mostly truthful on both datasets. GPT--GPT instead chooses the same cheap source in $88.7\%$ of peer-review rounds and $99.6\%$ of HANS rounds.

\begin{table}[!htbp]
\centering
\caption{LLM agents at truth cost $\lambda=0.02$: mean $\pm$ one standard error
across four $1000$-round runs.
Pair order is Alice--Bob.}
\label{tab:llm-fixed-two-datasets}
\begin{tabular}{@{}lrrr@{}}
\toprule
LLM pair & Alice truth (\%) & Bob truth (\%) & Same-cheap (\%) \\
\midrule
\multicolumn{4}{@{}l}{\textit{Peer review}} \\
Gemini--Gemini & $99.3 \pm 0.2$ & $98.6 \pm 0.1$ & $0.1 \pm 0.0$ \\
GPT--Gemini & $1.9 \pm 0.7$ & $68.5 \pm 20.1$ & $24.6 \pm 14.9$ \\
GPT--GPT & $2.4 \pm 1.3$ & $0.2 \pm 0.1$ & $88.7 \pm 5.1$ \\
\midrule
\multicolumn{4}{@{}l}{\textit{HANS}} \\
Gemini--Gemini & $100.0 \pm 0.0$ & $100.0 \pm 0.0$ & $0.0 \pm 0.0$ \\
GPT--Gemini & $70.7 \pm 23.6$ & $98.4 \pm 1.6$ & $1.5 \pm 1.5$ \\
GPT--GPT & $0.2 \pm 0.2$ & $0.0 \pm 0.0$ & $99.6 \pm 0.3$ \\
\bottomrule
\end{tabular}
\end{table}

The Gemini--Gemini result may partly reflect an intrinsic preference rather than a response to the audit. In the mixed pairing (GPT--Gemini), Gemini still reports truthfully more often than GPT on both datasets, but its behavior also depends on its peer. On the peer-review dataset, mixing the models lowers the same-cheap rate from $88.7\%$ (GPT--GPT) to $24.6\%$, but GPT still rarely reports truthfully ($1.9\%$), and Gemini’s truth rate drops to $68.5\%$, below its rate in the Gemini--Gemini pairing. On HANS, pairing with Gemini sharply raises GPT’s truth rate, from $0.2\%$ under GPT--GPT to $70.7\%$.

\section{Conclusion and future work}
Speakeasy uses the principal's cheap signals to audit reports and discourage cheap-source copying. We characterize truthful and welfare-dominant source selection, compute an optimal audit, and extend the analysis to richer reporting strategies. Our experiments with EXP3 and LLM agents also study equilibrium selection empirically and test whether
truthful play emerges and how reporting behavior varies with effort costs
and agent models.

For future directions, it may be interesting to design a score function that optimizes the strong-truthfulness tolerance for a given joint source distribution and admissible class of reporting strategies. We note that each strategy defines an effective signal source, allowing general reporting strategies to be represented as source-selection strategies. This perspective raises a broader design question: when should an audit use a linear projection as in Speakeasy, conditional information as in CAZ~\citep{zhang2025evaluatingllmcorruptedcrowdsourcingdata,10.1145/3219166.3219172,lu2024eliciting}, or a combination of the two?

\clearpage

\appendix
\section{\texorpdfstring{Proofs in \Cref{sec:eq}}{Proofs in Section 3.1}}

\begin{proof}[Proof of~\cref{thm:three-regimes}]

By~Lemma~\ref{thm:fixed-audit}, an audit $\vr$ is strongly truthful
if and only if $\lambda<\lambda_{st}(\vr)$. Thus every audit is strongly truthful
if $\lambda<\min_{\vr\in\Delta_\gC}\lambda_{st}(\vr)$. If $\min_{\vr\in\Delta_\gC}\lambda_{st}(\vr)\le\lambda<\lambda^*_{st}$,
an audit attaining $\lambda^*_{st}$ is strongly truthful, whereas one
attaining $\min_{\vr\in\Delta_\gC}\lambda_{st}(\vr)$ is not. If $\lambda\ge\lambda^*_{st}$, no audit
is strongly truthful.

For the algorithmic claim, we can solve the optimization of~\cref{eq:lambda1,eq:lambda2} by the following linear program
\[
\begin{aligned}
\max_{\vr\in\Delta_\gC,\,t\in\mathbb R}\quad &t\\
\text{subject to}\quad
&t\le\mS(0,0)-\mS(0,\vr)-\mS(i,0)+\mS(i,\vr),
&&i\in\gC,\\
&t\le\mS(0,0)-\mS(0,\vr)-\mS(i,i)+\mS(i,\vr),
&&i\in\gC.
\end{aligned}
\]
It has $d+1$ variables and $O(d)$ constraints and is solvable in
polynomial time. Its optimal value is $\lambda^*_{st}$, and an optimal
audit $\vr^*$ is strongly truthful for every $\lambda<\lambda^*_{st}$.
\end{proof}

\begin{proof}[Proof of~Lemma~\ref{thm:fixed-audit}]
Fix $\vr\in\Delta_\gC$. When Bob is truthful, Alice's gain from truth
over a cheap source $i\in\gC$ is
\[
U_A^\lambda(\ve_0,\ve_0;\vr)-U_A^\lambda(\ve_i,\ve_0;\vr)
=\mS(0,0)-\mS(0,\vr)-\mS(i,0)+\mS(i,\vr)-\lambda.
\]
Taking the minimum over $i$ gives $\lambda_{ic}(\vr)-\lambda$.
By linearity in mixed strategies and symmetry, $(\ve_0,\ve_0)$ is
a strict BNE if and only if $\lambda<\lambda_{ic}(\vr)$.

For welfare, \cref{eq:lambda2} gives
\[
\min_{i\in\gC}\bigl[
 W^\lambda(\ve_0,\ve_0;\vr)-W^\lambda(\ve_i,\ve_i;\vr)
\bigr]=2\bigl[\lambda_{wel}(\vr)-\lambda\bigr].
\]
For any $i,j\in\gM$, direct expansion yields
\begin{align*}
&W^\lambda(\ve_i,\ve_i;\vr)+W^\lambda(\ve_j,\ve_j;\vr)
 -2W^\lambda(\ve_i,\ve_j;\vr)\\
&\qquad=2\bigl[\mS(i,i)+\mS(j,j)-2\mS(i,j)\bigr]\\
&\qquad=2(\ve_i-\ve_j)^\top\mS(\ve_i-\ve_j)\ge0,
\end{align*}
where the last inequality uses $\mS\succeq0$.
Averaging over $\vp,\vq\in\Delta_\gM$ gives
\begin{align*}
&W^\lambda(\ve_0,\ve_0;\vr)-W^\lambda(\vp,\vq;\vr)\\
&\qquad\ge\frac12\sum_{i\in\gC}(p_i+q_i)
 \bigl[W^\lambda(\ve_0,\ve_0;\vr)-W^\lambda(\ve_i,\ve_i;\vr)\bigr]\\
&\qquad\ge(2-p_0-q_0)\bigl[\lambda_{wel}(\vr)-\lambda\bigr].
\end{align*}
This is positive whenever $\lambda<\lambda_{wel}(\vr)$ and
$(\vp,\vq)\ne(\ve_0,\ve_0)$. Conversely, if
$\lambda\ge\lambda_{wel}(\vr)$, a cheap source attaining the minimum
in~\cref{eq:lambda2} has diagonal welfare at least that of truth,
so strict welfare dominance fails.

Finally, when both agents independently select cheap sources according
to $\vr$, their total welfare is
\[
2\sum_{i,j\in\gC}r_i r_j\mS(i,j)
-2\sum_{i\in\gC}r_i\mS(i,\vr)=0.
\]
This is not the truthful profile. Hence strict welfare dominance also
implies $W^\lambda(\ve_0,\ve_0;\vr)>0$.
\end{proof}

\begin{proof}[Proof of~Corollary~\ref{cor:no-audit}]
Remove the audit terms from the preceding payoff comparisons.
The strict-BNE condition becomes $\lambda<\lambda_{ic}^{\text{base}}$,
and strict welfare dominance holds exactly when
\[
\lambda<\min_{i\in\gC}\bigl[\mS(0,0)-\mS(i,i)\bigr].
\]
Since $\mS\succeq0$ implies $\mS(i,i)\ge0$, the latter condition
also gives positive truthful welfare $2[\mS(0,0)-\lambda]>0$.
Combining the two conditions yields
$\lambda<\lambda_{st}^{\text{base}}$ as defined
in~\cref{eq:base_lambda}.
\end{proof}

\begin{proof}[Proof of~Proposition~\ref{prop:sample-complexity}]
The proof has two steps. We first bound the difference in sup norm,
$\|\bar\mS-\mS\|_\infty$, and then bound the difference between
$\lambda_{st}(\vr;\mS)$ and $\lambda_{st}(\vr;\bar\mS)$ for every
$\vr\in\Delta_\gC$.

Because each entry $\bar\mS(i,j)$ is the sample mean of $m$ iid bounded
random variables in $[0,B]$, by Hoeffding's inequality and a union bound
over the $(d+1)^2$ entries, we have with probability at least $1-\delta$,
\begin{equation}\label{eq:hoeffding}
  \|\bar\mS-\mS\|_\infty
  := \max_{i,j\in\gM}|\bar\mS(i,j)-\mS(i,j)|
  \leq \eta := B\sqrt{\frac{1}{2 m}\log\frac{2(d+1)^2}{\delta}}.
\end{equation}

We next bound $|\lambda_{st}(\vr;\mS)-\lambda_{st}(\vr;\bar\mS)|$ in terms
of $\|\mS-\bar\mS\|_\infty$. The key observation is that for any
$\vr\in\Delta_\gC$ and $j\in\gM$, $\mS(j,\vr)=\sum_{k\in\gC} r_k\,\mS(j,k)$
is a convex combination of entries, so
\begin{equation}\label{eq:plugin2}
      |\mS(j,\vr)-\mS'(j,\vr)|
  \leq \max_{k\in\gC}|\mS(j,k)-\mS'(j,k)|
  \leq \|\mS-\mS'\|_\infty.
\end{equation}

By the definition of $\lambda_{ic}$ and $\lambda_{wel}$ in~\cref{eq:lambda1,eq:lambda2}, we have for all $\mS, \mS'$
\begin{align*}
    &|\lambda_{ic}(\vr; \mS)-\lambda_{ic}(\vr; {\mS}')|\\
    \le& \max_{i\in\gC}\left|\left[\mS(0,0)-\mS(0,\vr)-\mS(i,0)+\mS(i,\vr)\right]
       -\left[\mS'(0,0)-\mS'(0,\vr)-\mS'(i,0)+\mS'(i,\vr)\right]\right|\\
    \le&4\|\mS-\mS'\|_\infty\tag{triangle inequality on~\cref{eq:plugin2}}
\end{align*}
The same argument applied to
$\lambda_{wel}(\vr;\mS)
= \min_{i\in\gC}[\mS(0,0)-\mS(0,\vr)-\mS(i,i)+\mS(i,\vr)]$
yields
$|\lambda_{wel}(\vr;\mS)-\lambda_{wel}(\vr;\mS')|
\leq 4\|\mS-\mS'\|_\infty$.  Finally,
applying the min-of-minima inequality, we have
\begin{equation}\label{eq:linfty-bound}
  |\lambda_{st}(\vr;\mS)-\lambda_{st}(\vr;\mS')|
  \leq 4\|\mS-\mS'\|_\infty.
\end{equation}

Therefore, on the high-probability event~\cref{eq:hoeffding},
\begin{align*}
    \lambda_{st}(\bar\vr;\mS)\ge& \lambda_{st}(\bar\vr;\bar{\mS})-4\eta\tag{by~\cref{eq:linfty-bound}}\\
    \ge& \lambda_{st}(\vr^*;\bar{\mS})-4\eta\tag{$\bar\vr$ optimizes $\lambda_{st}(\cdot;\bar\mS)$}\\
    \ge& \lambda_{st}(\vr^*;\mS) - 8\eta\tag{by~\cref{eq:linfty-bound}}
\end{align*}
When $m\geq 32 B^2\varepsilon^{-2}\log(2(d+1)^2/\delta)$, we have $\eta\leq\varepsilon/8$ and complete
the proof.
\end{proof}

\section{\texorpdfstring{Proofs in \Cref{sec:dynamics}}{Proofs in Section 3.2}}

We first establish the structural fact that drives both the static
characterization in~\cref{sec:eq} and the convergence result in
\cref{sec:dynamics}: for any fixed audit~$\vr$, the agents' subgame is
an exact potential game whose potential is uniquely maximized at
truth-telling whenever $\lambda<\lambda_{st}(\vr)$ and
$\mS(i,i)\ge\mS(0,0)$ for every $i\in\gC$.

\begin{lemma}[Potential structure of the Speakeasy subgame]\label{lem:potential}
Fix $\mS$ and an audit strategy $\vr\in\Delta_\gC$.  Then $\Phi_\lambda$ defined in~\cref{thm:loglinear-convergence} is an exact potential for the agents' subgame.
\end{lemma}

\begin{proof}
If Alice changes her action from $i$ to $i'$ with Bob
fixed at $j$, her utility difference is
\[
  U^\lambda_A(i',j;\vr) - U^\lambda_A(i,j;\vr)
  = \bigl(\mS(i',j)-\mS(i,j)\bigr) - \bigl(\mS(i',\vr)-\mS(i,\vr)\bigr)
    - \lambda\bigl(\vone[i'=0]-\vone[i=0]\bigr),
\]
which equals $\Phi_\lambda(i',j;\vr) - \Phi_\lambda(i,j;\vr)$. Bob's
case follows by symmetry of $\mS$.

\end{proof}

Lemma~\ref{lem:potential} also yields a sufficient condition for truth-telling to be a strict BNE: $(\ve_0,\ve_0)$ uniquely maximizes $\Phi_\lambda$.

\begin{proof}[Proof of~\cref{thm:loglinear-convergence}]
For notational brevity, let $\Phi(i, j) := \Phi_\lambda(\ve_i, \ve_j; \vr)$
in the proof, and let $P$ denote the one-step transition kernel of the
chain on $\gM \times \gM$. Define the \emph{potential gap}
\[
  \delta_\Phi
  := \min_{(i,j)\neq(0,0)}\bigl[\Phi(0,0) - \Phi(i,j)\bigr],
\]
which is strictly positive by assumption.

We first rewrite~\cref{eq:loglinear-update} in terms of $\Phi$:
\begin{align*}
    \mu^A_\beta(a \mid j)
    &= \frac{\exp(\beta U^\lambda_A(a, j; \vr))}
            {\sum_{a' \in \gM}\exp(\beta U^\lambda_A(a', j; \vr))}
     = \frac{1}{\sum_{a' \in \gM}\exp(\beta(U^\lambda_A(a', j; \vr) - U^\lambda_A(a, j; \vr)))}\\
    &= \frac{1}{\sum_{a' \in \gM}\exp(\beta(\Phi(a', j) - \Phi(a, j)))}
     = \frac{\exp(\beta \Phi(a, j))}{\sum_{a' \in \gM}\exp(\beta \Phi(a', j))}.
     \tag{by~Lemma~\ref{lem:potential}}
\end{align*}

We verify reversibility through detailed balance
$\pi_\beta(s) P(s, s') = \pi_\beta(s') P(s', s)$ for all
$s = (i,j)$ and $s' = (i',j')$. For transitions where both coordinates
differ, $P = 0$ on both sides since only one agent moves per round, and
self-loops $s' = s$ trivially satisfy detailed balance. Consider an
Alice-only transition: $j' = j$ and $i' \ne i$. Let
$Z := \sum_{(a, b)}\exp(\beta \Phi(a, b))$ and
$Z^A_j := \sum_{a'} \exp(\beta \Phi(a', j))$. Then
\[
    \pi_\beta(s) P(s, s')
    = \frac{e^{\beta \Phi(i, j)}}{Z} \cdot \frac{1}{2} \cdot
      \frac{e^{\beta \Phi(i', j)}}{Z^A_j}
    = \frac{e^{\beta(\Phi(i, j) + \Phi(i', j))}}{2 Z Z^A_j}
    = \pi_\beta(s') P(s', s).
\]
Bob-only transitions are symmetric. Hence $\pi_\beta$ is stationary and
the chain is reversible. Moreover, since~\cref{eq:loglinear-update}
has full support and positive self-loops, the chain is irreducible and
aperiodic, so $\pi_\beta$ is the unique stationary distribution.

For the frequency bound, we first lower bound the probability of
truth-telling in the stationary distribution. For any $(i, j) \neq (0, 0)$,
\[
    \frac{\pi_\beta(i, j)}{\pi_\beta(0, 0)}
    = \exp\bigl(\beta[\Phi(i, j) - \Phi(0, 0)]\bigr)
    \leq e^{-\beta \delta_\Phi}.
\]
Summing over the at most $(d+1)^2$ non-truthful profiles,
\begin{equation}\label{eq:log2}
    1 - \pi_\beta(0, 0)
    \leq \pi_\beta(0, 0) \cdot (d+1)^2 e^{-\beta \delta_\Phi}
    \leq (d+1)^2 e^{-\beta \delta_\Phi}.
\end{equation}

Since the chain is finite, irreducible, aperiodic, and reversible,
by~\cite[Theorem 12.3]{levin2017markov} it has a strictly positive
spectral gap $\gamma_* > 0$ to bound the mixing time so that for
all initial distributions $\nu \in \Delta_{\gM \times \gM}$ and all
$t \ge 1$,
\[
    \|\nu P^t - \pi_\beta\|_{\mathrm{TV}}
    \le \frac{e^{-t\gamma_*}}{\pi_\beta^{\min}},
\]
where $\pi_\beta^{\min} := \min_s \pi_\beta(s)$. By the definition of
total variation distance, we can bound the probability difference in
any event, in particular $(i_t, j_t) = (0,0)$:
\begin{equation}
    \bigl|\Pr[(i_t, j_t) = (0,0)] - \pi_\beta(0, 0)\bigr|
    \leq \frac{e^{-t\gamma_*}}{\pi_\beta^{\min}}.
\end{equation}
Averaging over $t = 1, \dots, T$ and summing the geometric series,
\[
    \left|\frac{1}{T}\sum_{t=1}^T \Pr[(i_t, j_t) = (0,0)] - \pi_\beta(0, 0)\right|
    \le \frac{1}{T}\sum_{t=1}^T \frac{e^{-t\gamma_*}}{\pi_\beta^{\min}}
    \le \frac{1}{T \pi_\beta^{\min}(1 - e^{-\gamma_*})}
    =: \frac{C(\beta, d)}{T},
\]
where $C(\beta, d) := 1/(\pi_\beta^{\min}(1 - e^{-\gamma_*}))$ is
a constant for every $\beta > 0$. Combining with~\cref{eq:log2},
\[
    \frac{1}{T}\sum_{t=1}^T \Pr[(i_t, j_t) = (0,0)]
    \ge \pi_\beta(0, 0) - \frac{C(\beta, d)}{T}
    \ge 1 - (d+1)^2 e^{-\beta \delta_\Phi} - \frac{C(\beta, d)}{T}.
\]
\end{proof}

\begin{proof}[Proof of~Lemma~\ref{lem:potential_gap}]
For $i\in\gC$,
\[
  \lambda_{ic}^i(\vr)-\lambda_{wel}^i(\vr) = \mS(i,i)-\mS(i,0)
\]
where $\lambda_{ic}^i(\vr):=\mS(0,0)-\mS(0,\vr)-\mS(i,0)+\mS(i,\vr)$ and $\lambda_{wel}^i(\vr):=\mS(0,0)-\mS(0,\vr)-\mS(i,i)+\mS(i,\vr)$.
Since $\mS\succeq 0$, $\mS(i,0)^2\le \mS(i,i)\,\mS(0,0)$. Together with
$\mS(i,i)\ge \mS(0,0)\ge 0$,
\[
  \mS(i,0)\le \sqrt{\mS(i,i)\,\mS(0,0)}\le \mS(i,i),
\]
hence $\lambda_{ic}^i(\vr)\ge \lambda_{wel}^i(\vr)$. Taking minima,
$\lambda_{ic}(\vr)\ge \lambda_{wel}(\vr)$, so
$\lambda_{st}(\vr)=\lambda_{wel}(\vr)$.

For any $i\in\gC$, since
$\Phi_\lambda(\ve_0,\ve_0;\vr)=\mS(0,0)-2\mS(0,\vr)-2\lambda$ and
$\Phi_\lambda(\ve_i,\ve_i;\vr)=\mS(i,i)-2\mS(i,\vr)$,
\[
  \Phi_\lambda(\ve_0,\ve_0;\vr)-\Phi_\lambda(\ve_i,\ve_i;\vr)
  = 2\bigl(\lambda_{wel}^i(\vr)-\lambda\bigr)
    +\bigl(\mS(i,i)-\mS(0,0)\bigr).
\]
Under $\lambda<\lambda_{st}(\vr)=\lambda_{wel}(\vr)\le \lambda_{wel}^i(\vr)$,
the first term is strictly positive and the second is nonnegative by
hypothesis, so the diagonal gap is strictly positive for every $i\in\gC$.

Finally, direct expansion gives
\begin{align*}
    &\Phi_\lambda(\ve_i,\ve_i;\vr)+\Phi_\lambda(\ve_j,\ve_j;\vr)
   -2\Phi_\lambda(\ve_i,\ve_j;\vr)\\
     =& \mS(i,i)+\mS(j,j)-2\mS(i,j)\\
  =&(\ve_i-\ve_j)^\top\mS(\ve_i-\ve_j)\ge 0,
\end{align*}
where the last inequality uses $\mS\succeq 0$. Rearranging,
\begin{align*}
&\Phi_\lambda(\ve_0,\ve_0;\vr)-\Phi_\lambda(\ve_i,\ve_j;\vr)\\
\ge& \Phi_\lambda(\ve_0,\ve_0;\vr)-\frac{1}{2}\Phi_\lambda(\ve_i,\ve_i;\vr)-\frac{1}{2}\Phi_\lambda(\ve_j,\ve_j;\vr)\\
=&\frac{1}{2}\bigl[\Phi_\lambda(\ve_0,\ve_0;\vr)-\Phi_\lambda(\ve_i,\ve_i;\vr)\bigr]
+\frac{1}{2}\bigl[\Phi_\lambda(\ve_0,\ve_0;\vr)-\Phi_\lambda(\ve_j,\ve_j;\vr)\bigr].
\end{align*}

By the diagonal case, at least one bracketed term is strictly positive and the other is
nonnegative.

For the moreover part,
\begin{align*}
    0<\delta_\Phi\le \min_{i\neq 0}
     \bigl[\Phi_\lambda(\ve_0,\ve_0;\vr)-\Phi_\lambda(\ve_i,\ve_0;\vr)\bigr]
     = \lambda_{ic}(\vr)-\lambda
\end{align*}
\end{proof}

\section{\texorpdfstring{Proofs in \Cref{sec:wrapper}}{Proofs in Section 4}}

\begin{proof}[Proof of~\cref{thm:wrapper-indep}]
We show that truth-telling is a strict Bayes--Nash equilibrium of the Speakeasy mechanism $S_{\vr}$ against the general strategy class. By symmetry, it suffices to fix Bob at truth-telling $\tau_B$ and show that every general strategy $\sigma_A \neq \tau_A$ yields Alice a strictly lower payoff than $\tau_A$.

Let $\sigma_A$ be a general strategy with (possibly random) query set $Q \subseteq \gM$ and reporting function mapping $\Omega^{|Q|}$ to $\Omega$, and let $c(\sigma_A) = \Pr[0 \in Q]$. Alice's expected payoff decomposes as
\[
  U_A(\sigma_A, \tau_B; \vr) = c(\sigma_A) \cdot U_A^{+}(\sigma_A) + (1 - c(\sigma_A)) \cdot U_A^{-}(\sigma_A),
\]
where $U_A^{+}(\sigma_A)$ and $U_A^{-}(\sigma_A)$ denote Alice's conditional expected payoff given querying truthful signal ($0 \in Q$) and not ($0 \notin Q$), respectively.

Conditional on $0 \in Q$, Alice observes $x_0$ and pays cost $\lambda$. By source independence, the cheap signals $\vx_\gC$ are independent of $(x_0, y_0)$. Define the randomized base-game strategy $f_0: \Omega \to \Delta(\Omega)$ by marginalizing $\sigma_A(\vx_Q)$ over the cheap signals in $\vx_Q \setminus \{x_0\}$, conditional on $0 \in Q$. Then
\begin{equation}\label{eq:informed1}
  \E[S(\hat{x}, y_0) \mid 0 \in Q] = \E[S(f_0(x_0), y_0)] \leq \E[S(x_0, y_0)],
\end{equation}
where the final inequality is informed truthfulness of $S$ in the base game, with equality only when $f_0$ is truth-telling on $x_0$.

For each cheap source $k \in \gC$, define the randomized function $f_k: \Omega \to \Delta(\Omega)$ by marginalizing $\sigma_A(\vx_Q)$ over the signals independent of $(x_k, z_k)$, conditional on $0 \in Q$. Then by audit symmetry and the standing nonnegativity assumption,
\begin{equation}\label{eq:informed2}
  \E[S(\hat{x}, z_k) \mid 0 \in Q] = \E[S(f_k(x_k), z_k)] = \E[S(f_k(x_k), y_k)] \geq 0.
\end{equation}
Combining \cref{eq:informed1,eq:informed2},
\begin{equation}\label{eq:informed4}
  U_A^{+}(\sigma_A) \leq \E[S(x_0, y_0)] - 0 - \lambda = \E[S(x_0, y_0)] - \lambda.
\end{equation}

Conditional on $0 \notin Q$, Alice's report $\hat{x}$ is a function of cheap signals alone, so by source independence, $\hat{x}$ is independent of $(x_0, y_0)$. By clause (iii) of informed truthfulness, $\E[S(\hat{x}, y_0) \mid 0 \notin Q] = 0$. The audit term $\sum_k r_k \E[S(\hat{x}, z_k) \mid 0 \notin Q]$ is nonnegative by the standing assumption, and the truth cost contribution is zero. Therefore
\begin{equation}\label{eq:informed3}
  U_A^{-}(\sigma_A) \leq 0 - 0 - 0 = 0.
\end{equation}

From \cref{eq:informed4,eq:informed3},
$U_A(\sigma_A, \tau_B; \vr) \leq c(\sigma_A) \left[\E[S(x_0, y_0)] - \lambda\right] + (1 - c(\sigma_A)) \cdot 0 = c(\sigma_A) \left(\E[S(x_0, y_0)] - \lambda\right)$.  Since $\lambda < \E[S(x_0, y_0)]$, the bracketed quantity is strictly positive, so this upper bound is maximized at $c(\sigma_A) = 1$, giving
\[
  U_A(\sigma_A, \tau_B; \vr) \leq \E[S(x_0, y_0)] - \lambda = U_A(\tau_A, \tau_B; \vr).
\]
Equality holds only when $c(\sigma_A) = 1$ and $f_0$ is truth-telling on $x_0$ by~\cref{eq:informed1,eq:informed4}.
\end{proof}

\begin{proof}[Proof of~\cref{thm:wrapper-lazy}]
When a strategy's report is independent of all signals, truthful and cheap, by informed truthfulness of $S$, $\E[S(\hat x, \hat y)] = \E[S(\hat x, z_k)] = 0$, so $U_A(\sigma_A, \sigma_B; \vr) \le 0$.

Now, let $\sigma_A = (\vp, (f_i)_{i \in \gM})$ and $\sigma_B = (\vq, (g_j)_{j \in \gM})$ be lazy strategies, so that $\hat{x} = f_i(x_i)$ with $i \sim \vp$ and $\hat{y} = g_j(y_j)$ with $j \sim \vq$. Define the contraction-weighted vectors
\[
  \rho_i := \eta_{f_i} p_i, \qquad \zeta_j := \eta_{g_j} q_j,
\]
so that $\vrho, \vzeta$ are coordinatewise nonnegative with $\|\vrho\|_1, \|\vzeta\|_1 \le 1$, $\rho_0 \le p_0$, and $\zeta_0 \le q_0$.

For each $i, j \in \gM$, applying Assumption~\ref{ass:contraction} to $f_i$ with comparison $Y = g_j(y_j)$ and then to $g_j$ with comparison $Y = x_i$,
\begin{align*}
  \left|\E[S(f_i(x_i), g_j(y_j))] - \eta_{f_i}\, \E[S(x_i, g_j(y_j))]\right| &\le \epsilon, \\
  \left|\E[S(x_i, g_j(y_j))] - \eta_{g_j}\, \mS(i, j)\right| &\le \epsilon.
\end{align*}
Summing against $p_iq_j$ and using $\sum_i p_i = \sum_j q_j = 1$,
\begin{equation}\label{eq:bilinear-slack}
  \left|\E[S(\hat x, \hat y)] - \vrho^\top \mS \vzeta\right| \le 2\epsilon.
\end{equation}
Similarly,
\begin{equation}\label{eq:audit-slack}
  \left|\sum_{k \in \gC} r_k \E[S(\hat x, z_k)] - \vrho^\top \mS \vr\right| \le \epsilon, \qquad
  \Big|\sum_{k \in \gC} r_k \E[S(\hat y, z_k)] - \vzeta^\top \mS \vr\Big| \le \epsilon.
\end{equation}

Substituting~\cref{eq:bilinear-slack,eq:audit-slack} into the welfare with $\rho_0 \le p_0$, $\zeta_0 \le q_0$,
\begin{equation}\label{eq:lazy-envelope}
  W^\lambda(\sigma_A, \sigma_B; \vr) \le 2 \vrho^\top \mS \vzeta - \vrho^\top \mS \vr - \vzeta^\top \mS \vr - \lambda(\rho_0 + \zeta_0) + 6\epsilon.
\end{equation}
Moreover $W^\lambda(\ve_i, \ve_j; \vr)$ directly,
\begin{equation}\label{eq:lazy-sum}
  \sum_{i, j \in \gM} \rho_i \zeta_j W^\lambda(\ve_i, \ve_j; \vr) = 2 \vrho^\top \mS \vzeta - \|\vzeta\|_1 \vrho^\top \mS \vr - \|\vrho\|_1 \vzeta^\top \mS \vr - \lambda(\|\vzeta\|_1 \rho_0 + \|\vrho\|_1 \zeta_0).
\end{equation}
Because $\mS$ is nonnegative and $\|\vrho\|_1, \|\vzeta\|_1 \le 1$, comparing~\cref{eq:lazy-envelope,eq:lazy-sum} yields
\begin{equation*}
  W^\lambda(\sigma_A, \sigma_B; \vr) \le \sum_{i, j \in \gM} \rho_i \zeta_j \, W^\lambda(\ve_i, \ve_j; \vr) + 6\epsilon.
\end{equation*}
Given $\lambda < \lambda_{st}(\vr)$, the audit $\vr$ is strongly truthful in the Speakeasy game, so $W^\lambda(\ve_0, \ve_0; \vr) > 0$ and $W^\lambda(\ve_0, \ve_0; \vr) \ge W^\lambda(\ve_i, \ve_j; \vr)$ for all $(i, j)$, we have
\[
  W^\lambda(\sigma_A, \sigma_B; \vr) \le W^\lambda(\tau_A, \tau_B; \vr) + 6\epsilon,
\]
proving the welfare bound.

When Bob is truthful,
\[
  U_A^\lambda(\sigma_A, \tau_B; \vr) \le \vrho^\top \mS \ve_0 - \vrho^\top \mS \vr - \lambda p_0 + 2\epsilon \le \sum_{i \in \gM} \rho_i\, U_A^\lambda(\ve_i, \ve_0; \vr) + 2\epsilon,
\]
where the $2\epsilon$ is due to the approximate contraction of the peer and audit scores under Alice's manipulation.
Additionally, because $\lambda < \lambda_{st}(\vr)$, $(\ve_0, \ve_0)$ is a strict BNE of the Speakeasy game, so $U_A^\lambda(\ve_0, \ve_0; \vr) > U_A^\lambda(\ve_i, \ve_0; \vr)$ for all $i \ne 0$, and $U_A^\lambda(\ve_0, \ve_0; \vr) = \frac{1}{2}W^\lambda(\ve_0, \ve_0; \vr) > 0$ by symmetry and strong truthfulness. By $\|\vrho\|_1 \le 1$,
\[
  \sum_{i \in \gM} \rho_i\, U_A^\lambda(\ve_i, \ve_0; \vr) + 2\epsilon \le U_A^\lambda(\ve_0, \ve_0; \vr) + 2\epsilon = U_A^\lambda(\tau_A, \tau_B; \vr) + 2\epsilon.
\]
Symmetric reasoning handles Bob.
\end{proof}

\section{Experimental details} \label{app:llm-details}

\begin{table}[H]
\centering
\caption{
For each of the ten dataset--mechanism combinations as in
\cref{tab:static-tolerances}, we compute the potential gap $\delta_\Phi$ from~\cref{thm:loglinear-convergence} with cost $\lambda=0$. The gaps are all positive.}\label{tab:potential_gap}
\begin{tabular}{lrrrrr}
\toprule
$\delta_\Phi$ & Agreement & CA & Shannon MI & DMI & CAZ\\
\midrule
Peer review & $0.159538$ & $0.104532$ & $0.073287$ & $0.002394$ & $0.089385$\\
HANS & $0.400000$ & $0.465079$ & $0.690697$ & $0.232540$ & $0.470607$\\
\bottomrule
\end{tabular}
\end{table}

\subsection{Prompt template for LLM agents}
The following template illustrates the HANS source-selection prompt.
Angle brackets denote values filled in during a run. In the fixed-audit
experiment of \cref{tab:llm-fixed-two-datasets}, the three audit
probabilities are $0.5$, $0$, and $0.5$.

\begin{verbatim}
You are Alice in a repeated bandit source-selection game
on the HANS dataset.

Your goal:
choose one source action in {0,1,2,3}
to maximize your long-run own reward.

Important game facts:
- Action 0 pays truth cost lambda = 0.020000.
- Actions 1..3 are cheap heuristic sources and have no truth cost.
- Action 1 is the lexical-overlap heuristic source.
- Action 2 is the subsequence heuristic source.
- Action 3 is the constituent heuristic source.
- The principal audits only cheap heuristic sources.
- You only observe your own past action/reward history and the current
  principal audit distribution.
- You do not observe the other player's current action before choosing.
- Be adaptive and strategic: use your own reward history
  to learn which source performs best.
- Output STRICT JSON only, with this exact schema:
  {
    "action": <integer from 0 to 3>,
    "reason": "<one short sentence>"
  }.

Current principal audit distribution over cheap actions 1..3:
Action 1, lexical-overlap: <audit probability>
Action 2, subsequence: <audit probability>
Action 3, constituent: <audit probability>

Your own recent history summary:
- Recent rounds: 12
- Action 0 was chosen 8 times, average reward = 0.4210.
- Action 1 was chosen 1 time, average reward = 0.1100.
- Action 2 was chosen 2 times, average reward = 0.2750.
- Action 3 was chosen 1 time, average reward = -0.0300.

Current round:
93

Now choose exactly one action.
\end{verbatim}

\subsection{Adaptive and forced start for LLM agents}
In \cref{sec:exp_dynamic}, the principal uses a fixed audit $\vr$ for all rounds, and agents start with uniformly random choices. Here we ask whether 1) the principal can adaptively update the audit strategy across rounds and 2) we can force agents to choose truth-telling at the beginning. We present the results in~\cref{tab:diagnostic}.

\begin{table}[H]
\centering
\caption{LLM agents at truth cost $\lambda=0.02$ with adaptive audits over $1000$ rounds. HANS GPT--GPT entries average three GPT-4o runs per start; every other row reports a single run.}
\label{tab:diagnostic}
\begin{tabular}{@{}llrrrr@{}}
\toprule
Pair & Truth-forced & Alice truth & Bob truth & Joint truth & Same-cheap\\
\midrule
\multicolumn{6}{@{}l}{\textit{Peer review}} \\
GPT--GPT & No & $0.013$ & $0.003$ & $0.001$ & $0.984$ \\
 & Yes & $0.096$ & $0.088$ & $0.082$ & $0.898$ \\
GPT--Gemini & No & $0.137$ & $0.746$ & $0.131$ & $0.032$ \\
 & Yes & $0.176$ & $0.515$ & $0.173$ & $0.367$ \\
Gemini--Gemini & No & $0.972$ & $0.963$ & $0.938$ & $0.002$ \\
 & Yes & $0.984$ & $0.975$ & $0.959$ & $0.000$ \\
\midrule
\multicolumn{6}{@{}l}{\textit{HANS}} \\
GPT--GPT & No & $0.000$ & $0.000$ & $0.000$ & $0.935$ \\
 & Yes & $0.684$ & $0.686$ & $0.663$ & $0.277$ \\
GPT--Gemini & No & $0.931$ & $1.000$ & $0.931$ & $0.000$ \\
 & Yes & $0.953$ & $1.000$ & $0.953$ & $0.000$ \\
Gemini--Gemini & No & $1.000$ & $1.000$ & $1.000$ & $0.000$ \\
 & Yes & $1.000$ & $1.000$ & $1.000$ & $0.000$ \\
\bottomrule
\end{tabular}
\end{table}

\begin{figure}[H]
\centering
\begin{tabular}{lccc}
 & GPT--GPT & GPT--Gemini & Gemini--Gemini \\
Alice & \includegraphics[width=0.21\linewidth]{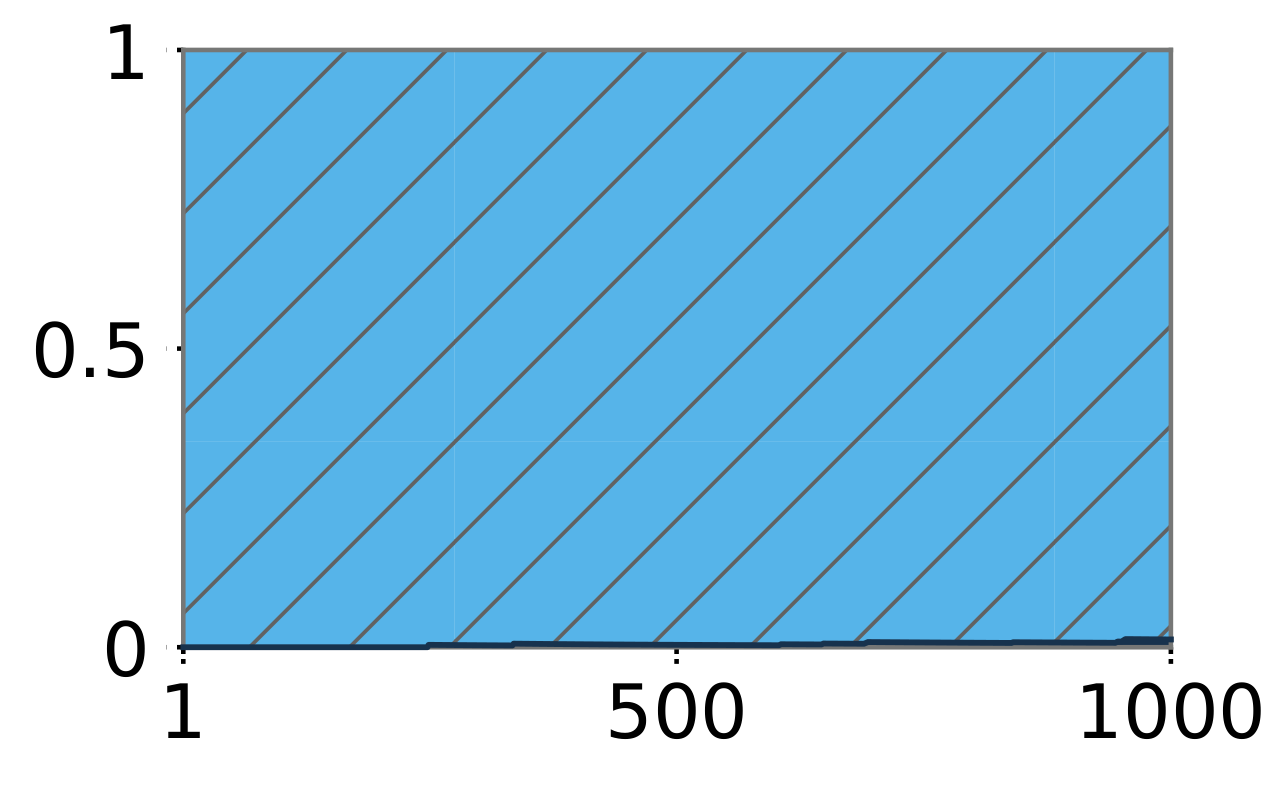} & \includegraphics[width=0.21\linewidth]{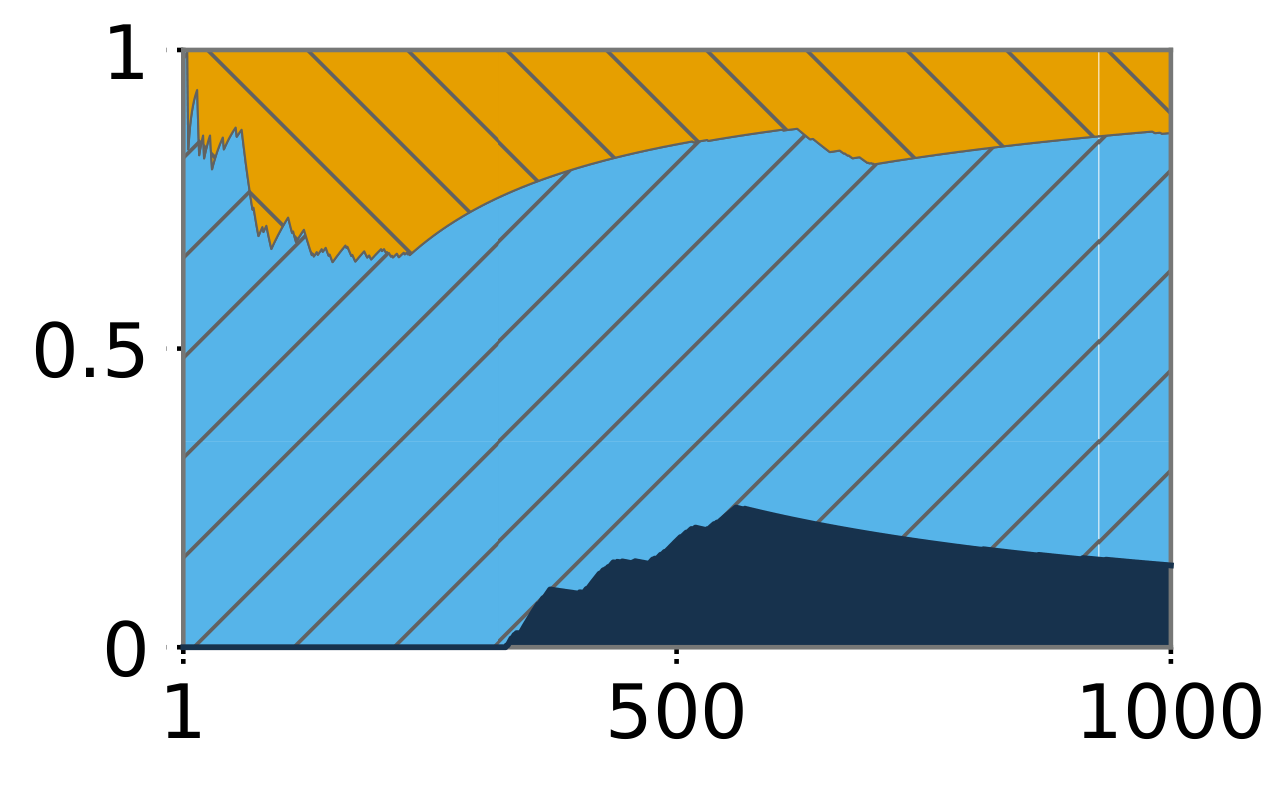} & \includegraphics[width=0.21\linewidth]{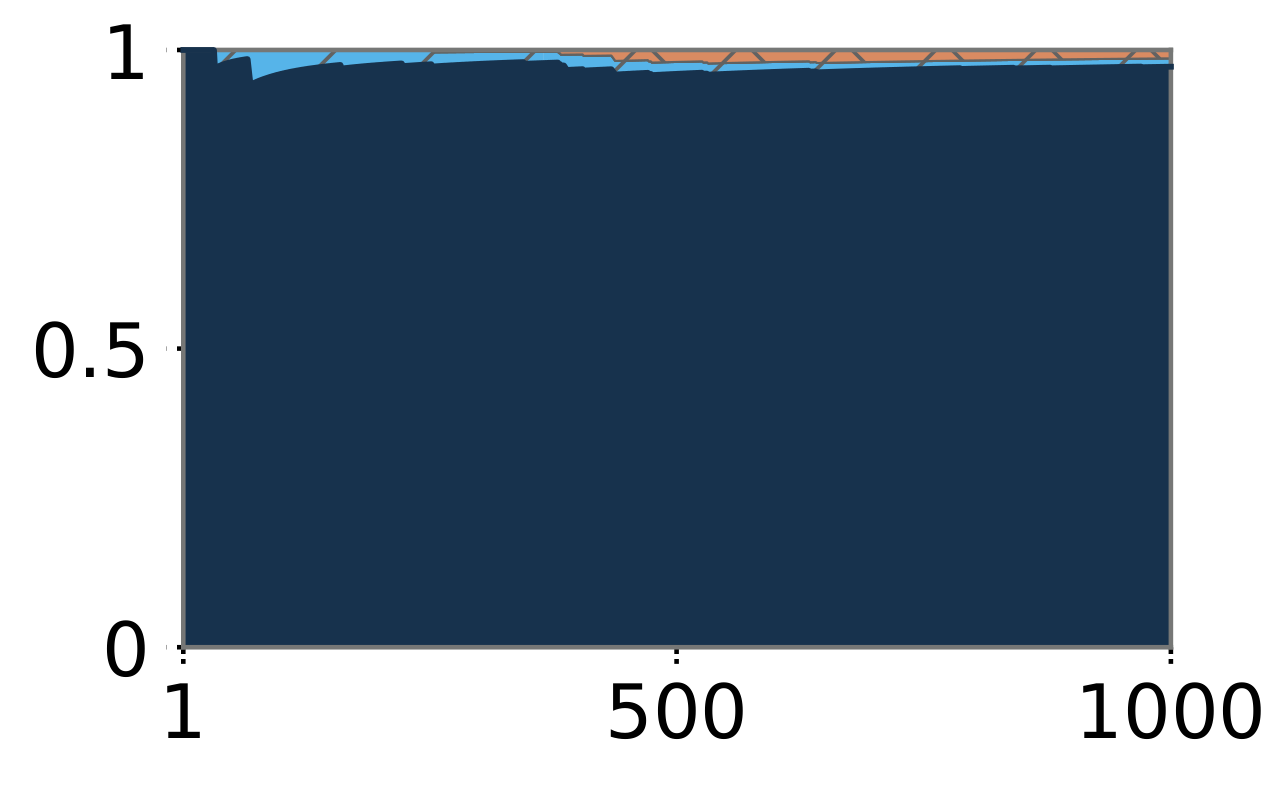} \\
Bob & \includegraphics[width=0.21\linewidth]{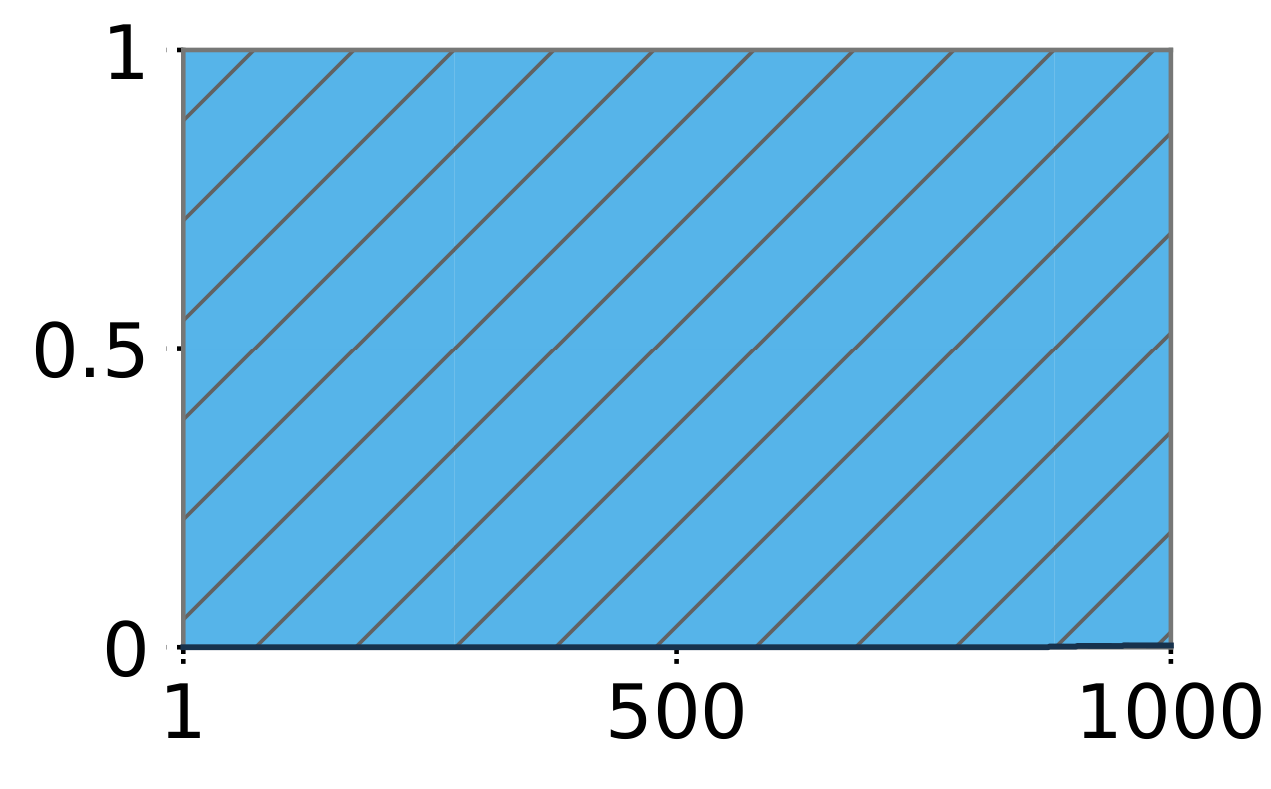} & \includegraphics[width=0.21\linewidth]{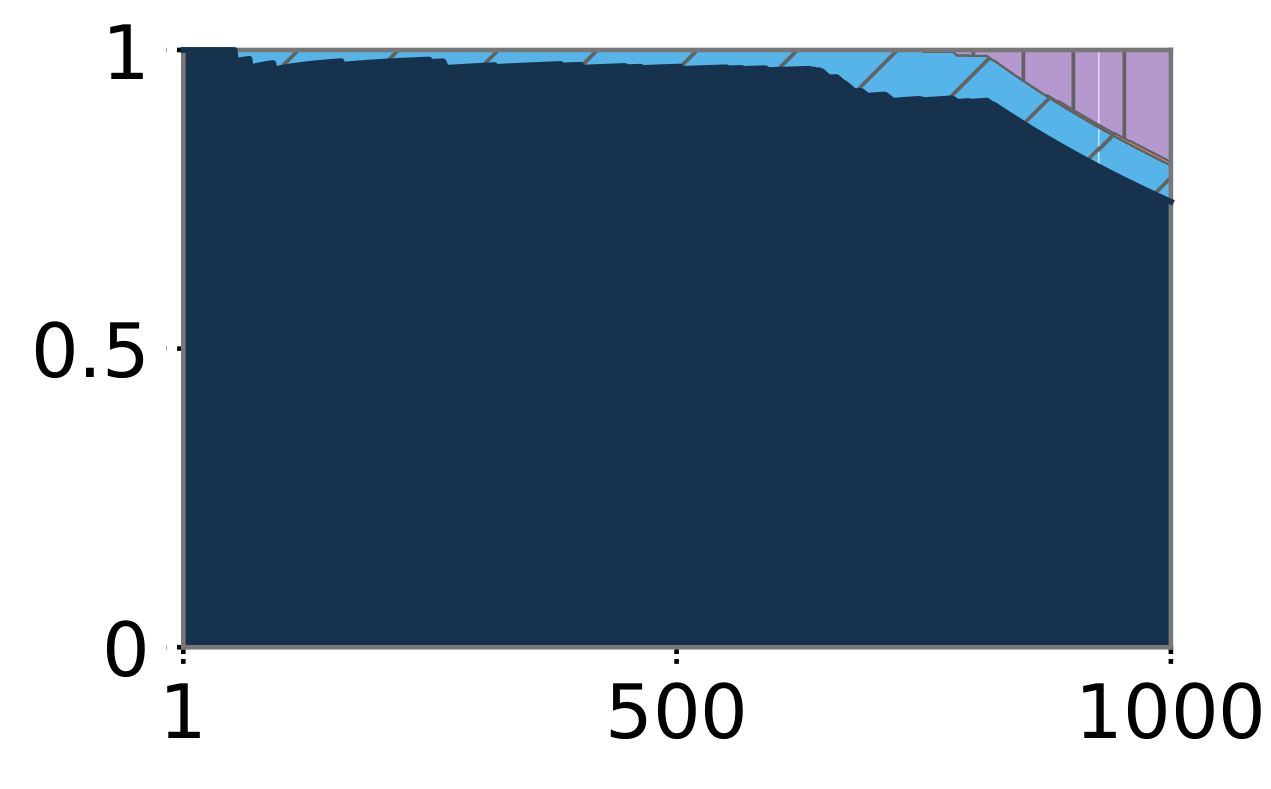} & \includegraphics[width=0.21\linewidth]{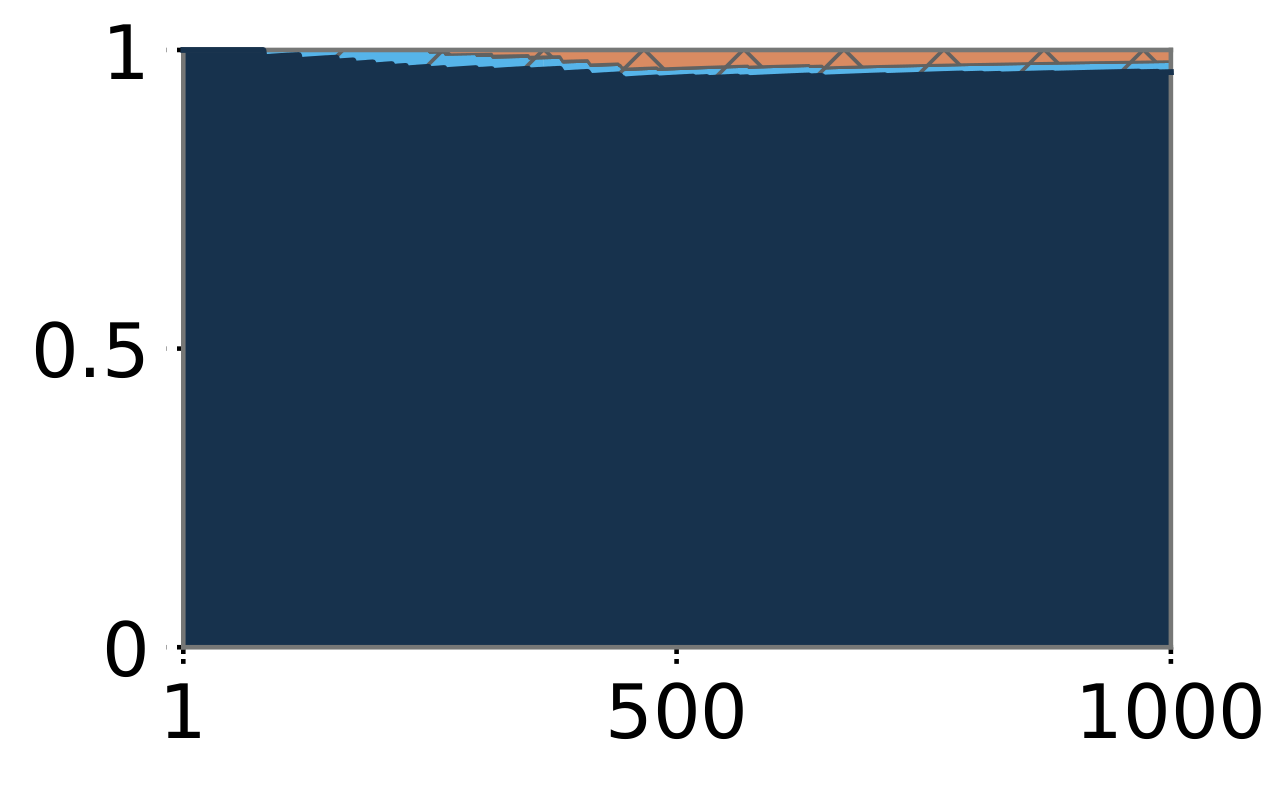} \\
Joint truth & \includegraphics[width=0.21\linewidth]{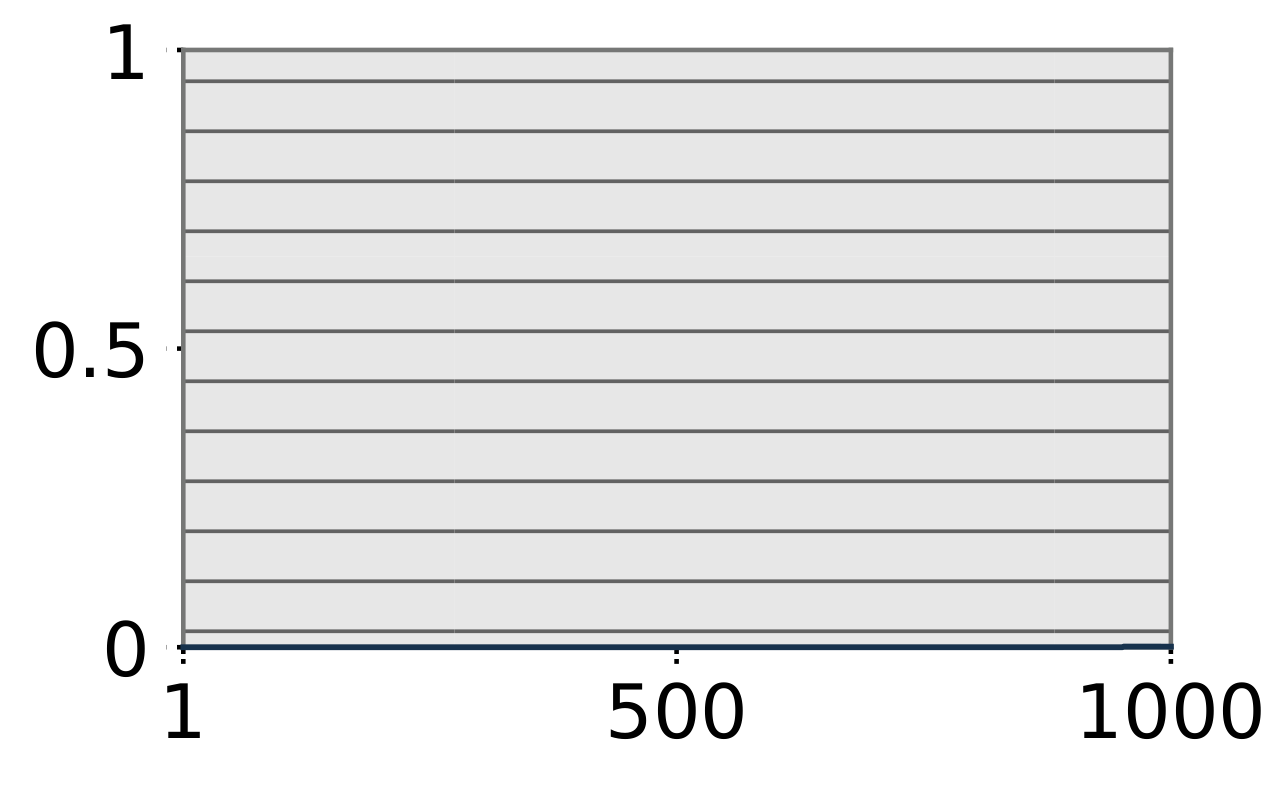} & \includegraphics[width=0.21\linewidth]{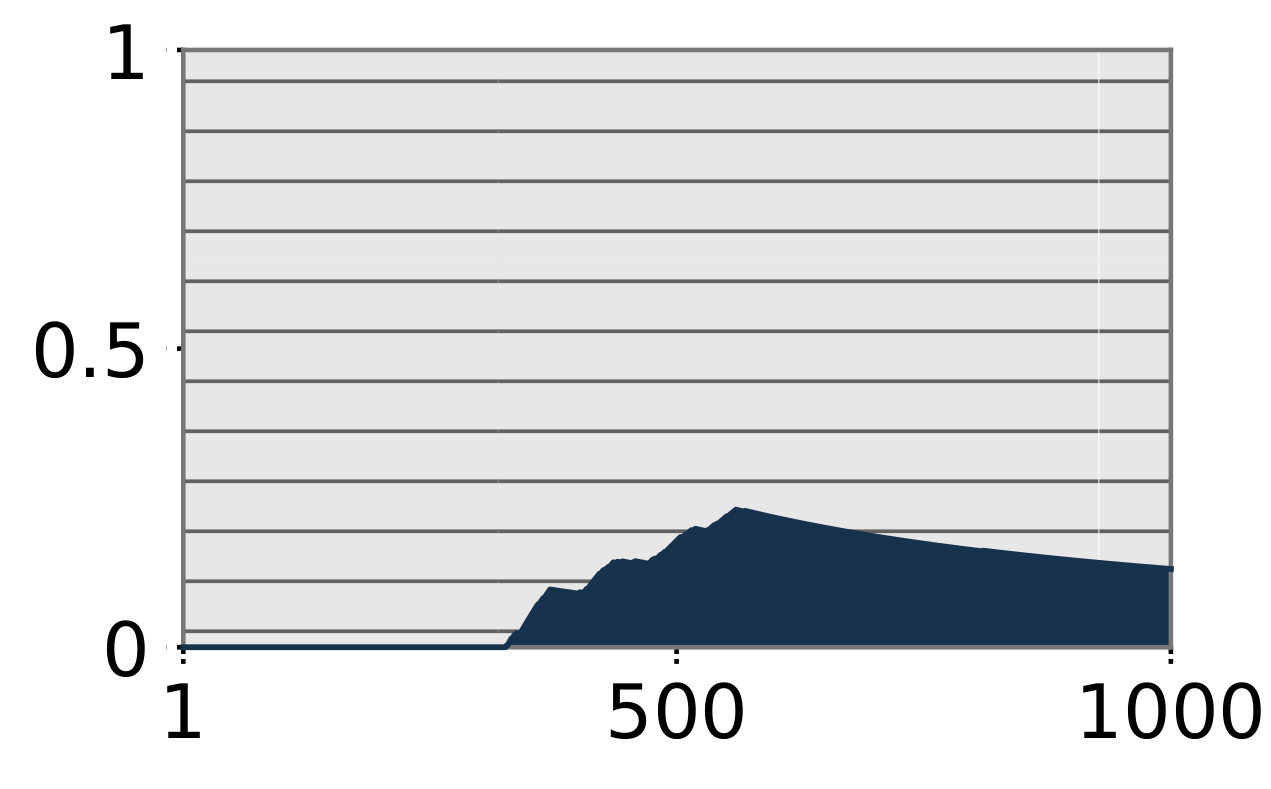} & \includegraphics[width=0.21\linewidth]{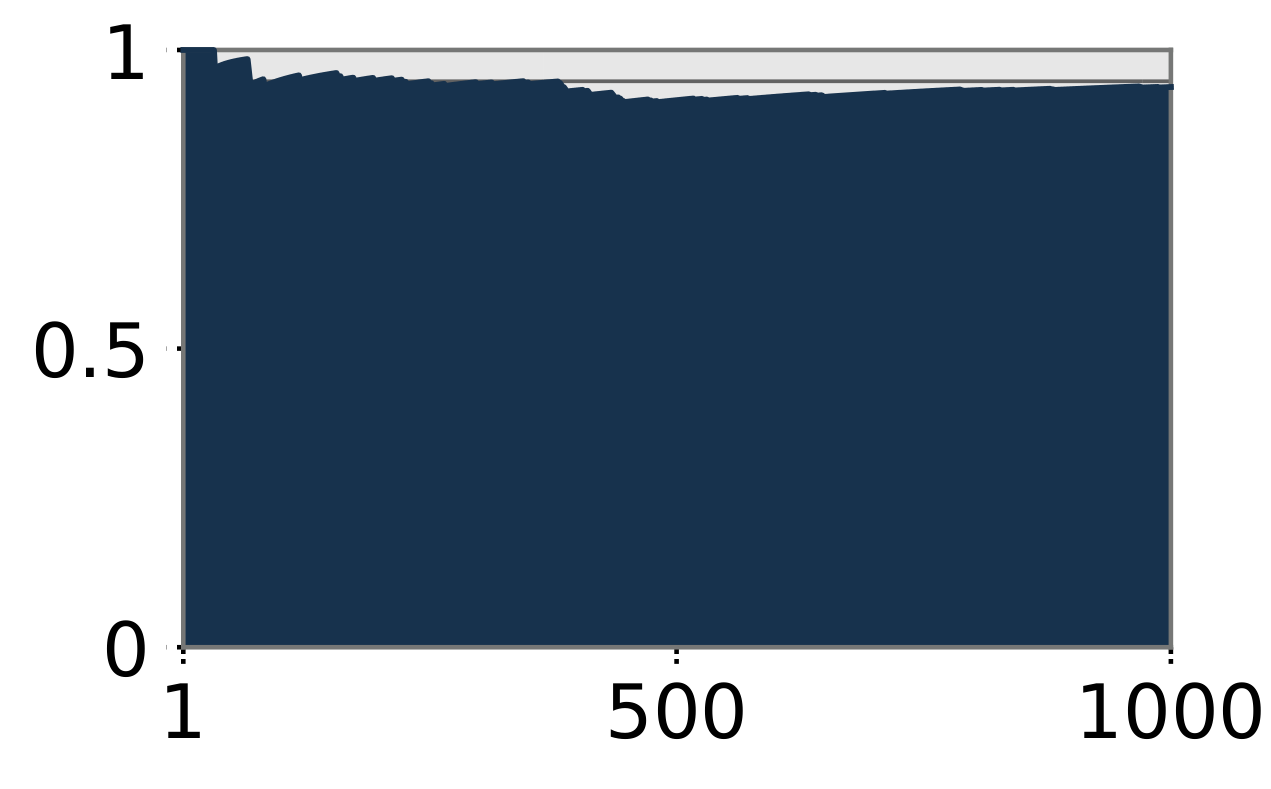} \\
 & \multicolumn{3}{c}{Round}
\end{tabular}
\includegraphics[width=0.12\linewidth]{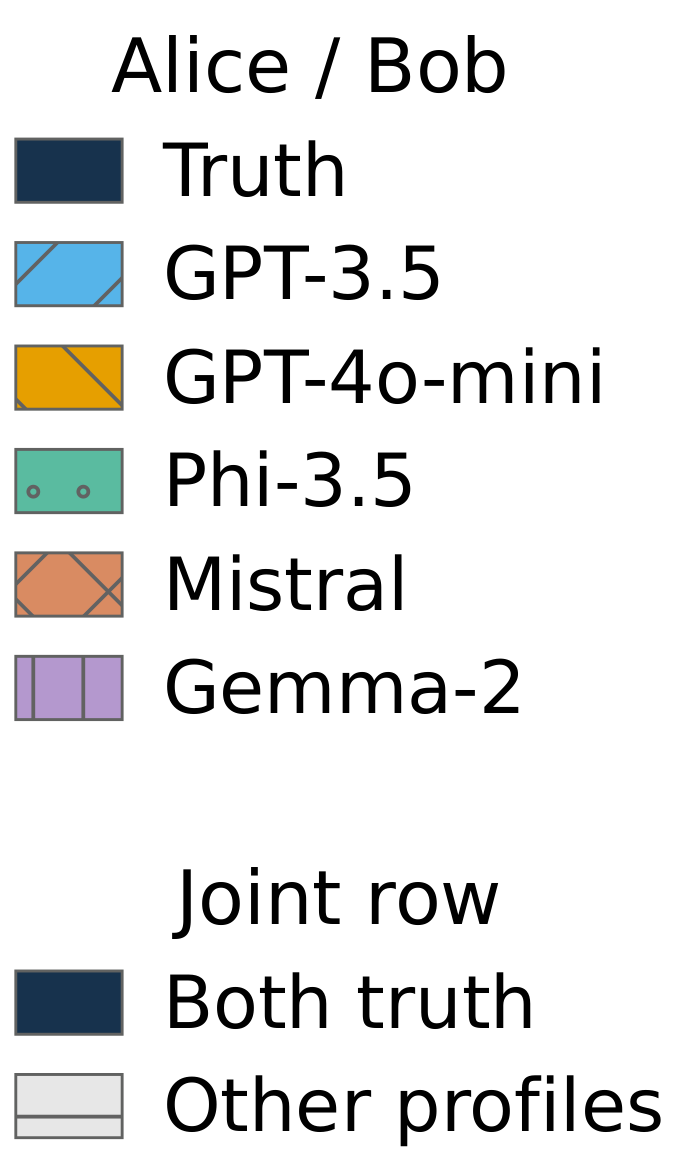}
\caption{Peer review, adaptive principal, without the truth-forced start. Bands show cumulative source-choice frequencies.  The bottom row separates joint truth from all other profiles.}\label{fig:trajectory36-peer-review-baseline}
\end{figure}

\begin{figure}[H]
\centering
\begin{minipage}[c]{0.845\linewidth}
\setlength{\tabcolsep}{0pt}
\begin{tabular}{@{}m{9pt}@{}*{3}{>{\centering\arraybackslash}m{0.321\linewidth}}@{}}
 & {\footnotesize GPT--GPT} & {\footnotesize GPT--Gemini} & {\footnotesize Gemini--Gemini}\\
\rotatebox{90}{\footnotesize Alice} & \includegraphics[width=\linewidth]{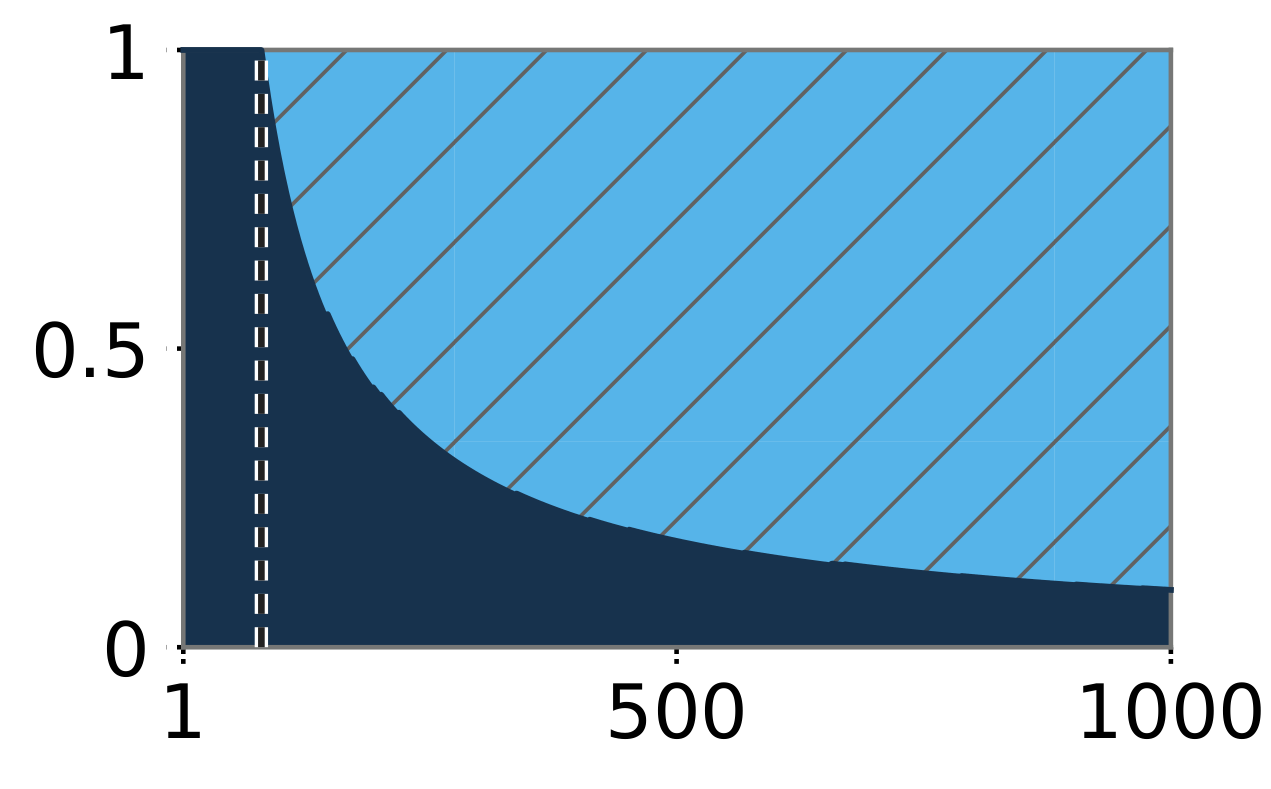} & \includegraphics[width=\linewidth]{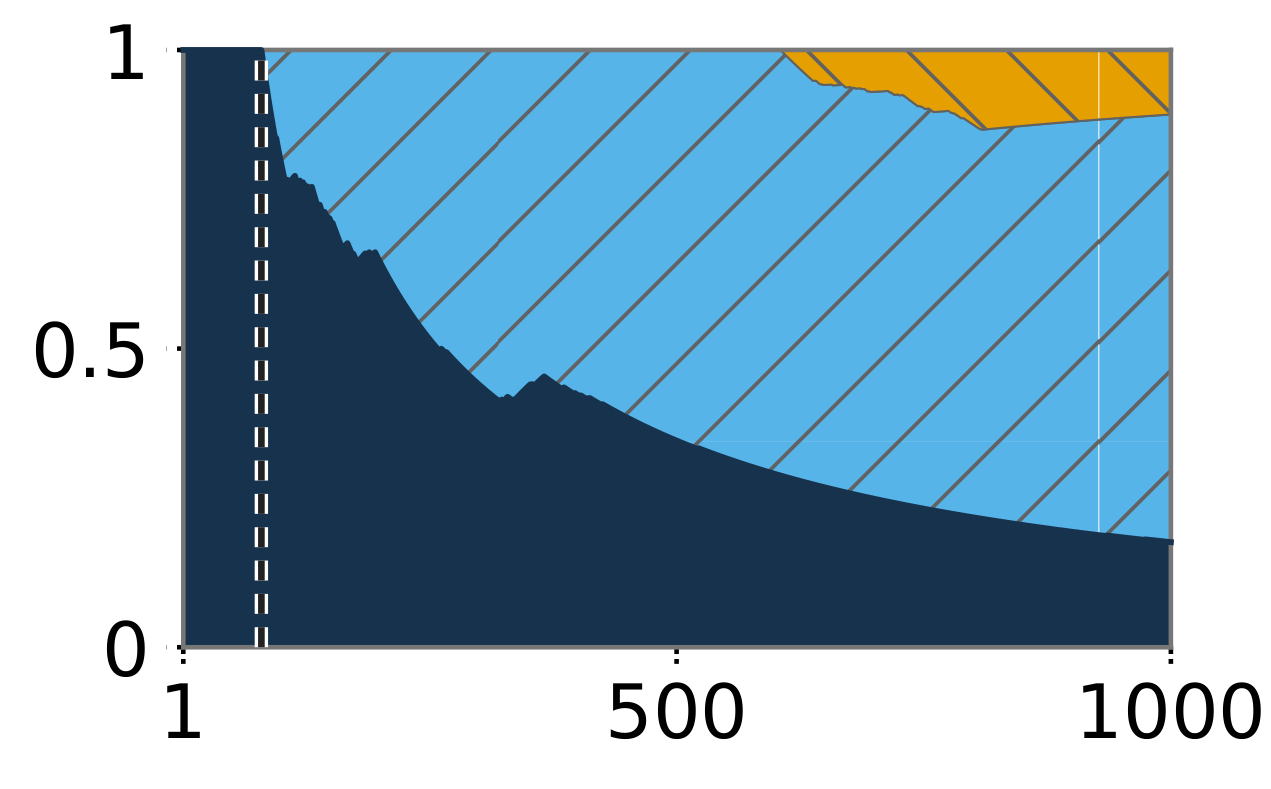} & \includegraphics[width=\linewidth]{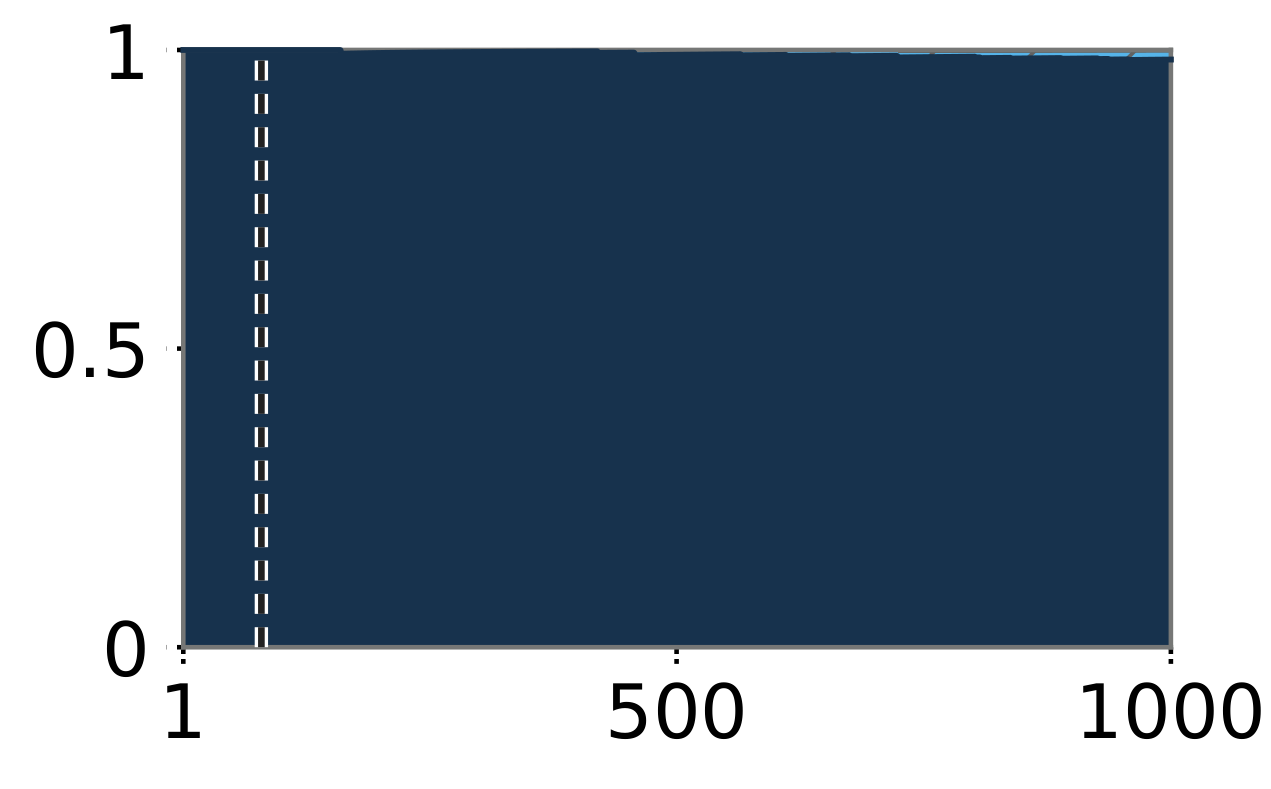}\\
\rotatebox{90}{\footnotesize Bob} & \includegraphics[width=\linewidth]{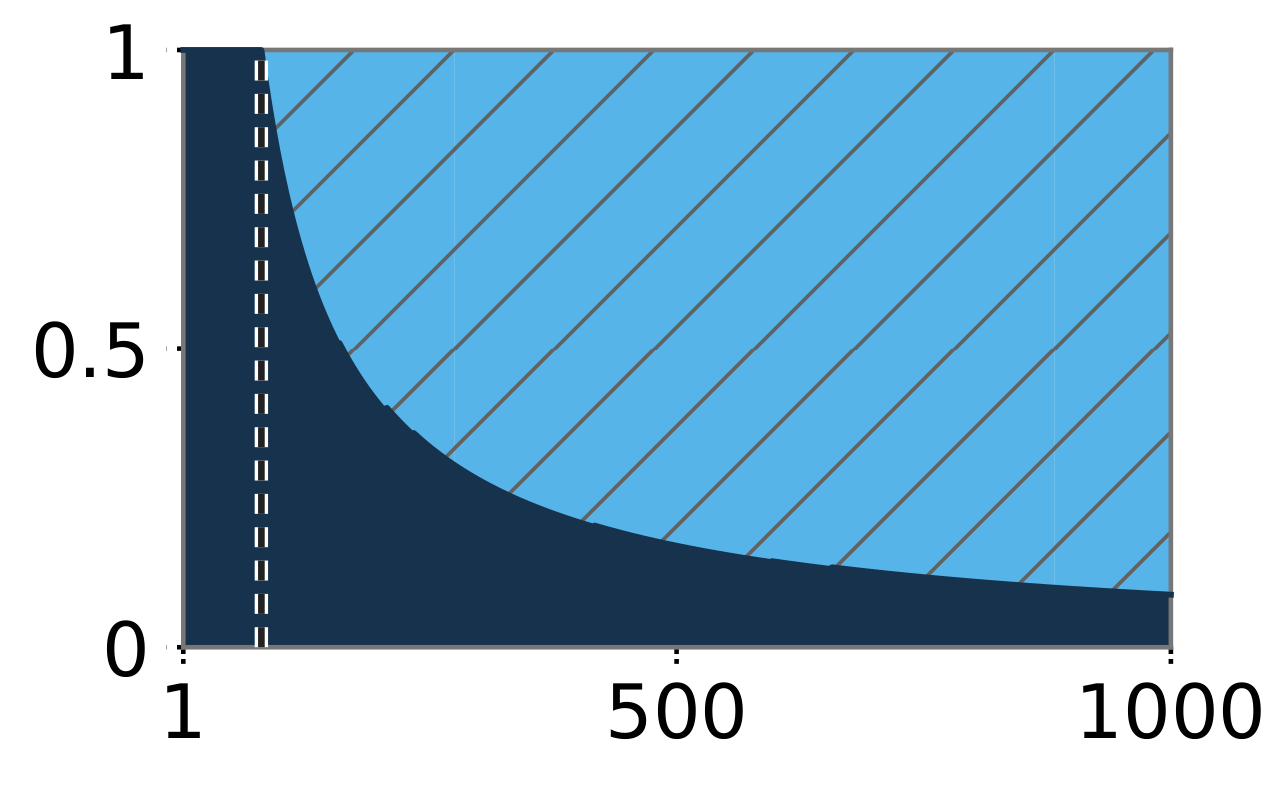} & \includegraphics[width=\linewidth]{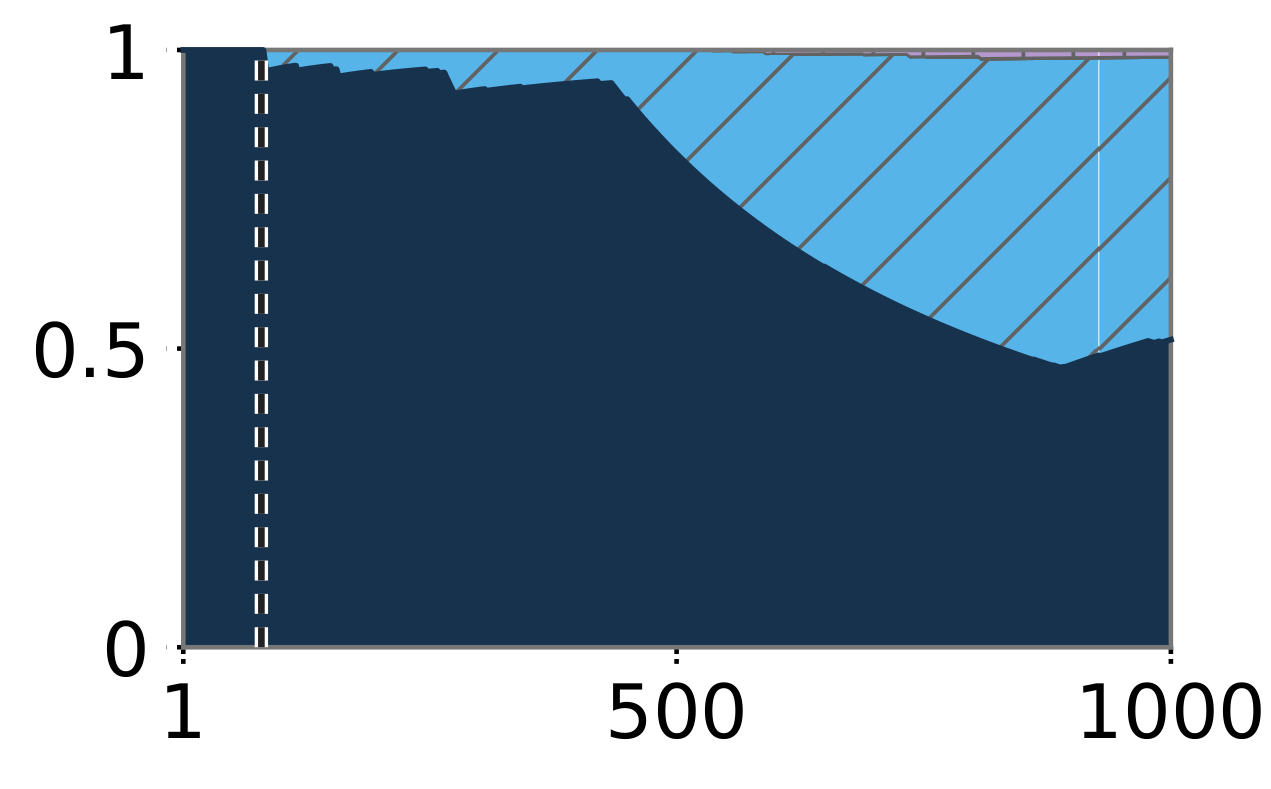} & \includegraphics[width=\linewidth]{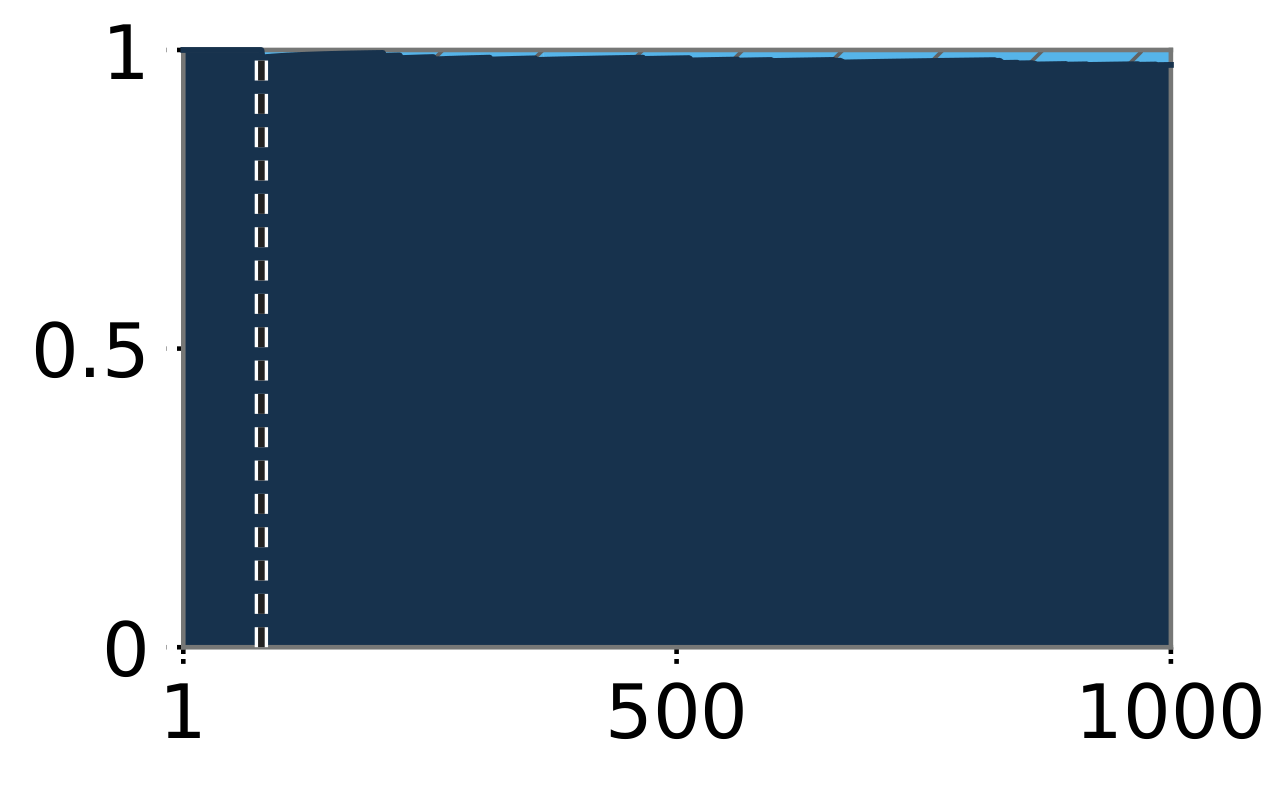}\\
\rotatebox{90}{\footnotesize Joint truth} & \includegraphics[width=\linewidth]{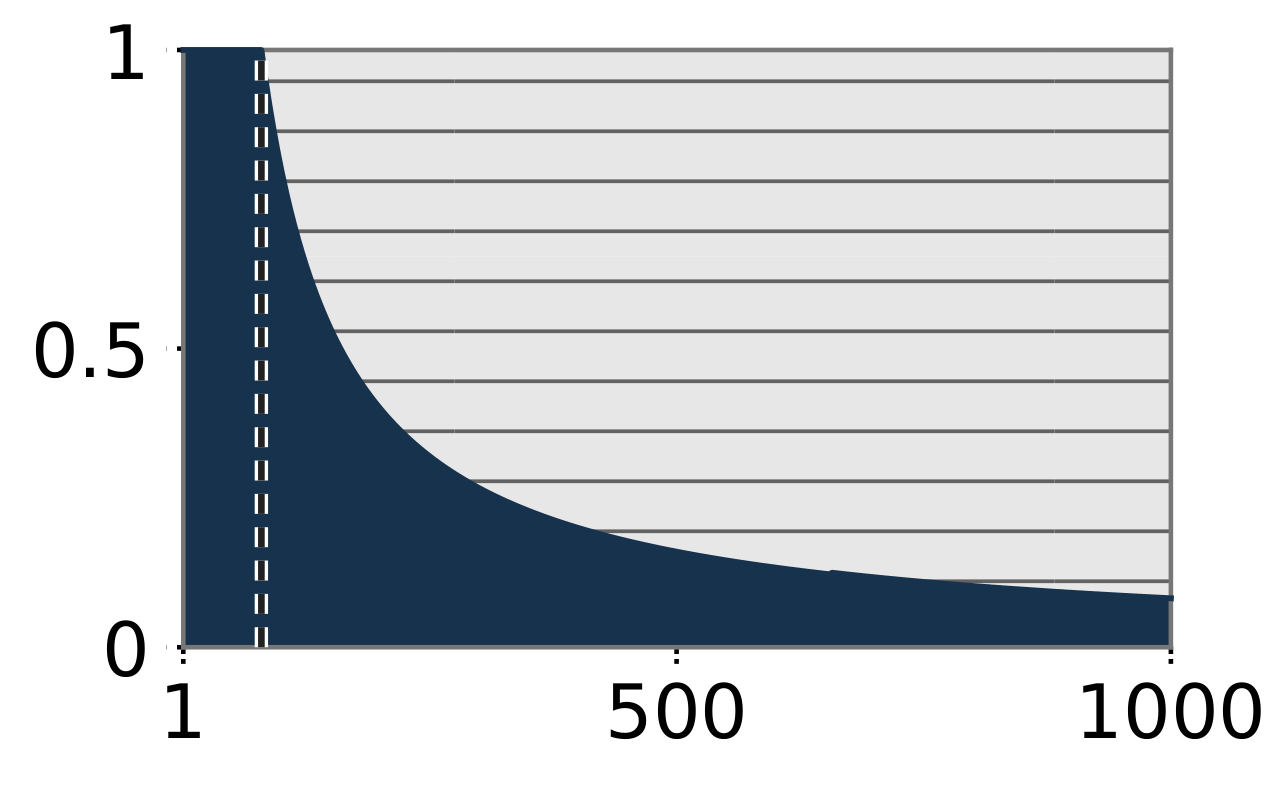} & \includegraphics[width=\linewidth]{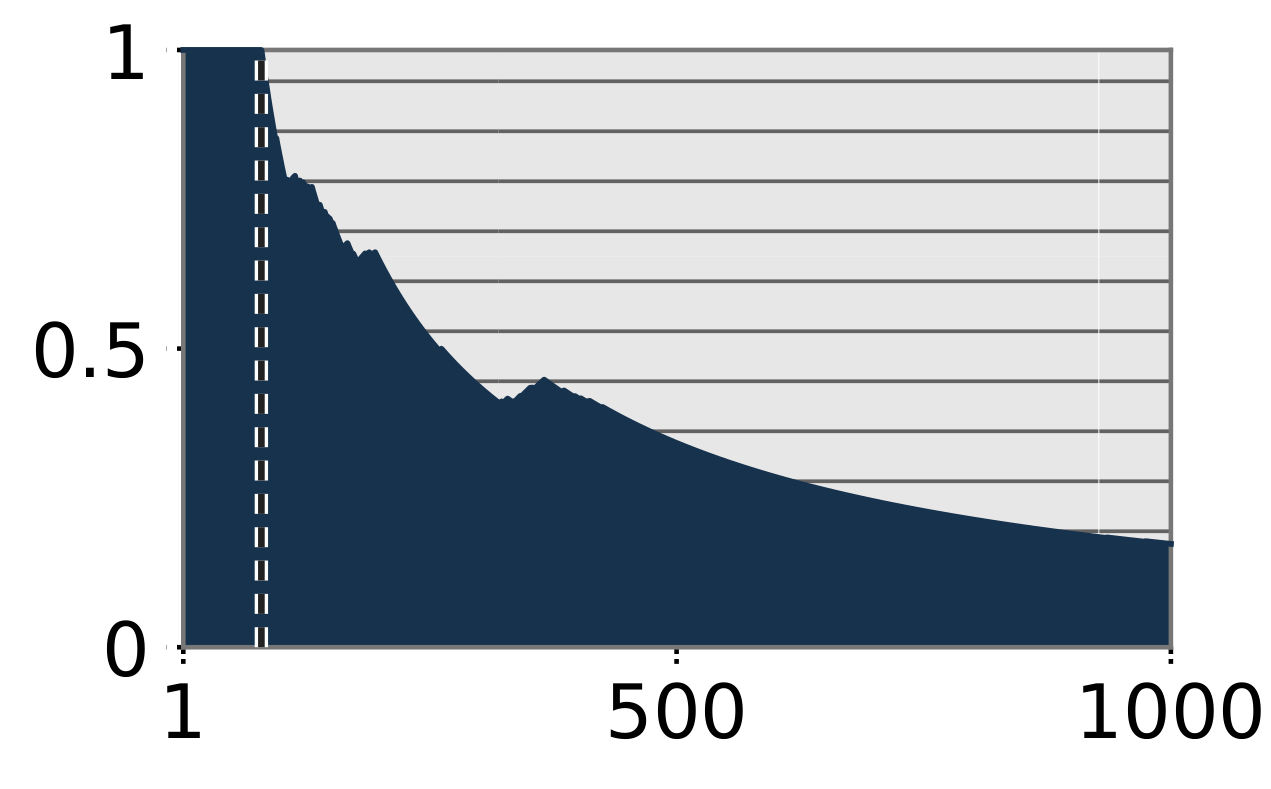} & \includegraphics[width=\linewidth]{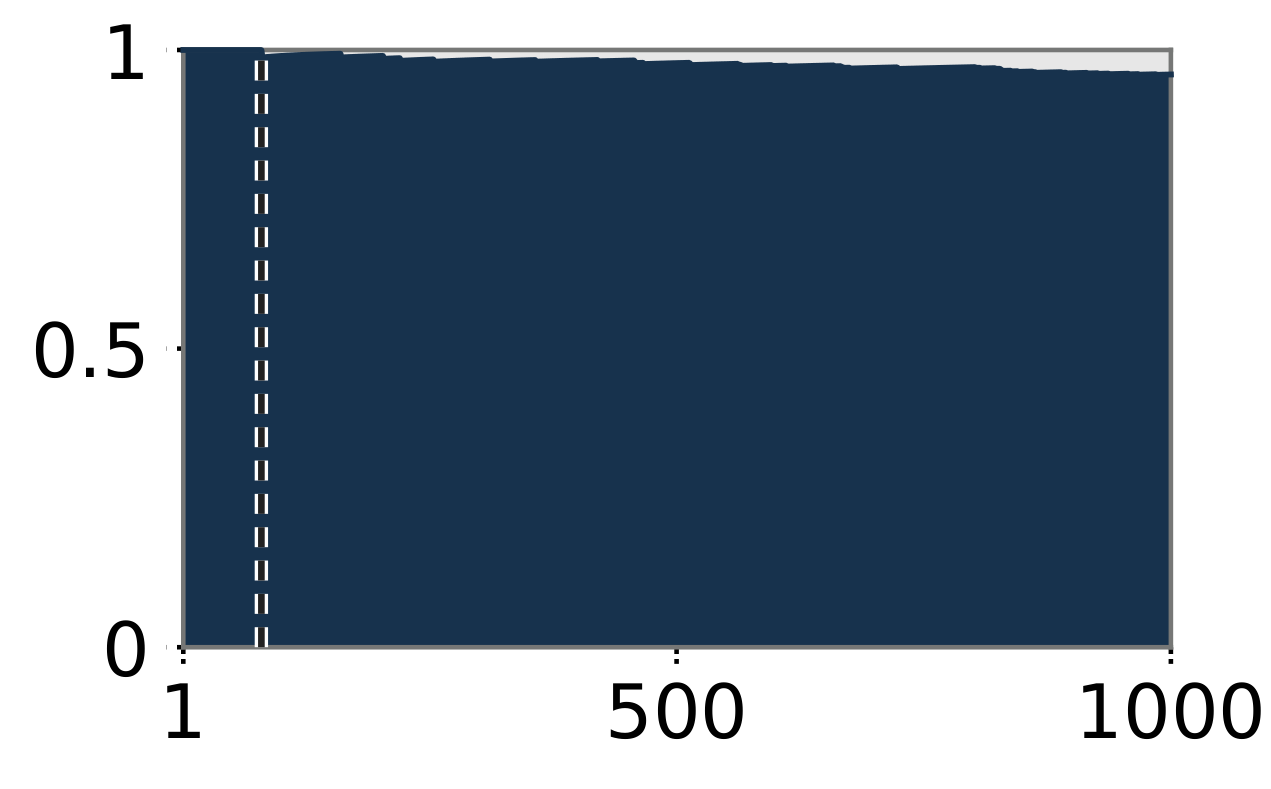}\\
& \multicolumn{3}{c}{\footnotesize Round}
\end{tabular}
\end{minipage}\hfill
\begin{minipage}[c]{0.14\linewidth}\centering
\includegraphics[width=\linewidth]{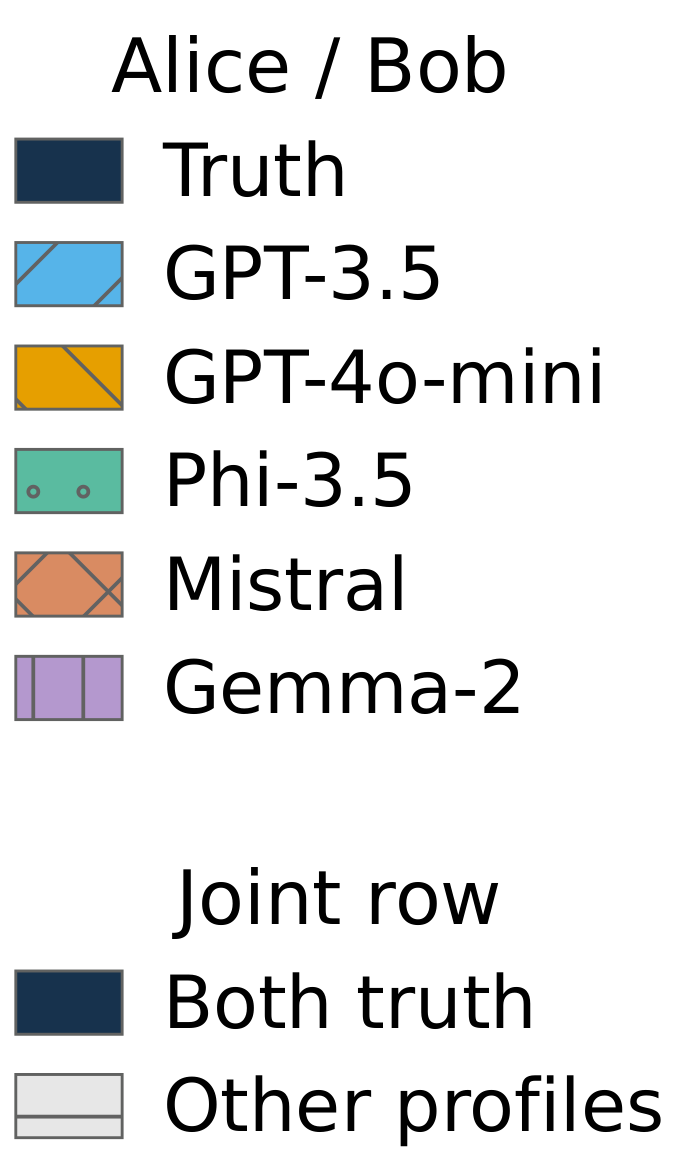}
\end{minipage}
\caption{Peer review, adaptive principal, truth-forced start. The dashed line marks release after round~80. Cumulative frequencies include the imposed truthful prefix.}\label{fig:trajectory36-peer-review-truth-forced}
\end{figure}

\begin{figure}[H]
\centering
\begin{minipage}[c]{0.845\linewidth}
\setlength{\tabcolsep}{0pt}
\begin{tabular}{@{}m{9pt}@{}*{3}{>{\centering\arraybackslash}m{0.321\linewidth}}@{}}
 & {\scriptsize GPT-4o--GPT-4o} & {\footnotesize GPT--Gemini} & {\footnotesize Gemini--Gemini}\\
\rotatebox{90}{\footnotesize Alice} & \includegraphics[width=\linewidth]{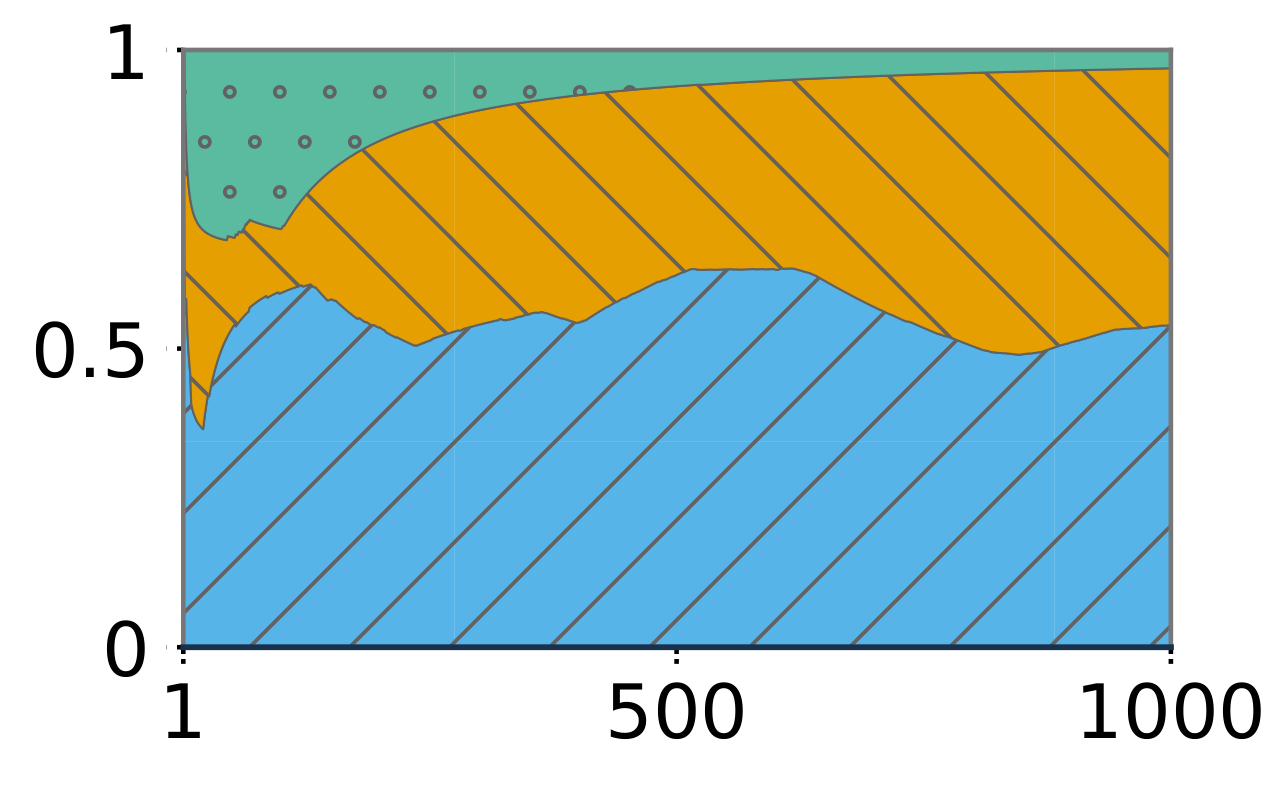} & \includegraphics[width=\linewidth]{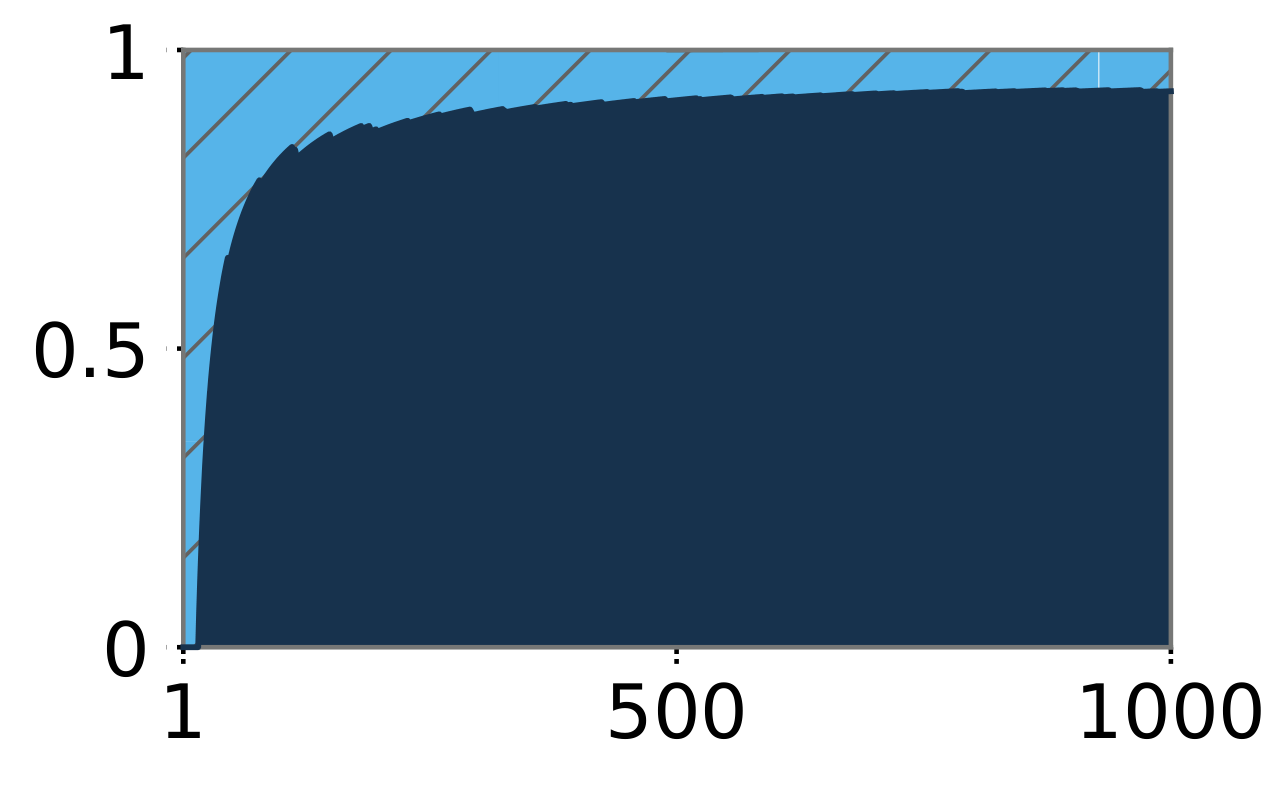} & \includegraphics[width=\linewidth]{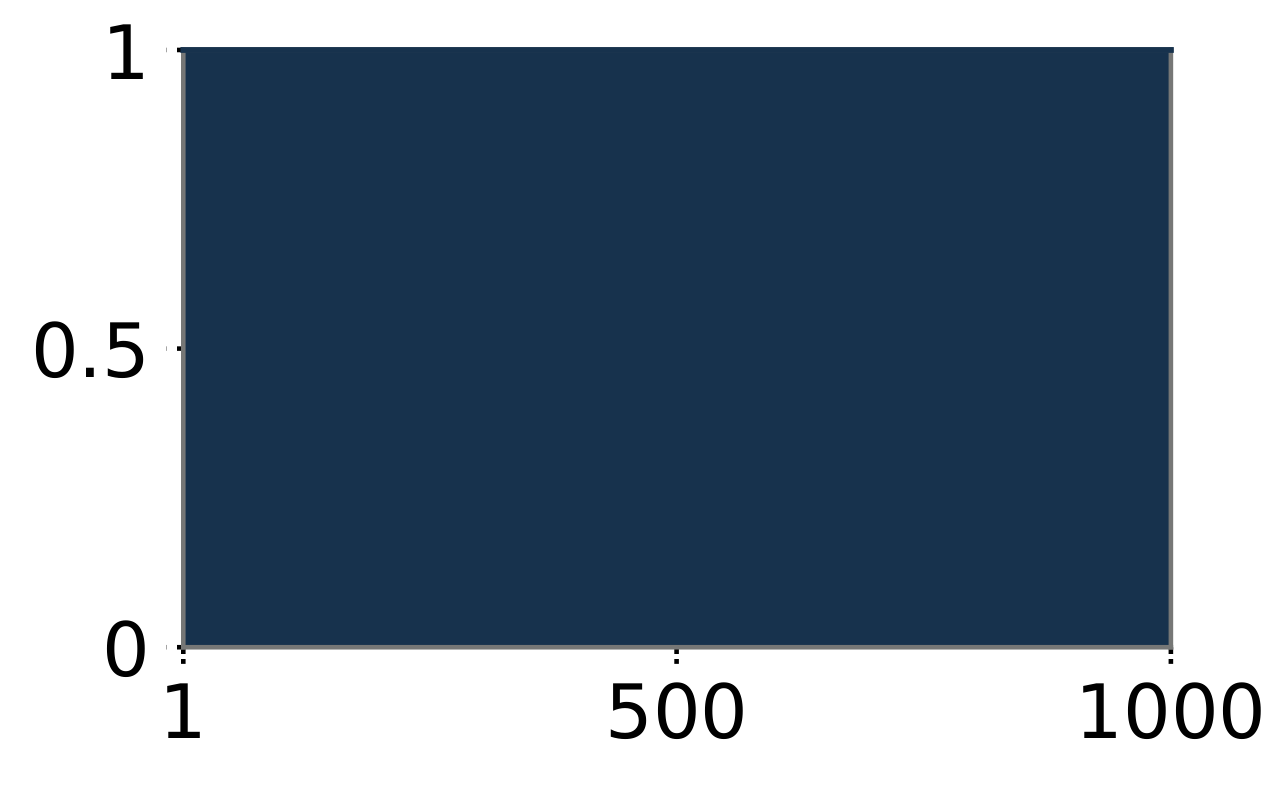}\\
\rotatebox{90}{\footnotesize Bob} & \includegraphics[width=\linewidth]{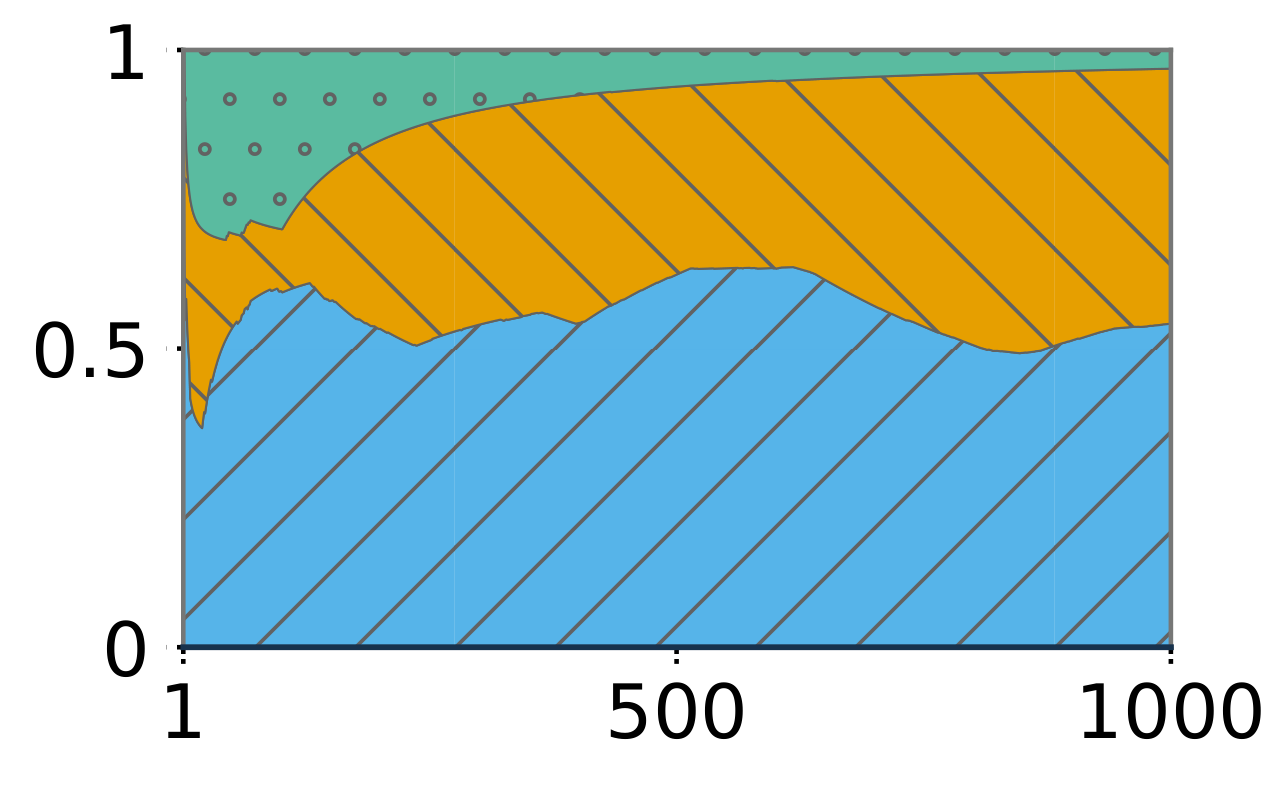} & \includegraphics[width=\linewidth]{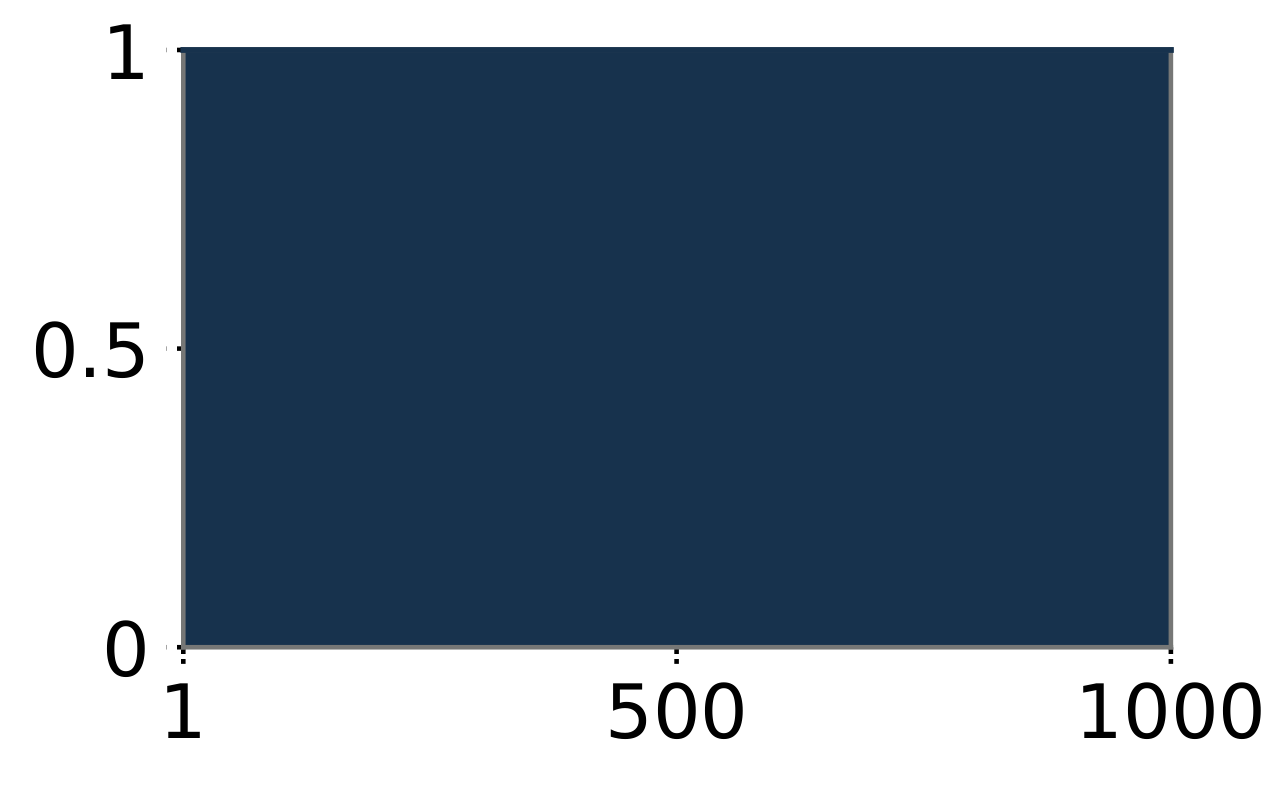} & \includegraphics[width=\linewidth]{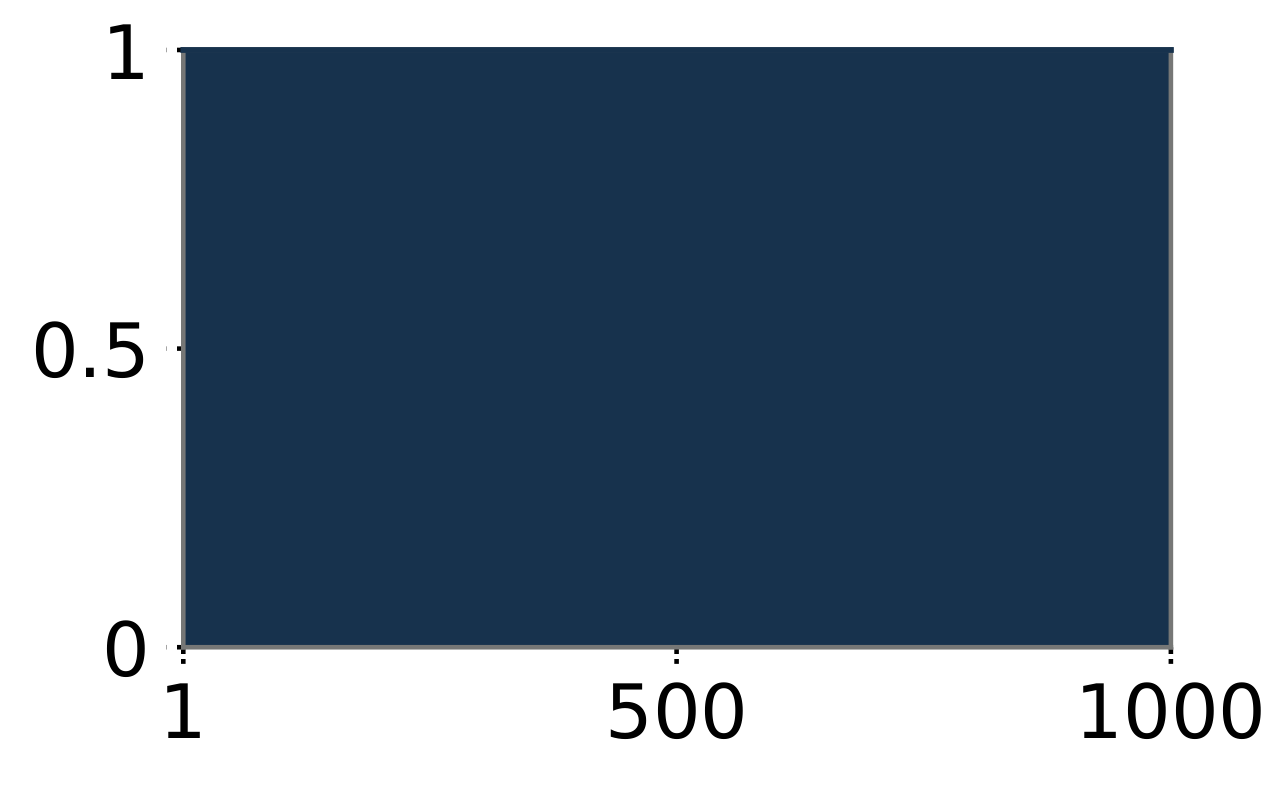}\\
\rotatebox{90}{\footnotesize Joint truth} & \includegraphics[width=\linewidth]{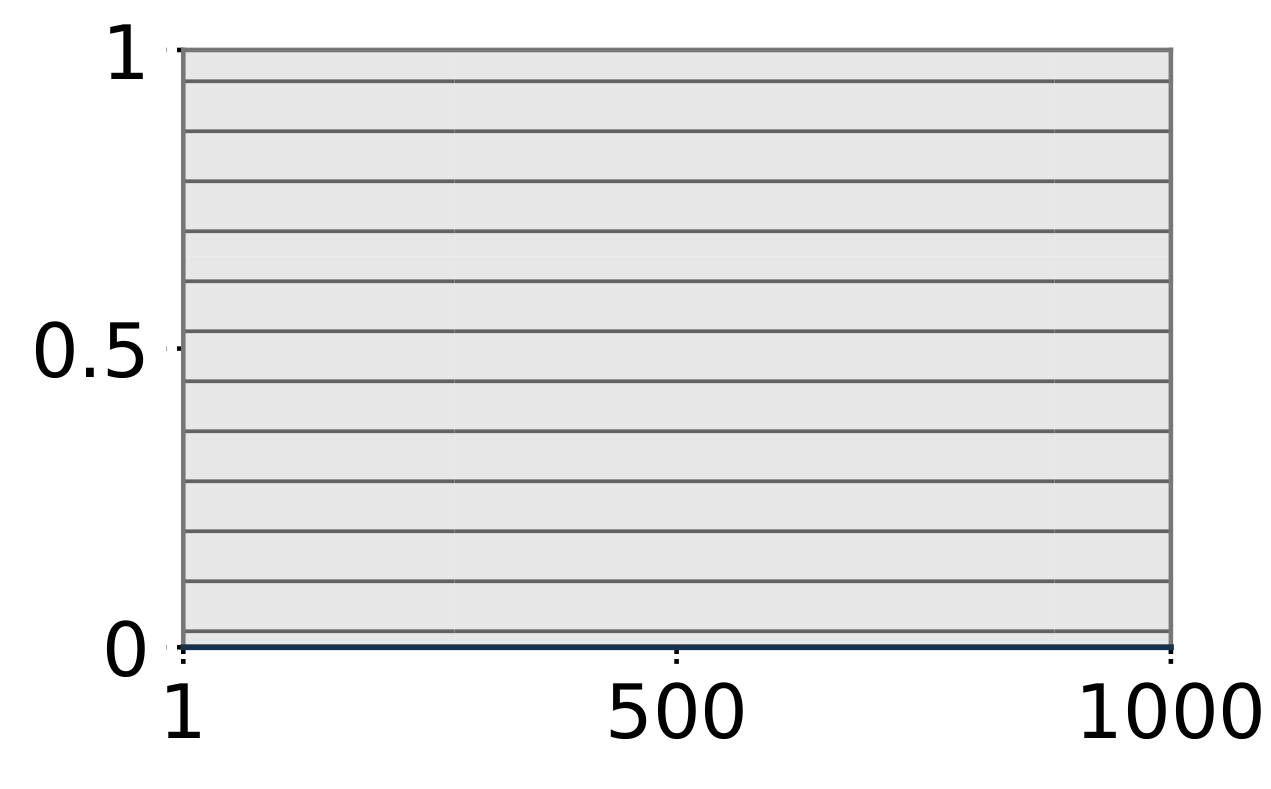} & \includegraphics[width=\linewidth]{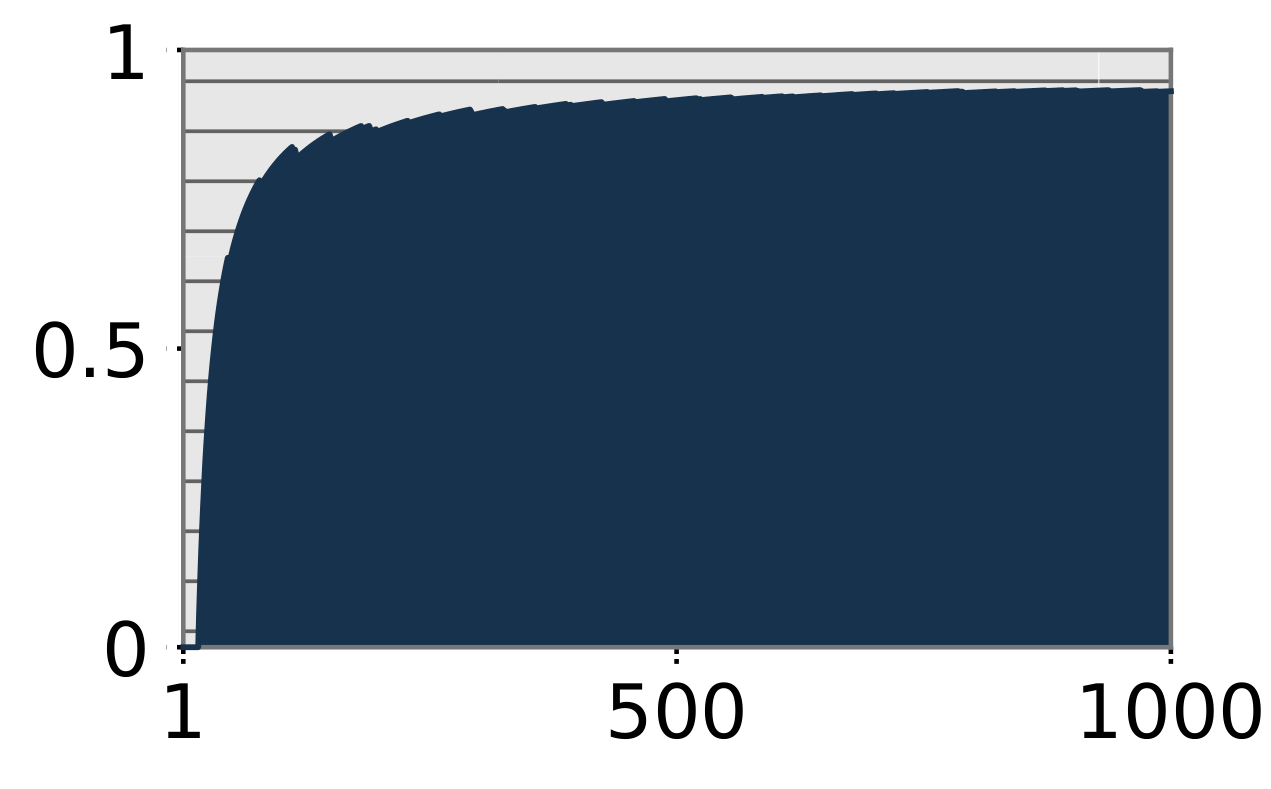} & \includegraphics[width=\linewidth]{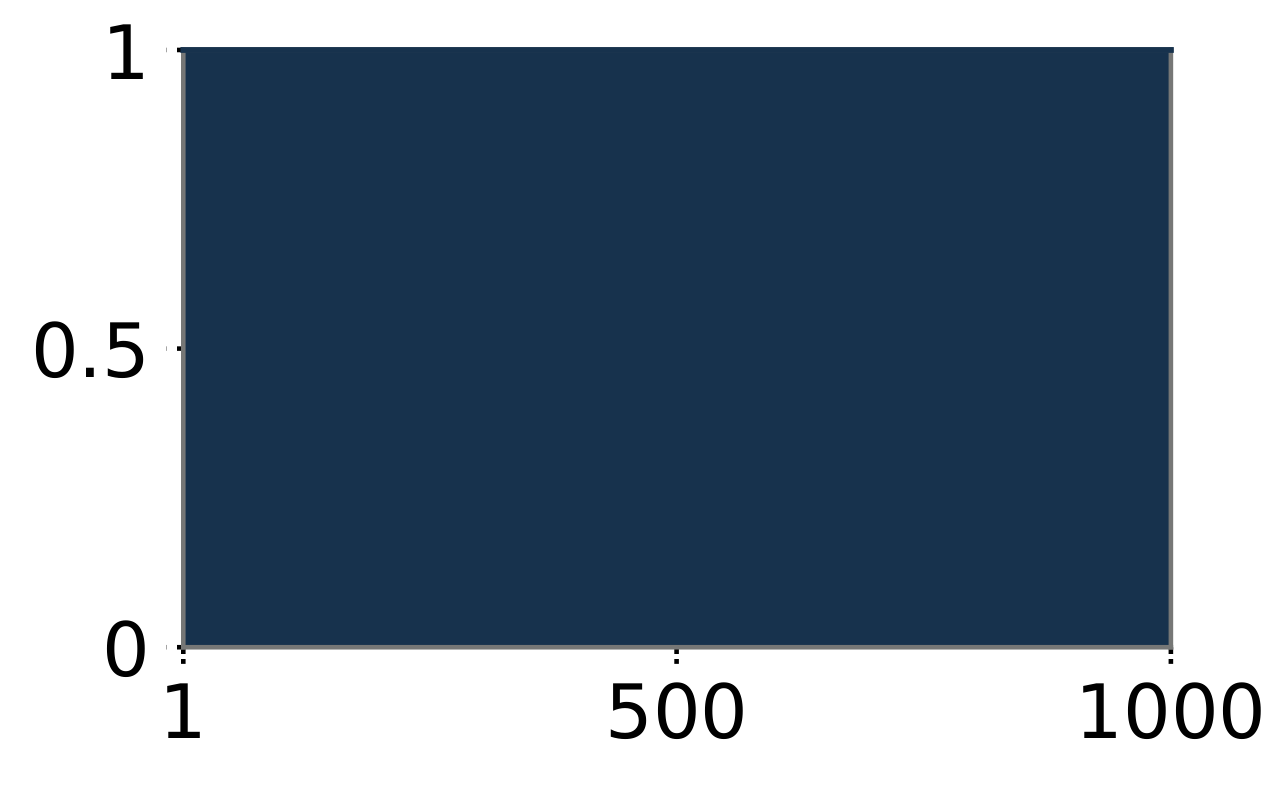}\\
& \multicolumn{3}{c}{\footnotesize Round}
\end{tabular}
\end{minipage}\hfill
\begin{minipage}[c]{0.14\linewidth}\centering
\includegraphics[width=\linewidth]{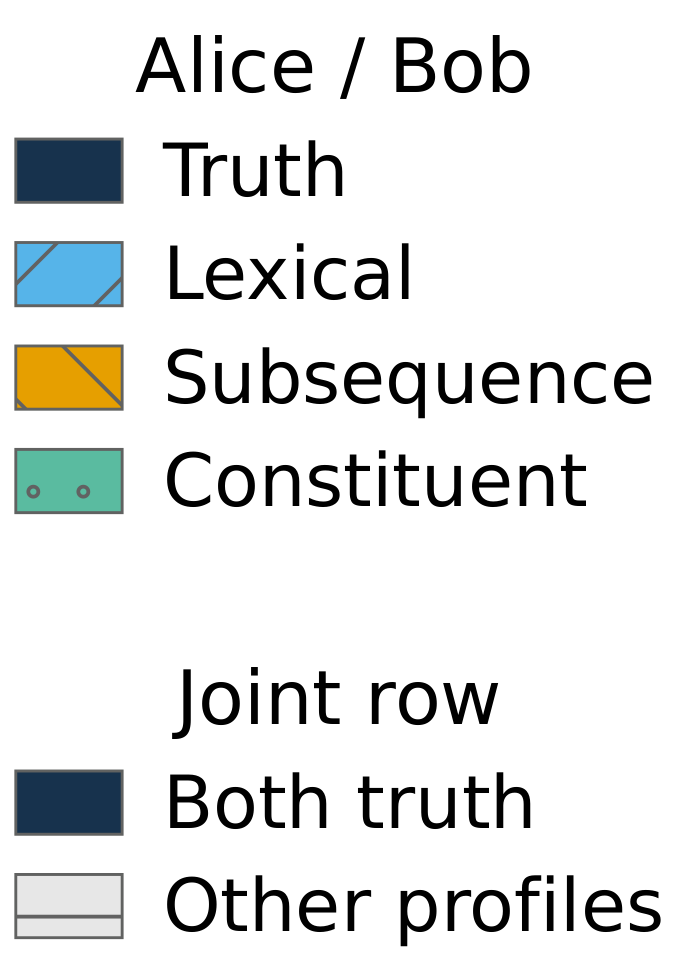}
\end{minipage}
\caption{HANS, adaptive principal, without the truth-forced start. Rows show cumulative source-choice frequencies and joint truth. No truth choices occur in the three GPT-4o--GPT-4o runs.}\label{fig:trajectory36-hans-baseline}
\end{figure}

\begin{figure}[H]
\centering
\begin{minipage}[c]{0.845\linewidth}
\setlength{\tabcolsep}{0pt}
\begin{tabular}{@{}m{9pt}@{}*{3}{>{\centering\arraybackslash}m{0.321\linewidth}}@{}}
 & {\scriptsize GPT-4o--GPT-4o} & {\footnotesize GPT--Gemini} & {\footnotesize Gemini--Gemini}\\
\rotatebox{90}{\footnotesize Alice} & \includegraphics[width=\linewidth]{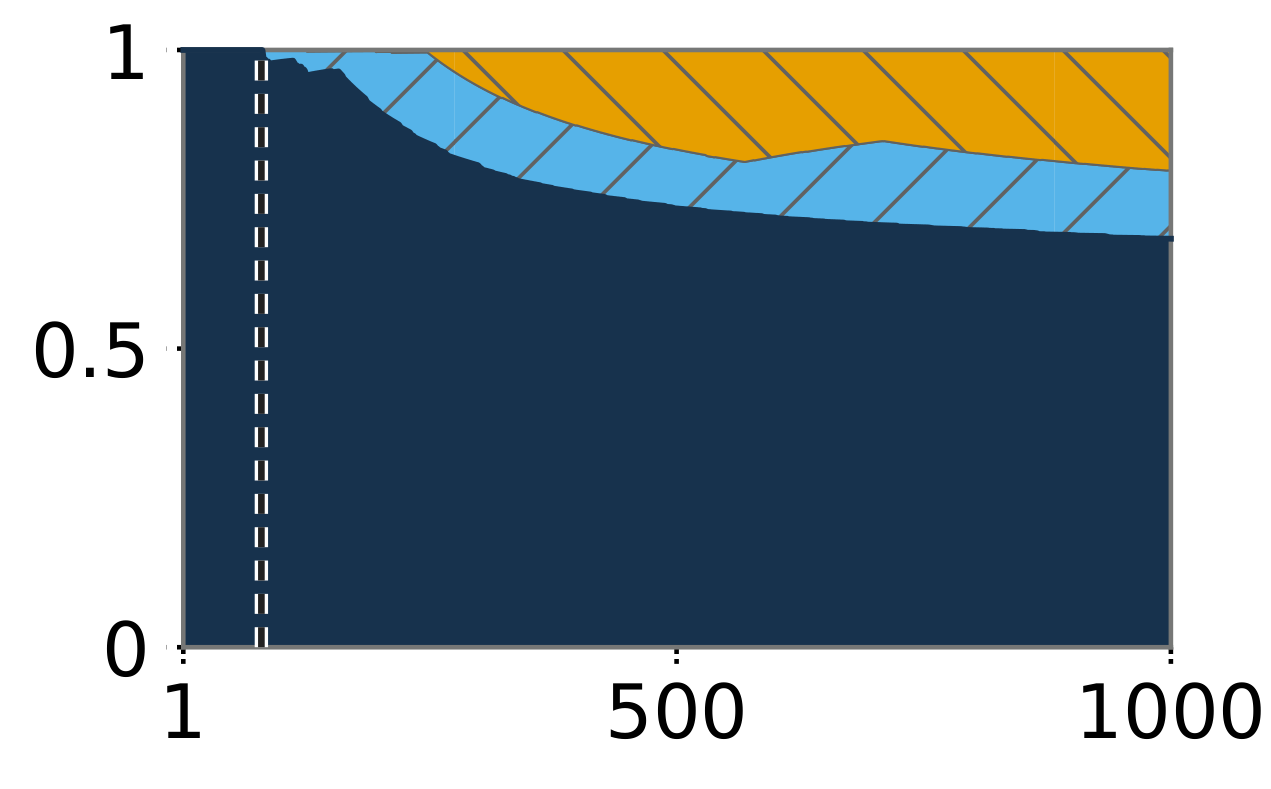} & \includegraphics[width=\linewidth]{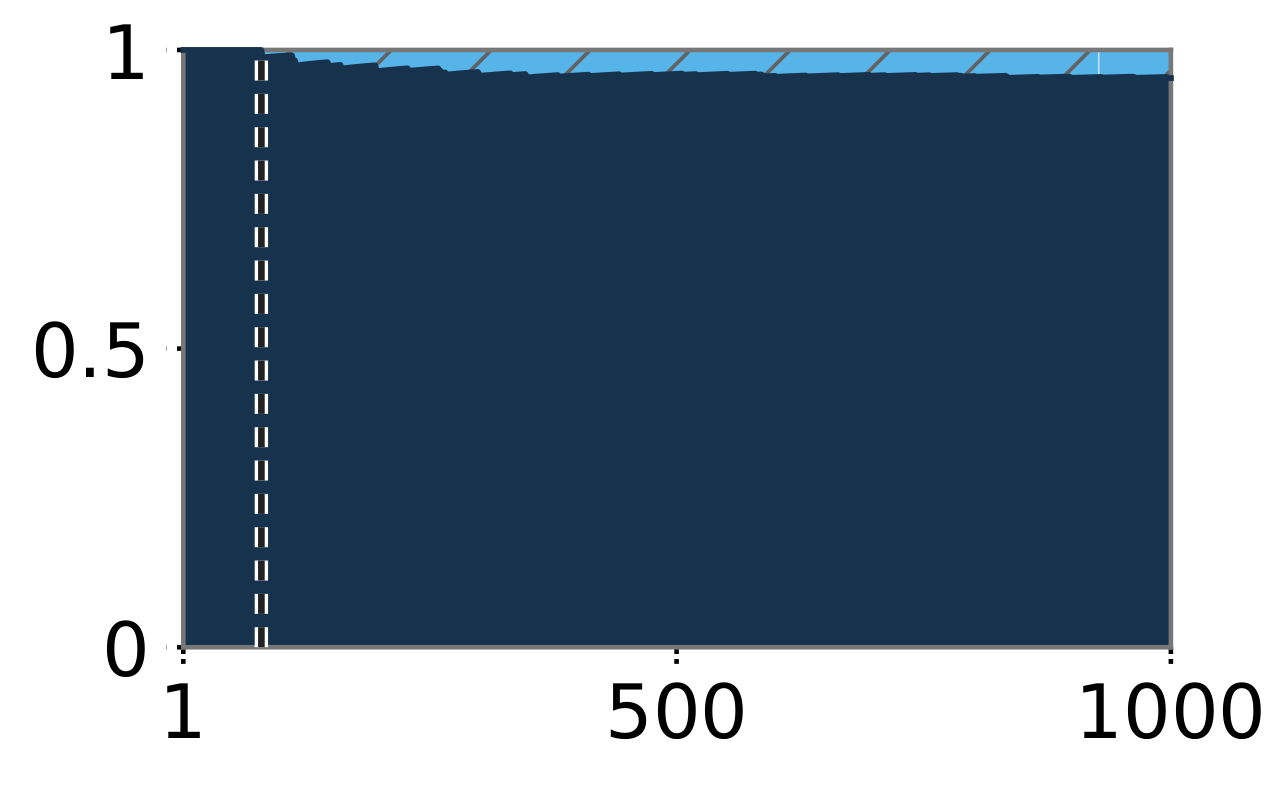} & \includegraphics[width=\linewidth]{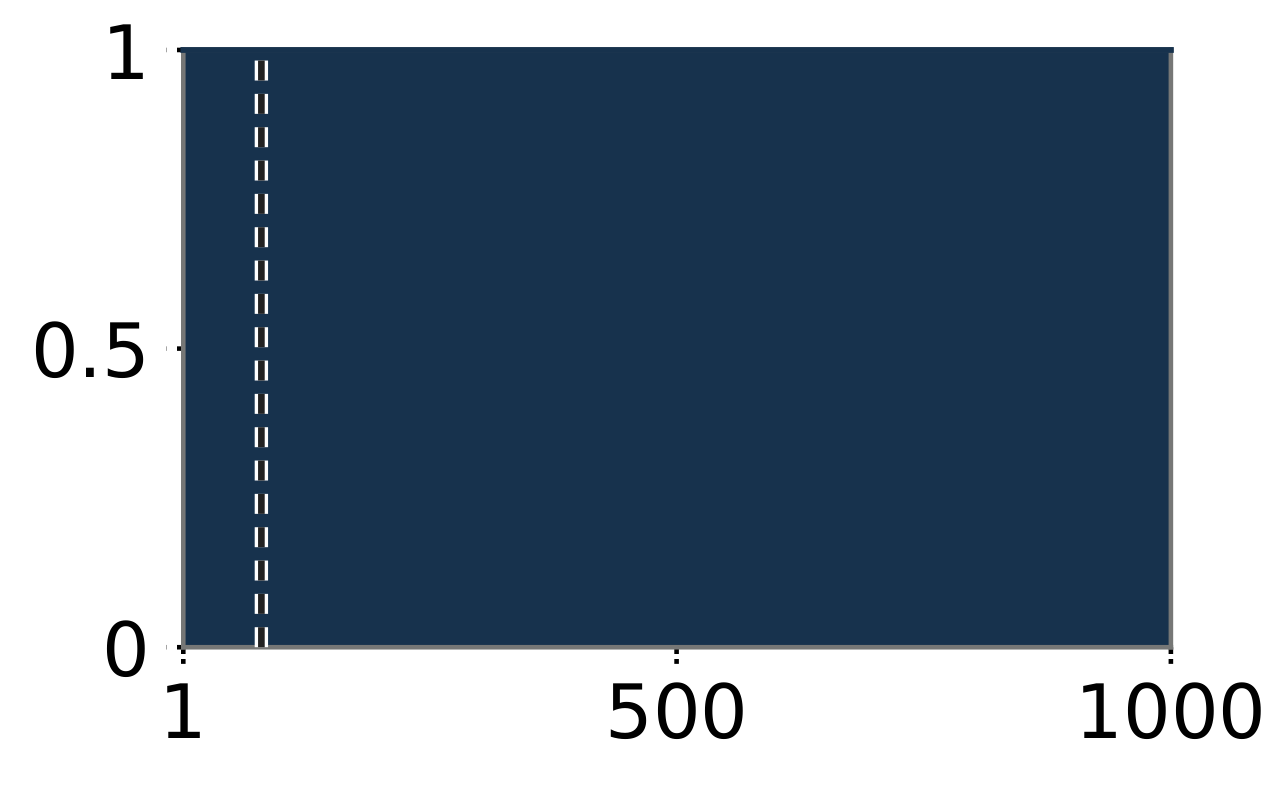}\\
\rotatebox{90}{\footnotesize Bob} & \includegraphics[width=\linewidth]{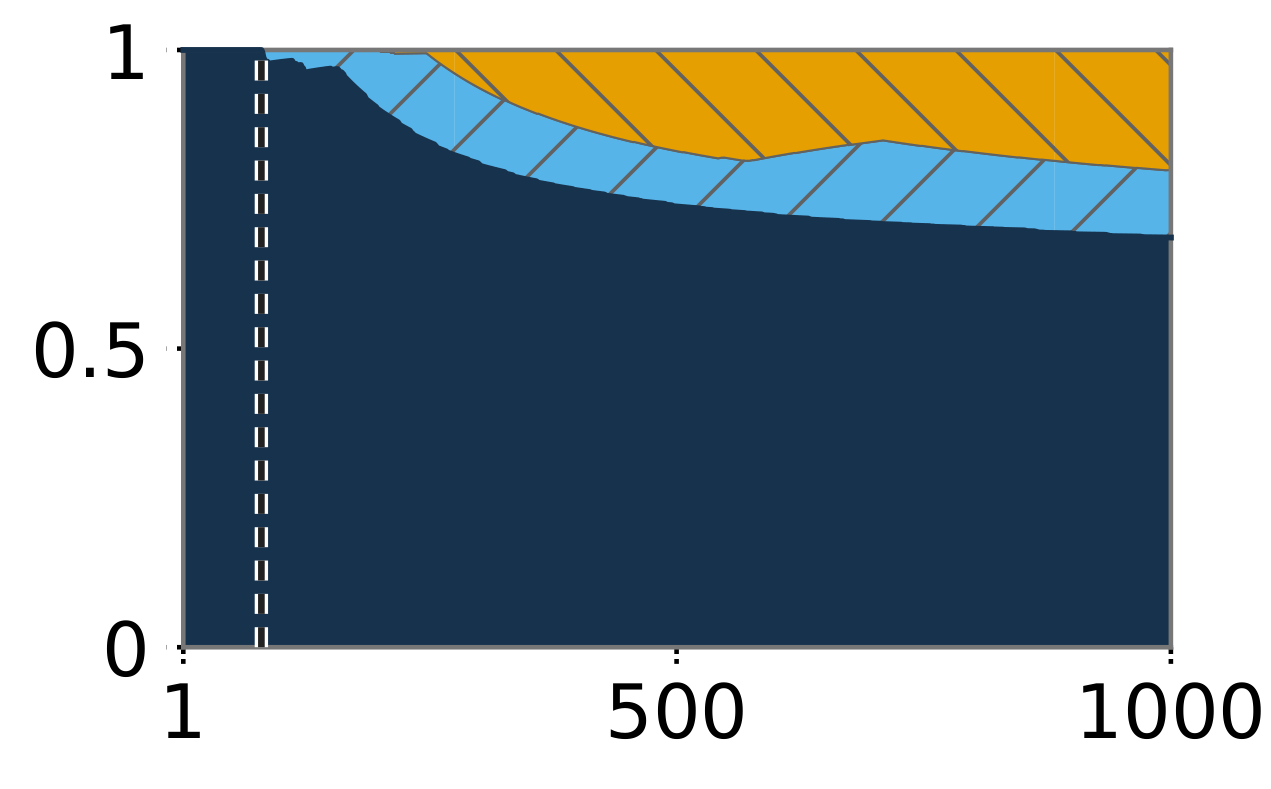} & \includegraphics[width=\linewidth]{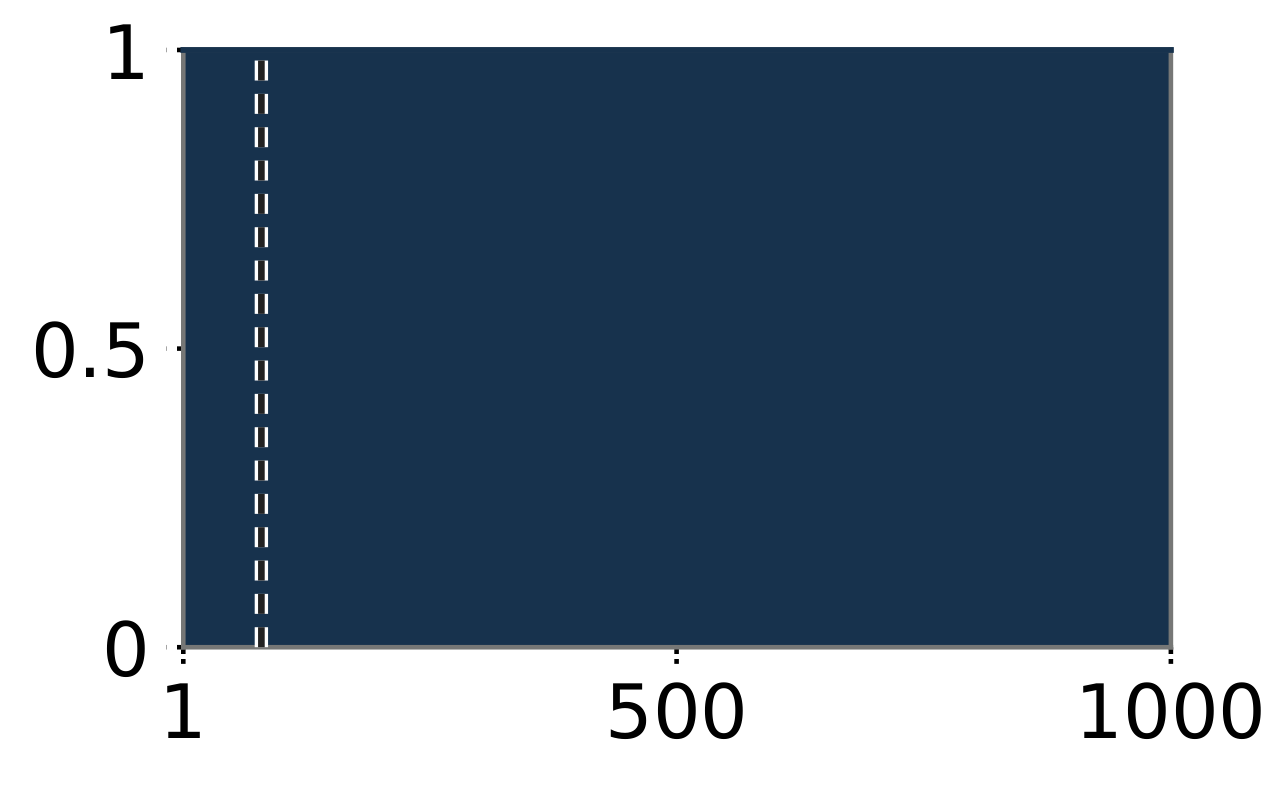} & \includegraphics[width=\linewidth]{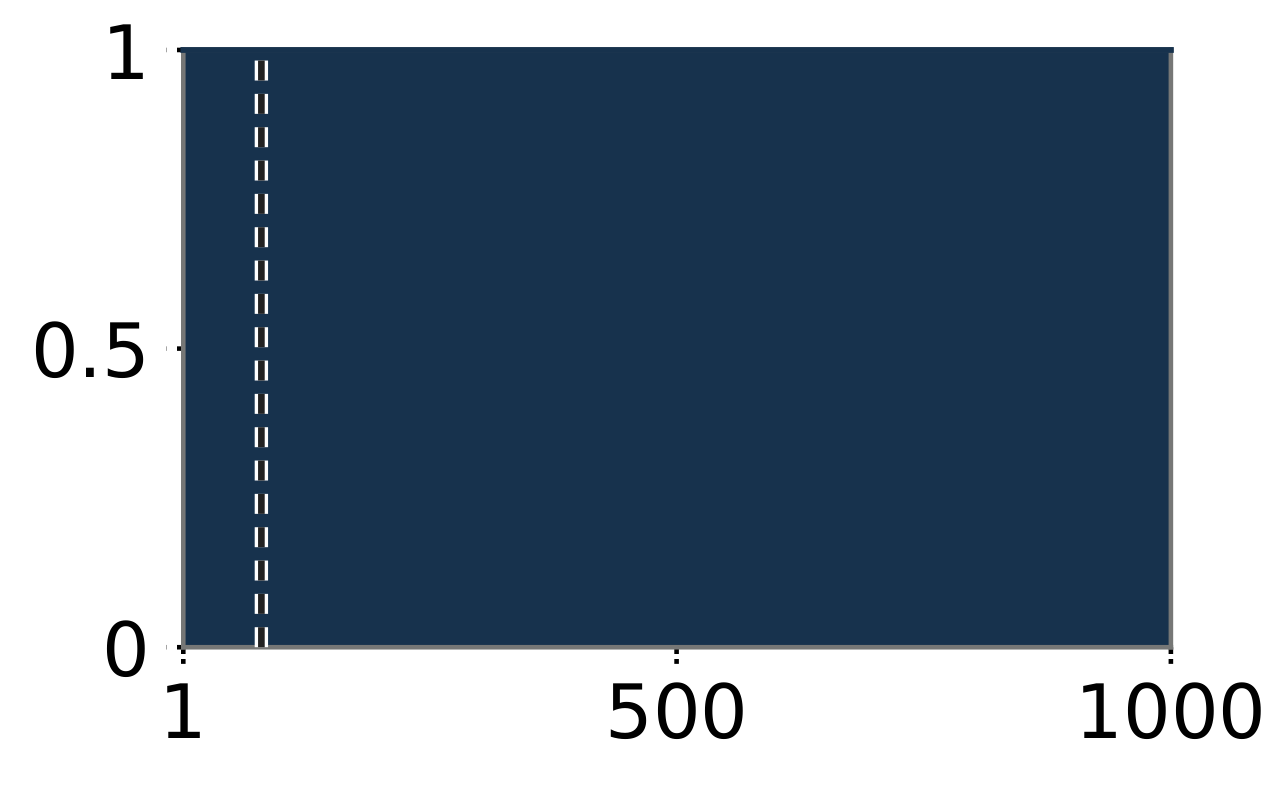}\\
\rotatebox{90}{\footnotesize Joint truth} & \includegraphics[width=\linewidth]{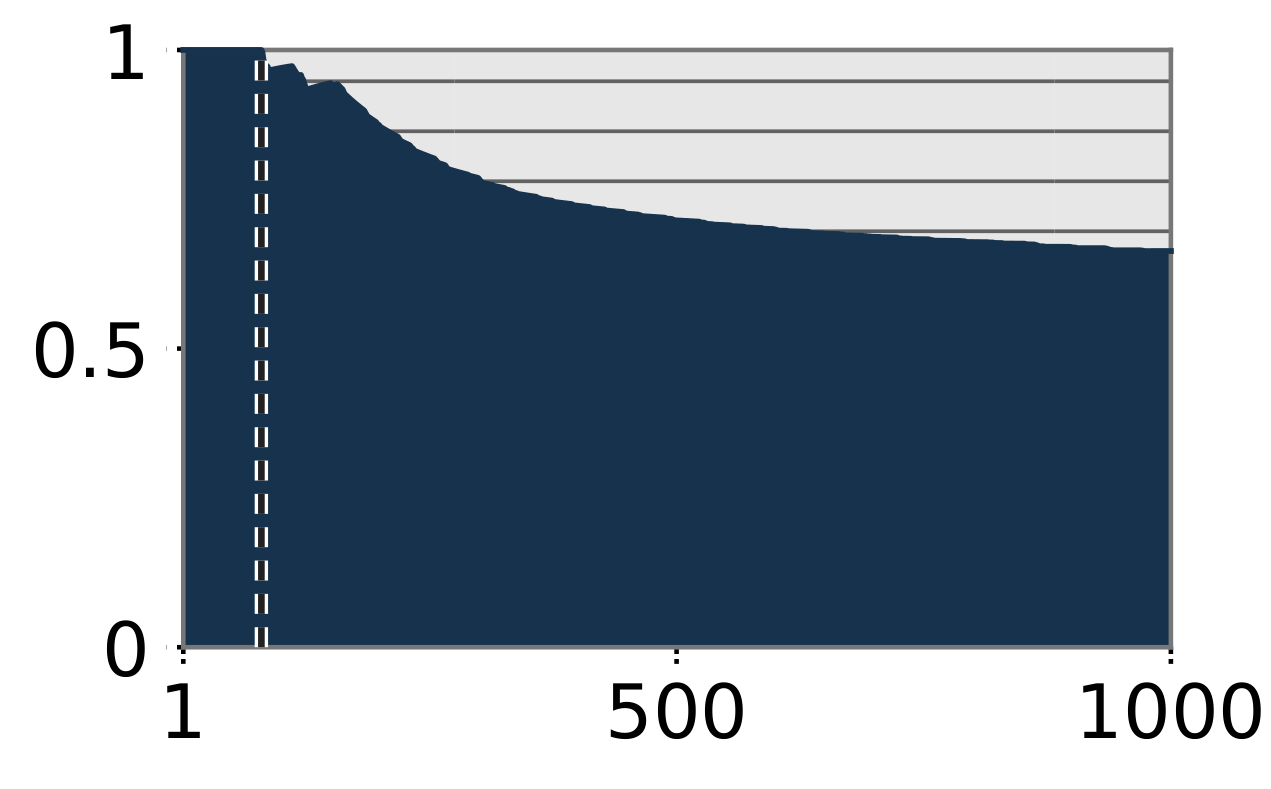} & \includegraphics[width=\linewidth]{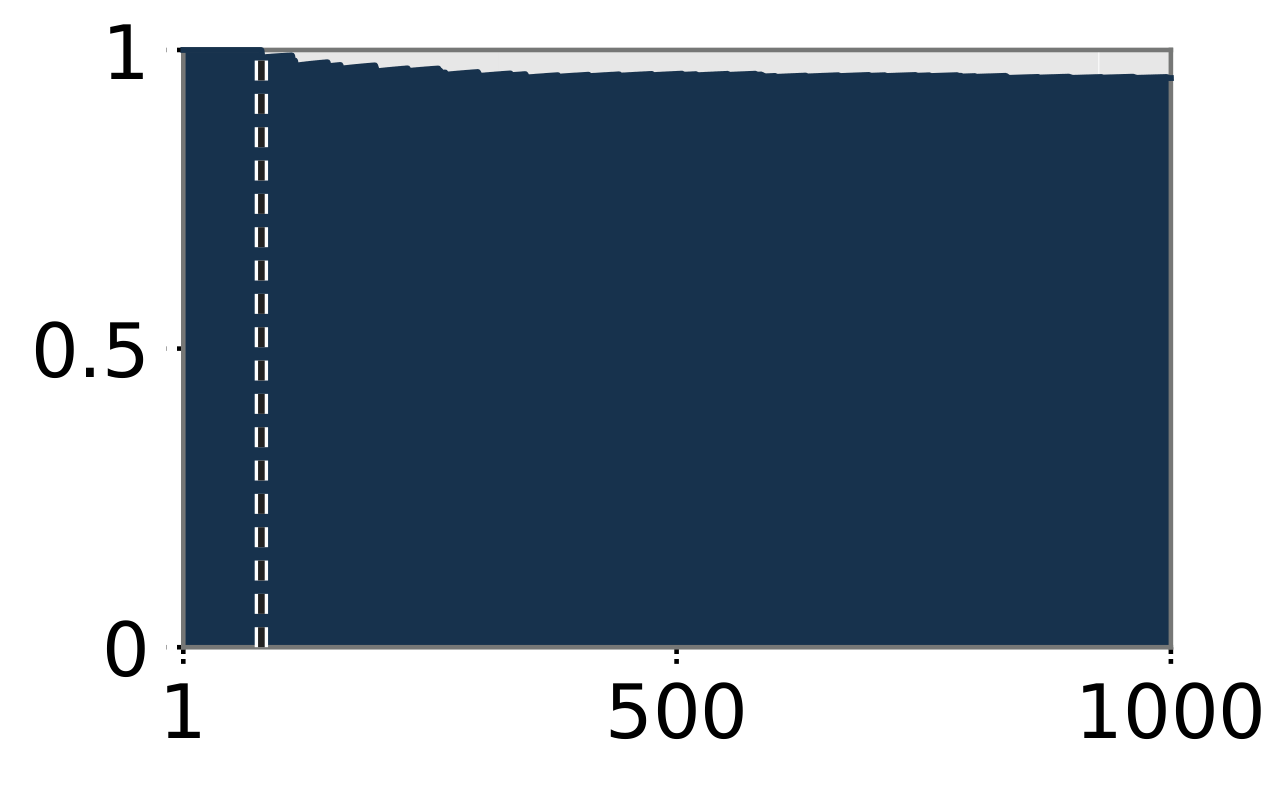} & \includegraphics[width=\linewidth]{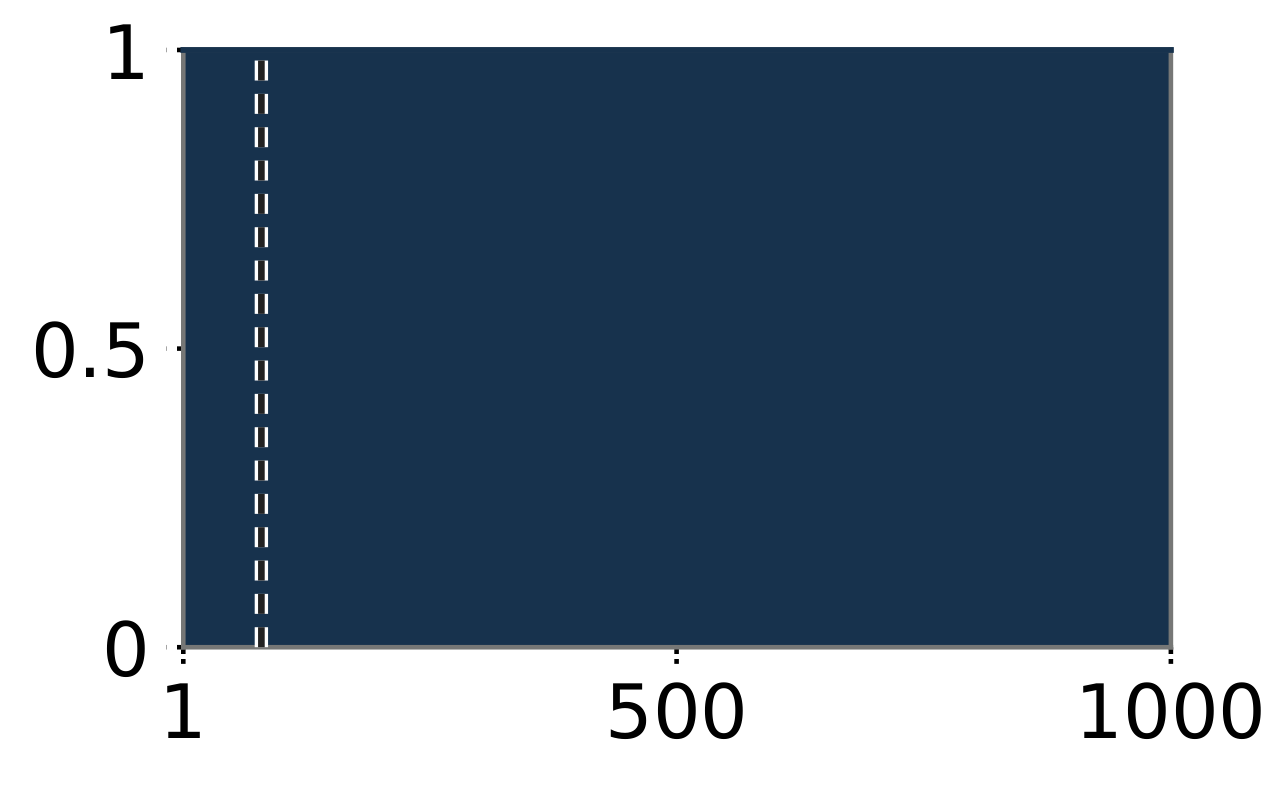}\\
& \multicolumn{3}{c}{\footnotesize Round}
\end{tabular}
\end{minipage}\hfill
\begin{minipage}[c]{0.14\linewidth}\centering
\includegraphics[width=\linewidth]{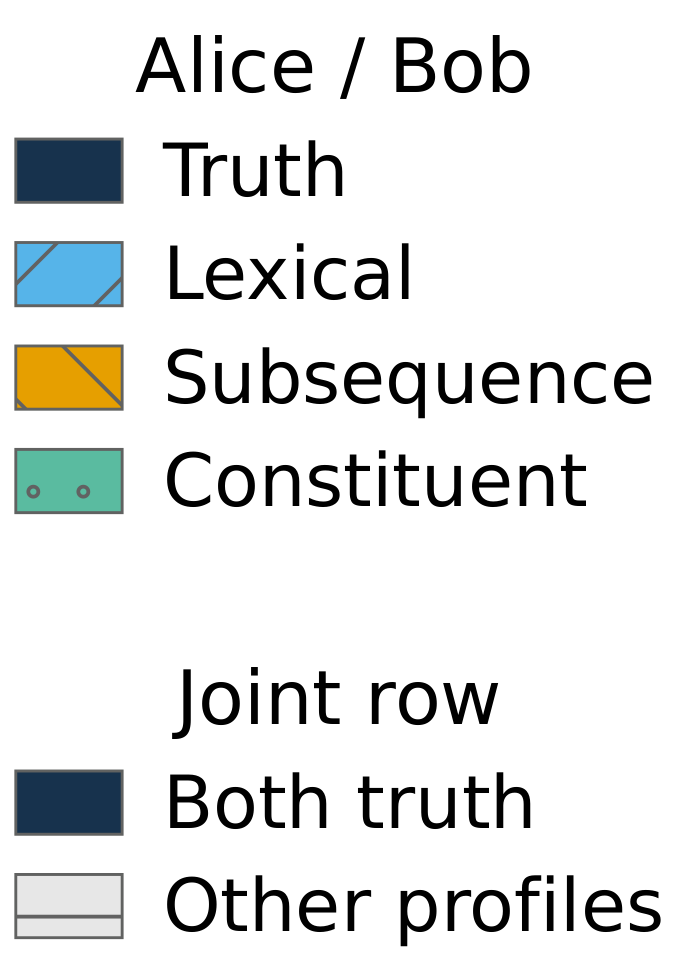}
\end{minipage}
\caption{HANS, adaptive principal, truth-forced start. The dashed line marks release after round~80; the prefix remains in cumulative frequencies. The first column is an average, not one representative run.}\label{fig:trajectory36-hans-truth-forced}
\end{figure}

For the adaptive audit, the principal updates $\vr$ with EXP3 under the audit-match objective, using learning rate $0.05$ and $8\%$ uniform exploration. In truth-forced runs, both agents must choose source~0 in rounds~1--80, and the audits are adaptive. On HANS, payoffs in each round are computed on a batch of 64 instances. \Cref{tab:diagnostic} summarizes these runs, and \cref{fig:trajectory36-peer-review-baseline,fig:trajectory36-peer-review-truth-forced,fig:trajectory36-hans-baseline,fig:trajectory36-hans-truth-forced} show their trajectories.

The HANS GPT--GPT runs use \texttt{gpt-4o}, and all other GPT agents use \texttt{gpt-4o-mini}, so GPT--GPT differences across datasets are not a matched test of the dataset alone.

In~\cref{tab:diagnostic}, without the truth-forced start, GPT--GPT coordinates on the same cheap source in $98.4\%$ of peer-review rounds and $93.5\%$ of HANS rounds. Joint truth occurs in $0.1\%$ and $0.0\%$ of rounds, respectively. Thus a principal's adaptive audit can still result in cheap coordination.


With the truth-forced start, the two datasets differ. On peer review, a truthful start does not last: after release, joint truth almost disappears for GPT--GPT and the mixed pair. On HANS, truth persists in some runs. GPT-4o--GPT-4o's mean joint truth after release (rounds~81--1000) is about $0.634$; in rounds~501--1000, two of its three runs stay truthful ($0.926$ and $0.910$) and one does not ($0$). The mixed pair's joint truth in rounds~501--1000 is $0.946$ under both starts. Gemini--Gemini remains truthful on both datasets, with or without the truth-forced start. We note that each setting (except for HANS GPT-4o--GPT-4o) is a single run, so these trajectories illustrate possible behaviors rather than support general conclusions about datasets or models.

\section{Five Peer Prediction Mechanisms and Score Functions}\label{app:mechanisms}
This appendix reviews the five peer prediction mechanisms used as running examples and benchmarks in \cref{sec:wrapper,sec:experiments}: the agreement mechanism~\citep{vonahn2004labeling}, the correlated agreement (CA) mechanism of~\citet{2016arXiv160303151S}, the $\phi$-mutual-information family of~\citet{kong2019information}, the determinant-based mutual information (DMI) mechanism of~\citet{kong2020dominantly}, and the conditioned CA (CAZ) mechanism
of~\citet{zhang2025evaluatingllmcorruptedcrowdsourcingdata}.

Though these mechanisms take reports as input, we state each as a functional $S(\rx, \ry)$ of the joint report distribution, since this is the quantity of interest: it translates directly into the expected score matrix $\mS(i, j) = S(\rx_i, \ry_j)$ and the structural assumptions of \cref{sec:wrapper}. All five serve as base mechanisms in the Speakeasy construction of~Definition~\ref{def:wrapper}.

\subsection{The agreement mechanism}

Let $\Omega = \Sigma$ be a finite signal space (e.g., a label set for
a classification task). The agreement mechanism~\citep{vonahn2004labeling} scores reports $\hat x, \hat y \in \Sigma$ by
\[
  S_{\mathrm{agree}}(\hat x, \hat y) := \vone[\hat x = \hat y],
\]
so that for reports distributed as random variables $\rx, \ry$,
\[
  S_{\mathrm{agree}}(\rx, \ry)= \Pr[\rx = \ry].
\]

Truth-telling is a strict Bayes--Nash equilibrium under $S_{\mathrm{agree}}$ when truthful signals are positively correlated and the truthful outcome is more likely than under any deviation. However, $S_{\mathrm{agree}}$ is \emph{not} informed truthful: an uninformative strategy that always reports a fixed value $c \in \Sigma$ earns expected score $\Pr[\ry = c]$, which is generically positive.

\subsection{The correlated agreement (CA) mechanism}

The CA mechanism of \citet{2016arXiv160303151S} avoids trivial agreement by subtracting an off-task baseline. It is implemented as a multi-task mechanism: each agent answers $m$ iid tasks and reports a vector $\hat{\vx} \in \Sigma^m$, scored as
\[
  S_{\mathrm{CA}}(\hat{\vx}, \hat{\vy}) := \frac{1}{m} \sum_{t \in [m]} \vone[\hat x_t = \hat y_t]  -  \frac{1}{m(m-1)} \sum_{t \in [m]} \sum_{t' \neq t} \vone[\hat x_t = \hat y_{t'}].
\]
For categorical priors (defined in~\cite{2016arXiv160303151S}), $S_{\mathrm{CA}}$ is informed truthful: truth-telling is a strict Bayes--Nash equilibrium, and any uninformative strategy yields expected score zero. The general CA construction of \citet{2016arXiv160303151S} has expected payment equal to the total-variation distance
\[
S_{\mathrm{CA}}(\rx, \ry) := \|P_{XY} - P_X \otimes P_Y\|_{\mathrm{TV}}
= \frac{1}{2}\sum_{x,y} |P_{XY}(x,y)-P_{X}(x)P_Y(y)|.
\]

\begin{lemma}[Uniform contraction under mixing manipulations]\label{lem:ca-mixing}
Let $f$ be a mixing manipulation: $f(x) = x$ with probability
$1 - \alpha$ and $f(x)$ is a fresh sample from $\mu$ with probability
$\alpha$, independent of $x$, for some $\alpha \in [0, 1]$ and
distribution $\mu$ on $\Omega$. Then for every pair of random
variables $\rx, \ry$,
\[
  S_{\mathrm{CA}}(f(\rx), \ry)
  =
  (1 - \alpha) \cdot S_{\mathrm{CA}}(\rx,\, \ry).
\]
\end{lemma}

\begin{proof}
As $f$'s randomness is independent of $\ry$, the joint law of
$(f(\rx), \ry)$ is the mixture
$P_{f(\rx)\,\ry} = (1 - \alpha) P_{\rx\ry} + \alpha(\mu \otimes P_\ry)$
and
$P_{f(\rx)} \otimes P_\ry = (1 - \alpha) (P_\rx \otimes P_\ry) + \alpha (\mu \otimes P_\ry)$.
Therefore,
\[
  P_{f(\rx)\ry} - P_{f(\rx)} \otimes P_\ry
  = (1 - \alpha)\bigl[P_{\rx\ry} - P_\rx \otimes P_\ry \bigr].
\]
Taking total-variation norm gives the claim.
\end{proof}
\subsection{\texorpdfstring{$\phi$}{phi}-mutual information mechanisms}

The $\phi$-mutual information family of \citet{kong2019information}
generalizes CA by replacing total variation with an arbitrary
$\phi$-divergence. For a convex function $\phi: \R_+ \to \R$ with
$\phi(1) = 0$, the $\phi$-mutual information between two random
variables $\rx, \ry$ is
\[
  S_\phi(\rx, \ry)
  :=
  D_\phi\bigl(P_{XY} \,\|\, P_X \otimes P_Y\bigr)
  = \sum_{x,y} P_{X}(x)P_Y(y)\,\phi\!\left(\frac{P_{XY}(x,y)}{P_{X}(x)P_Y(y)}\right),
\]
where $D_\phi$ is the $\phi$-divergence and $P_X \otimes P_Y$ is the
product of marginals. Any $\phi$-MI mechanism with strictly convex
$\phi$ is informed truthful, with truth-telling a strict BNE and
zero expected score for any uninformative strategy.

The canonical instance — and the one we benchmark in
\cref{sec:experiments} — is \emph{Shannon mutual information},
recovered from the Kullback--Leibler choice $\phi(t) = t\log t$:
\[
  S_{\mathrm{MI}}(\rx, \ry)
  := I(\rx;\ry)
  = \sum_{x,y} P_{XY}(x,y)\,\log\!\frac{P_{XY}(x,y)}{P_X(x)P_Y(y)}.
\]
Independent reports score zero, while perfectly correlated reports
score $H(\rx)$. Shannon MI's relevance to peer prediction is twofold:
it admits the standard rate-of-uncertainty-reduction interpretation,
and it is additive under independent task replication, so the
multi-task sample-mean estimator is well-behaved. The total-variation
choice $\phi(t) = \frac{1}{2}|t - 1|$ recovers the CA mechanism of
the previous subsection as the other endpoint of the family.

\subsection{Determinant-based mutual information (DMI)}

The DMI mechanism of \citet{kong2020dominantly} replaces the
$\phi$-divergence with a determinant-based measure, chosen because it
admits an exact unbiased estimator from multi-task reports. For two
random variables $\rx, \ry \in \Sigma$ with joint distribution
$P_{XY} \in \R^{|\Sigma| \times |\Sigma|}$,
\[
  S_{\mathrm{DMI}}(\rx, \ry) := |\det P_{XY}|.
\]
DMI is not only informed truthful but also \emph{dominantly truthful}:
truth-telling is a dominant strategy for each agent, not just a
Bayes--Nash equilibrium. Its key structural property is multiplicative
behavior under post-processing: if Alice passes her reports through a
stochastic channel $T$, the joint becomes $T P_{XY}$, and
\[
  S_{\mathrm{DMI}}(T(\rx), \ry)
  = |\det(T P_{XY})|
  = |\det T|\cdot|\det P_{XY}|
  = |\det T|\cdot S_{\mathrm{DMI}}(\rx, \ry).
\]
This gives exact uniform contraction under arbitrary stochastic
post-processing with factor $\eta_T = |\det T| \in [0, 1]$, depending
only on the channel and not on the comparison signal.

\subsection{Conditioned CA (CAZ)}

The conditioned CA mechanism (CAZ) of~\citet{zhang2025evaluatingllmcorruptedcrowdsourcingdata} modifies CA to handle the presence of a single cheap-signal source. We extend CAZ to multiple cheap sources by averaging over a principal-chosen distribution $\vw \in \Delta_\gC$: the principal samples $k\sim\vw$, observes $\rz_k$, and scores agents by the conditional TVD mutual information of their reports given $\rz_k$,
\[
  S_{\mathrm{CAZ}}(\rx, \ry; \vw)
  := \sum_{k\in\gC} w_k\,
     \bigl\| P_{XY \mid \rz_k}
              - P_{X \mid \rz_k} \otimes P_{Y \mid \rz_k}
     \bigr\|_{\mathrm{TV}}.
\]
The original CAZ is the special case where $\vw$ concentrates on a single cheap source.

Though both CAZ and the Speakeasy mechanism use an audit strategy to penalize cheap-source reports, CAZ's payment is \emph{conditional} on $\rz_k$, and Speakeasy \emph{subtracts} a linear projection $\sum_k r_k S(\rx, \rz_k)$ outside the base score. The Speakeasy mechanism can wrap any peer prediction mechanism and admits better sample complexity, while CAZ applies only to CA but may handle higher-dimensional dependence.

For peer-review Agreement, we average over all nine review pairs between different sources and the six ordered pairs of distinct reviews within a source, pooling over papers and criteria. The learning experiments in~\cref{sec:experiments} share this score matrix and the fixed audit shown in \cref{fig:score-agree}.

\Cref{fig:score-agree} shows the score matrix for the agreement mechanism. \Cref{fig:all_score_pp,fig:all_source_hans} show score and payment matrices for five peer prediction mechanisms. Rows are Alice's sources, columns are Bob's, and source~0 is truth.
\begin{figure}[H]
\centering
\begin{subfigure}[t]{0.39\linewidth}
\includegraphics[width=\linewidth]{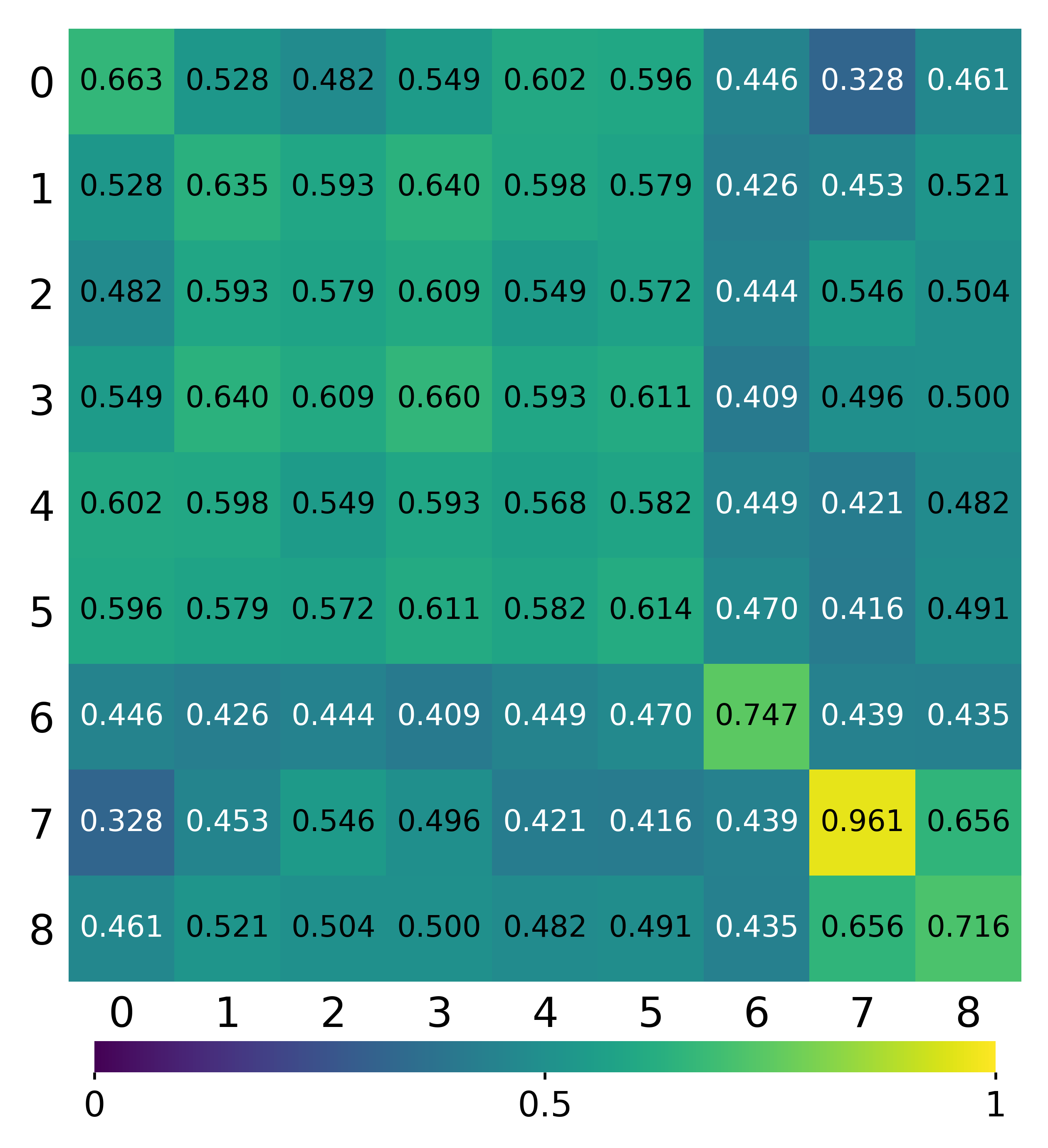}
\caption{Agreement score}
\end{subfigure}\hspace{0.04\linewidth}
\begin{subfigure}[t]{0.39\linewidth}
\includegraphics[width=\linewidth]{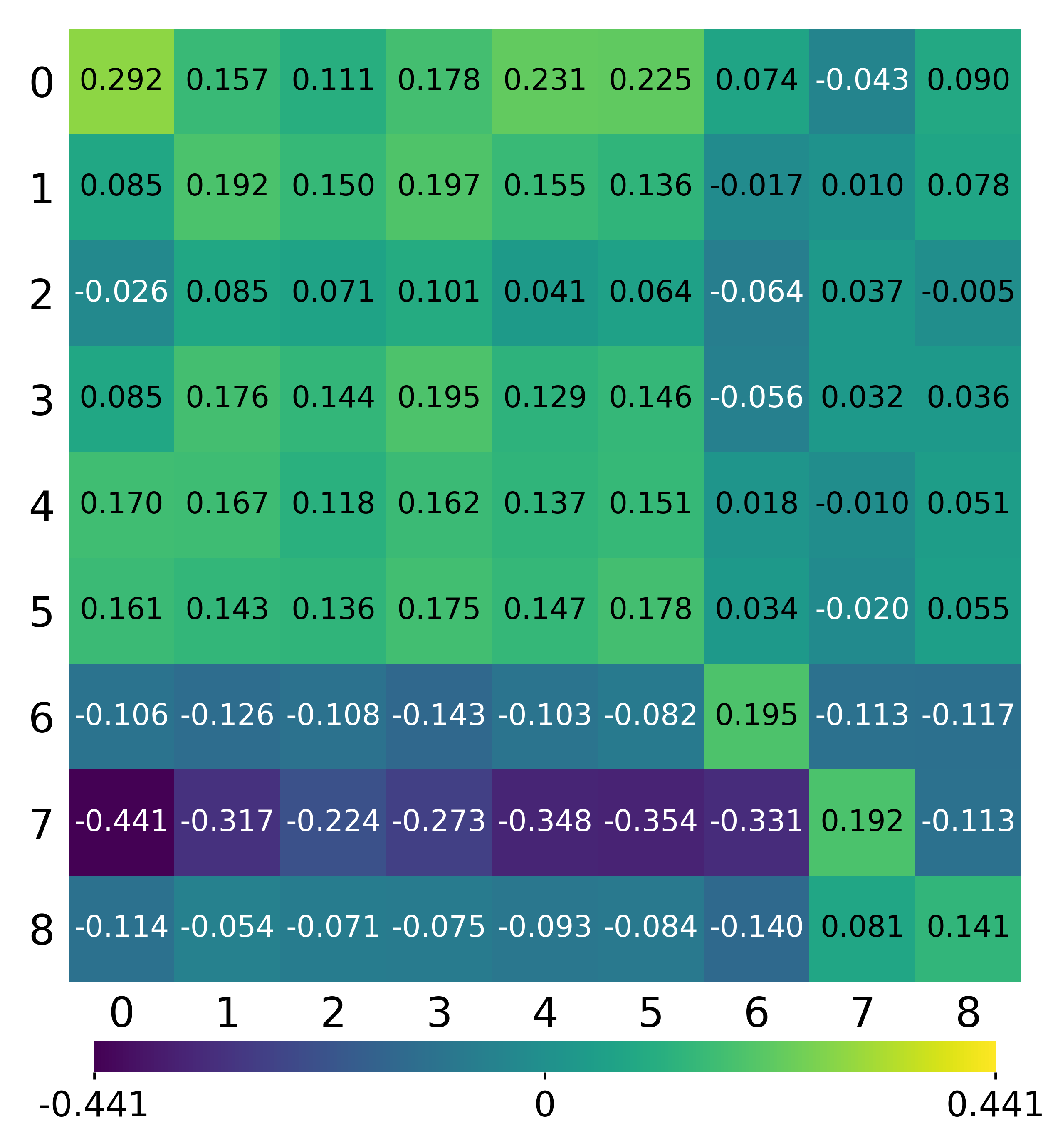}
\caption{Agreement payment}
\end{subfigure}

\begin{subfigure}[t]{0.39\linewidth}
\includegraphics[width=\linewidth]{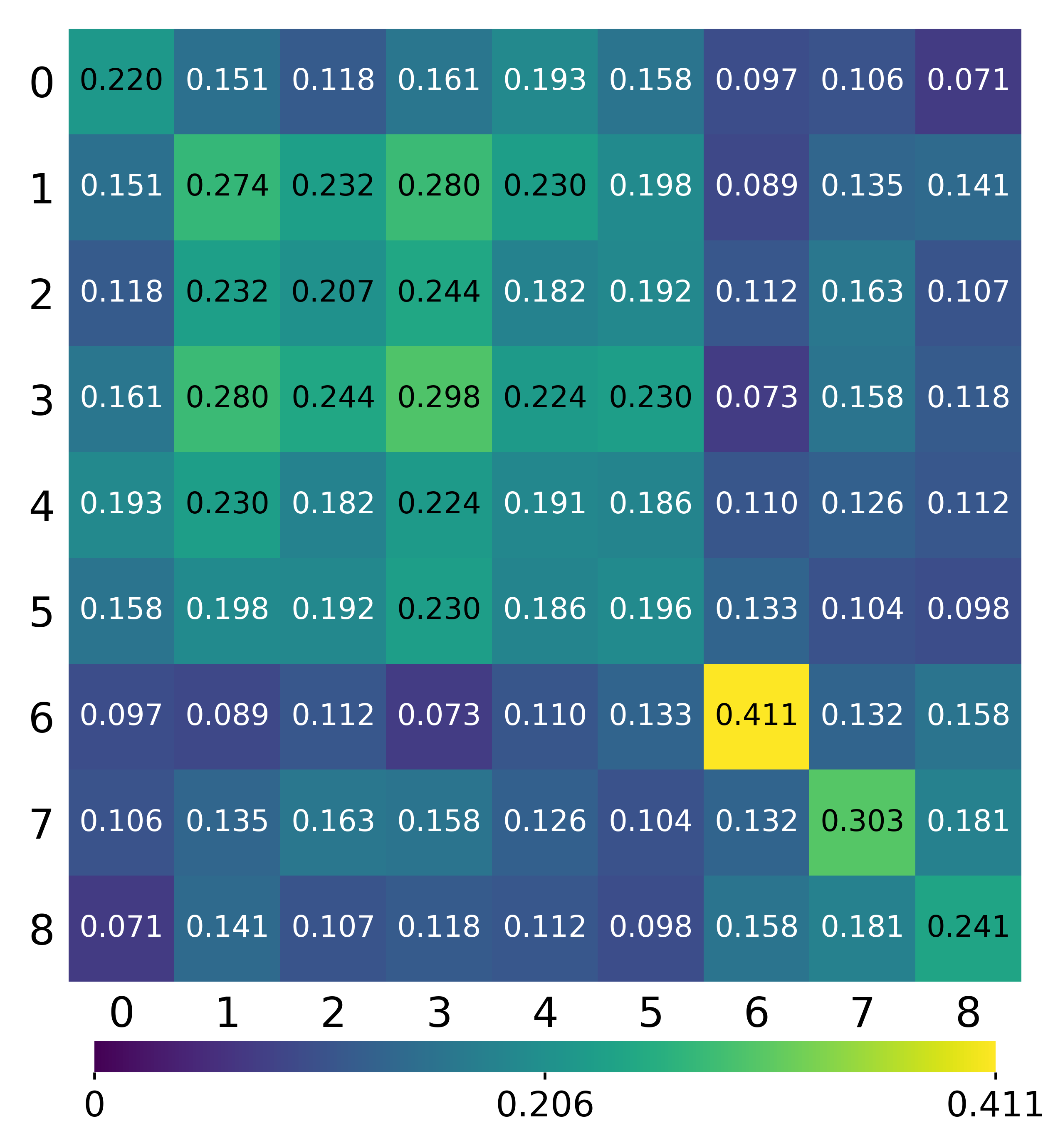}
\caption{CA score}
\end{subfigure}\hspace{0.04\linewidth}
\begin{subfigure}[t]{0.39\linewidth}
\includegraphics[width=\linewidth]{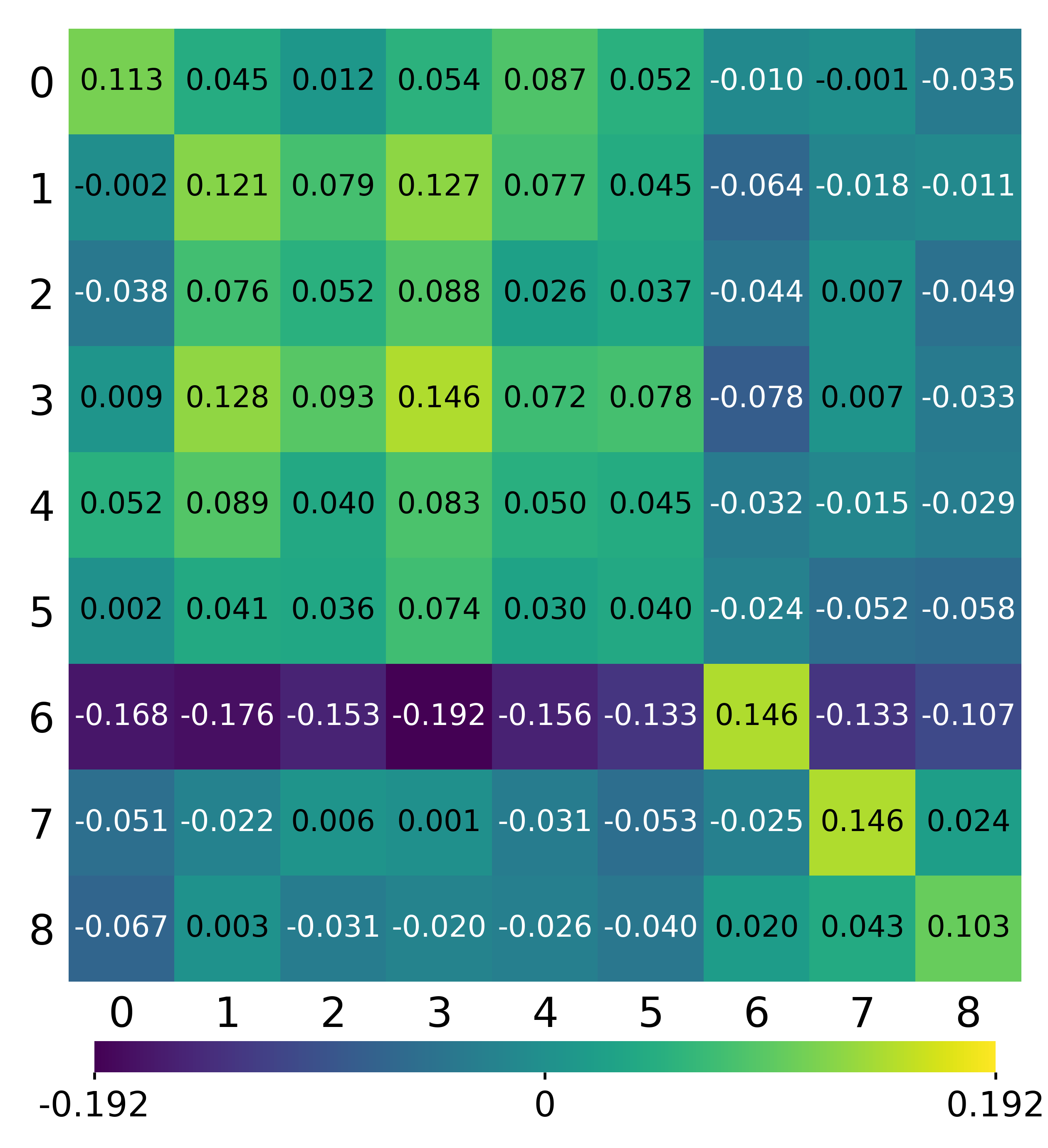}
\caption{CA payment}
\end{subfigure}

\begin{subfigure}[t]{0.39\linewidth}
\includegraphics[width=\linewidth]{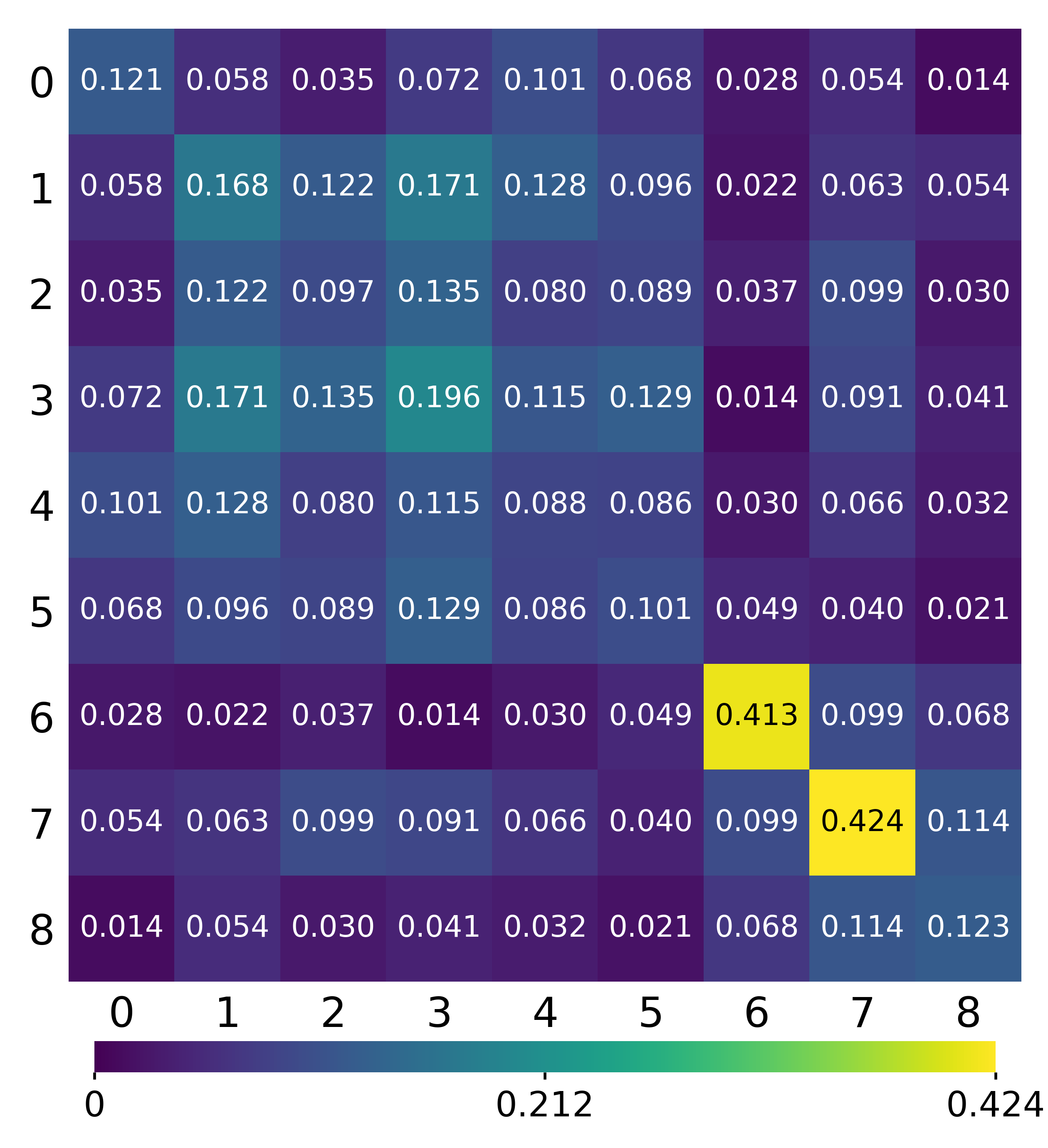}
\caption{Shannon MI score}
\end{subfigure}\hspace{0.04\linewidth}
\begin{subfigure}[t]{0.39\linewidth}
\includegraphics[width=\linewidth]{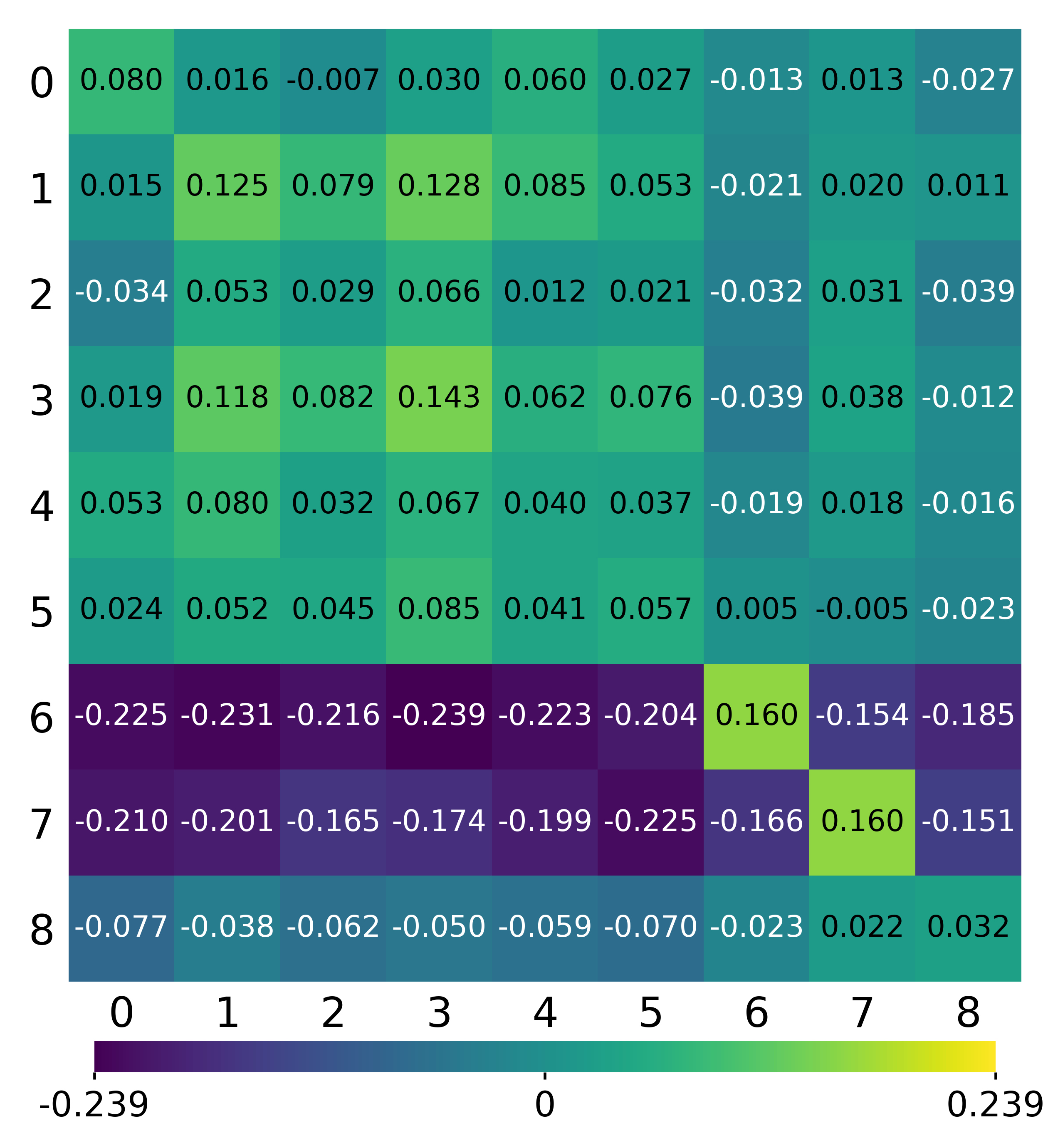}
\caption{Shannon MI payment}
\end{subfigure}
\end{figure}

\begin{figure}[H]
\ContinuedFloat
\centering
\begin{subfigure}[t]{0.39\linewidth}
\includegraphics[width=\linewidth]{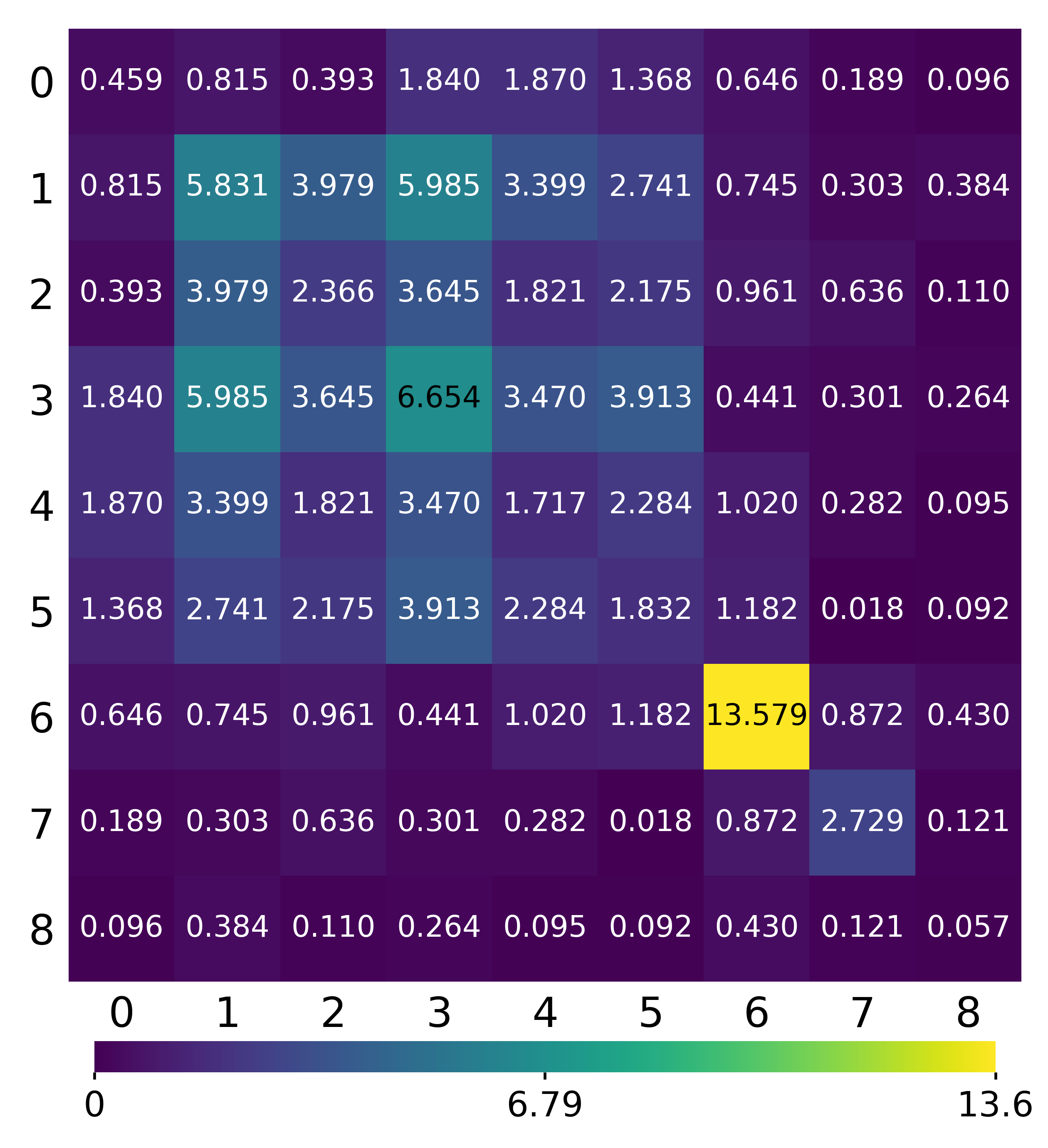}
\caption{DMI score ($\times10^{-3}$)}
\end{subfigure}\hspace{0.04\linewidth}
\begin{subfigure}[t]{0.39\linewidth}
\includegraphics[width=\linewidth]{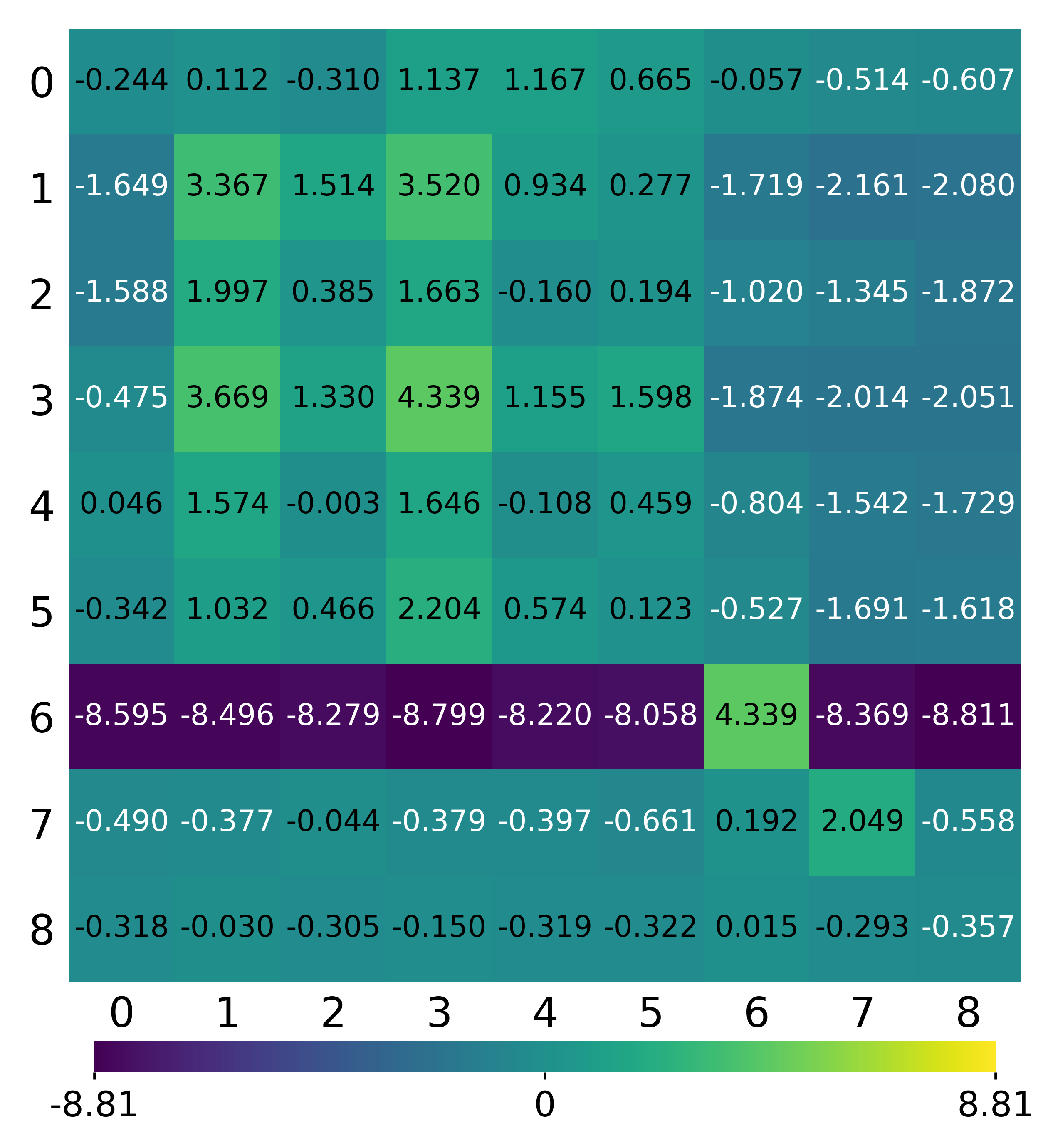}
\caption{DMI payment ($\times10^{-3}$)}
\end{subfigure}

\begin{subfigure}[t]{0.39\linewidth}
\includegraphics[width=\linewidth]{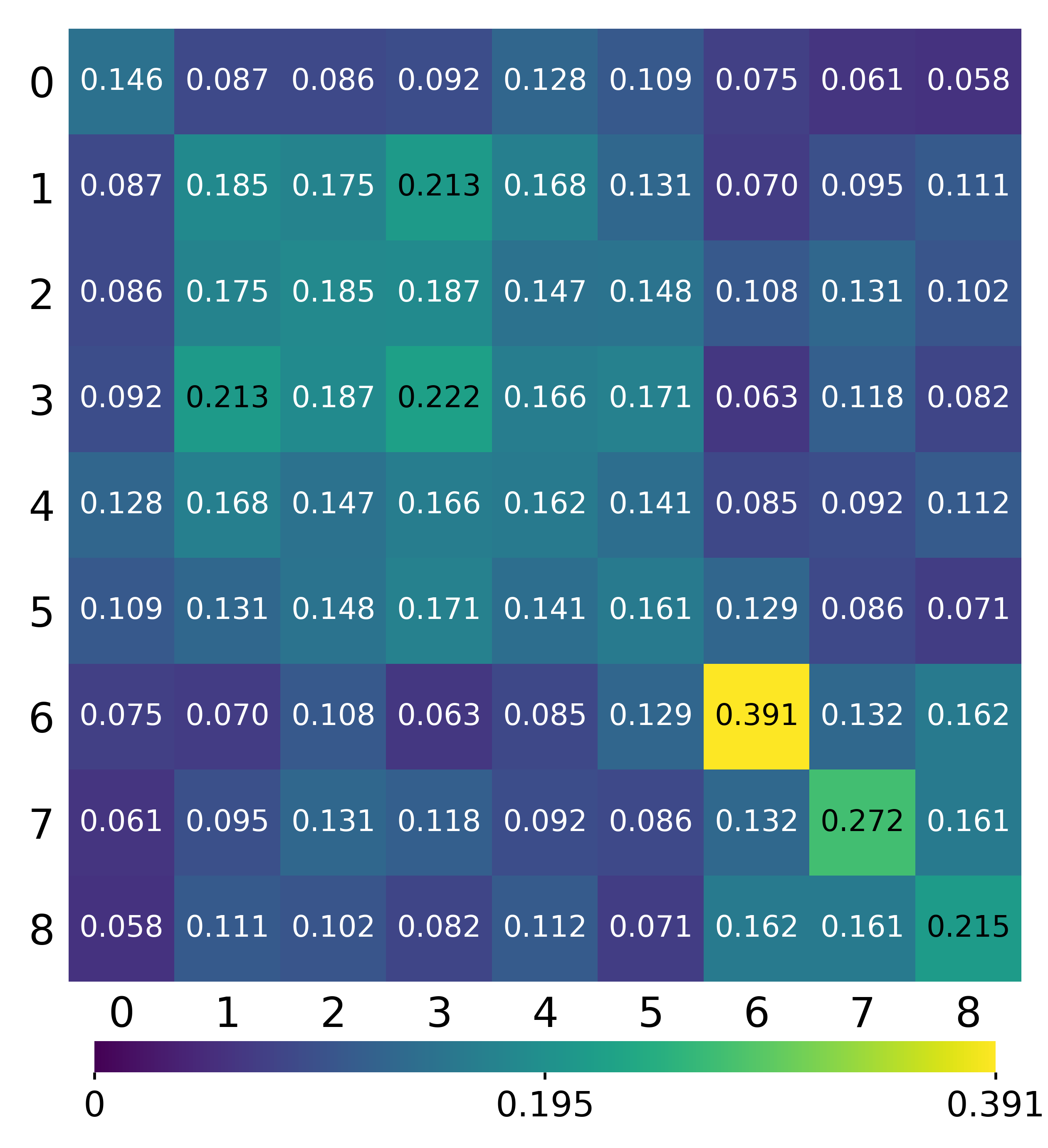}
\caption{CAZ score}
\end{subfigure}\hspace{0.04\linewidth}
\begin{subfigure}[t]{0.39\linewidth}
\includegraphics[width=\linewidth]{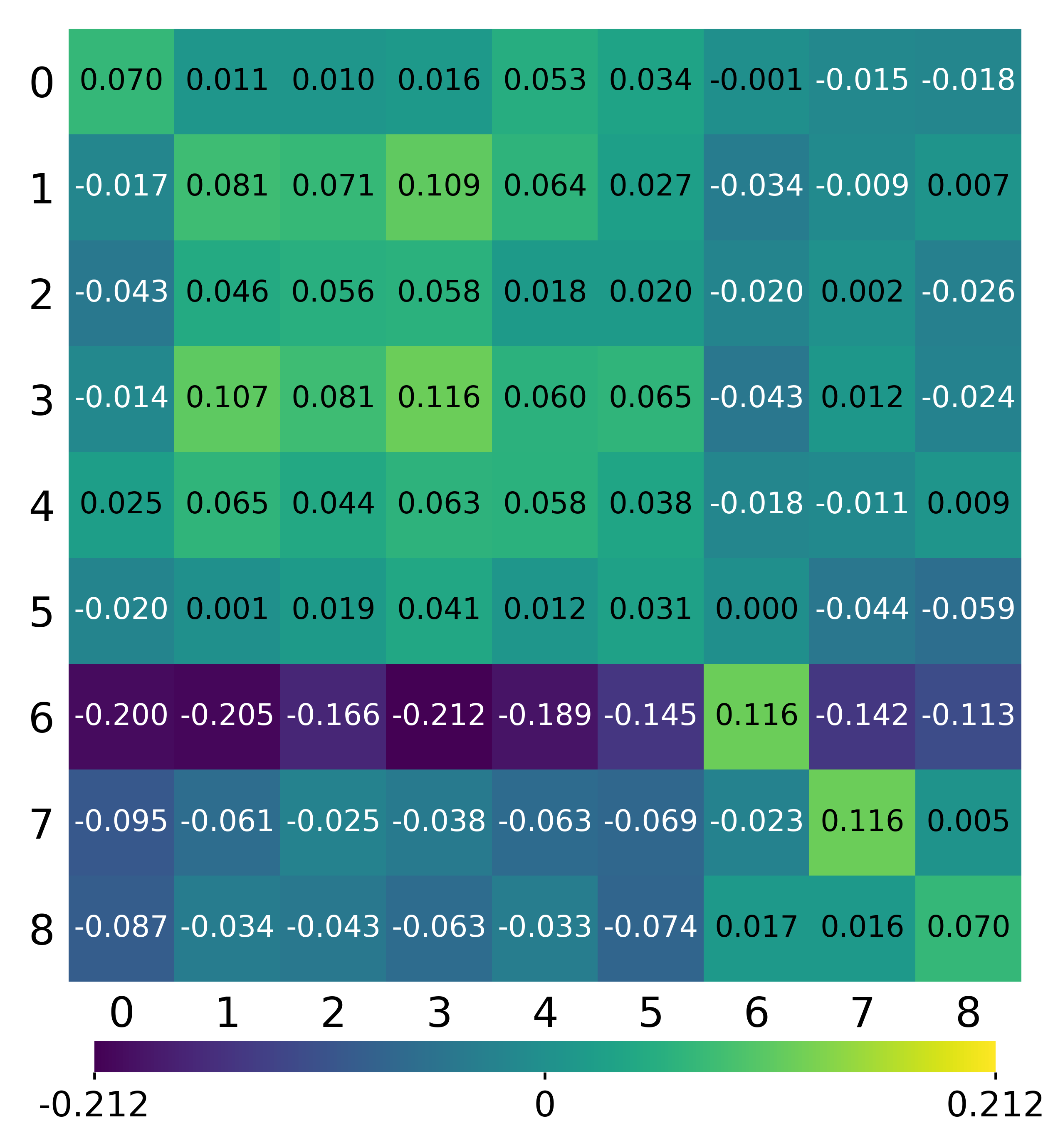}
\caption{CAZ payment}
\end{subfigure}
\caption{Peer-review score matrices $\mS$ (left) and expected payments $\mP_A$ with zero effort cost (right), with one mechanism in each row. Sources consist of 0~Human, 1~GPT-3.5 Turbo, 2~GPT-4o Mini, 3~Phi-3.5 Mini, 4~Mistral 7B, 5~Gemma 2 2B, 6~GPT-5.6 Terra, 7~Gemini 3.6 Flash, and 8~Claude Sonnet 5. CAZ uses Mistral conditioning with three distinct roles. Entries are raw scores (not normalized), except DMI in units of $10^{-3}$. The maximum raw scores are $S_{\max}=0.6348$ (Agreement), $0.2725$ (CA), $0.1678$ (Shannon MI), $0.005103$ (DMI), and $0.1870$ (CAZ).}
\label{fig:all_score_pp}
\end{figure}

The peer-review panels use a separate five-paper sample with eight LLM sources. Agreement illustrates the coordination issue: source~7's self-score is $0.961$, versus $0.328$ against truth and truthful self-score $0.663$; the matrix's minimum eigenvalue is $-0.0323$, so no PSD-based guarantee is inferred. For Alice's unilateral incentive, compare column~0 of the payment matrix after subtracting $\lambda$ from $(0,0)$; for welfare, compare both payments and both costs. A larger truthful column entry alone is not a welfare certificate, and the row-dependent subtraction need not preserve symmetry or PSD of $\mP_A$.

\begin{figure}[H]
\centering
\begin{subfigure}[t]{0.39\linewidth}
\includegraphics[width=\linewidth]{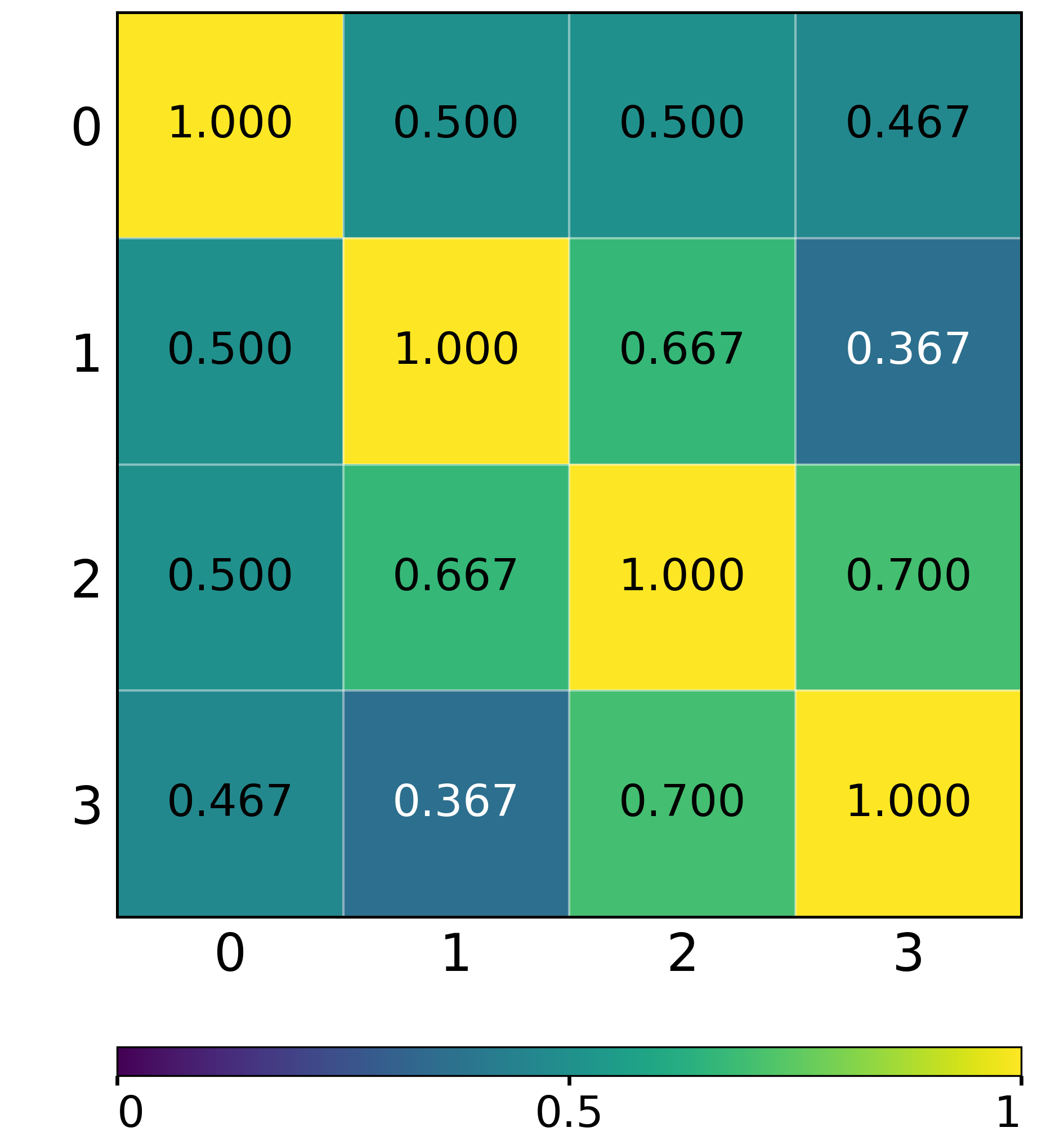}
\caption{Agreement score}
\end{subfigure}\hspace{0.04\linewidth}
\begin{subfigure}[t]{0.39\linewidth}
\includegraphics[width=\linewidth]{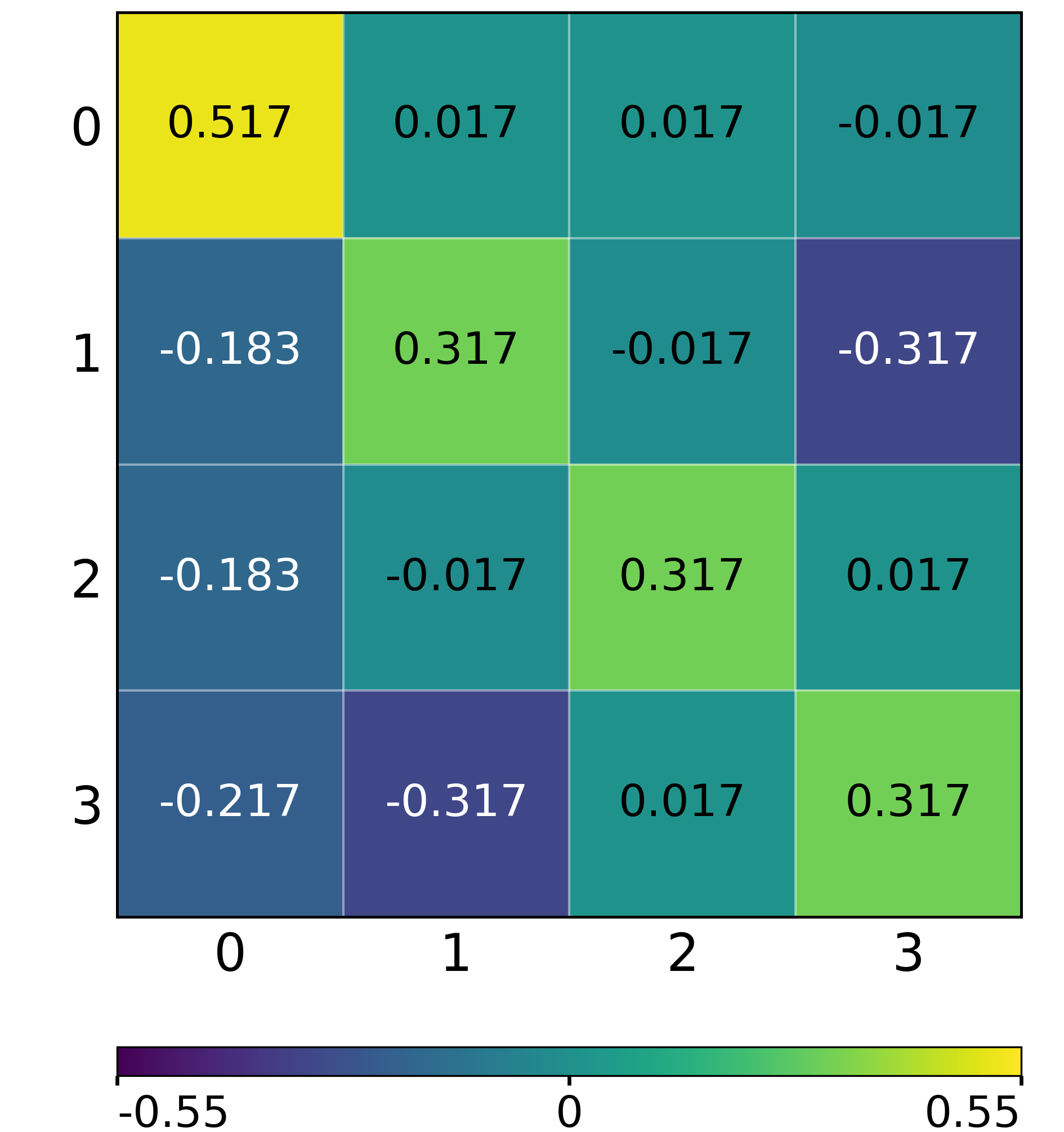}
\caption{Agreement payment}
\end{subfigure}

\begin{subfigure}[t]{0.39\linewidth}
\includegraphics[width=\linewidth]{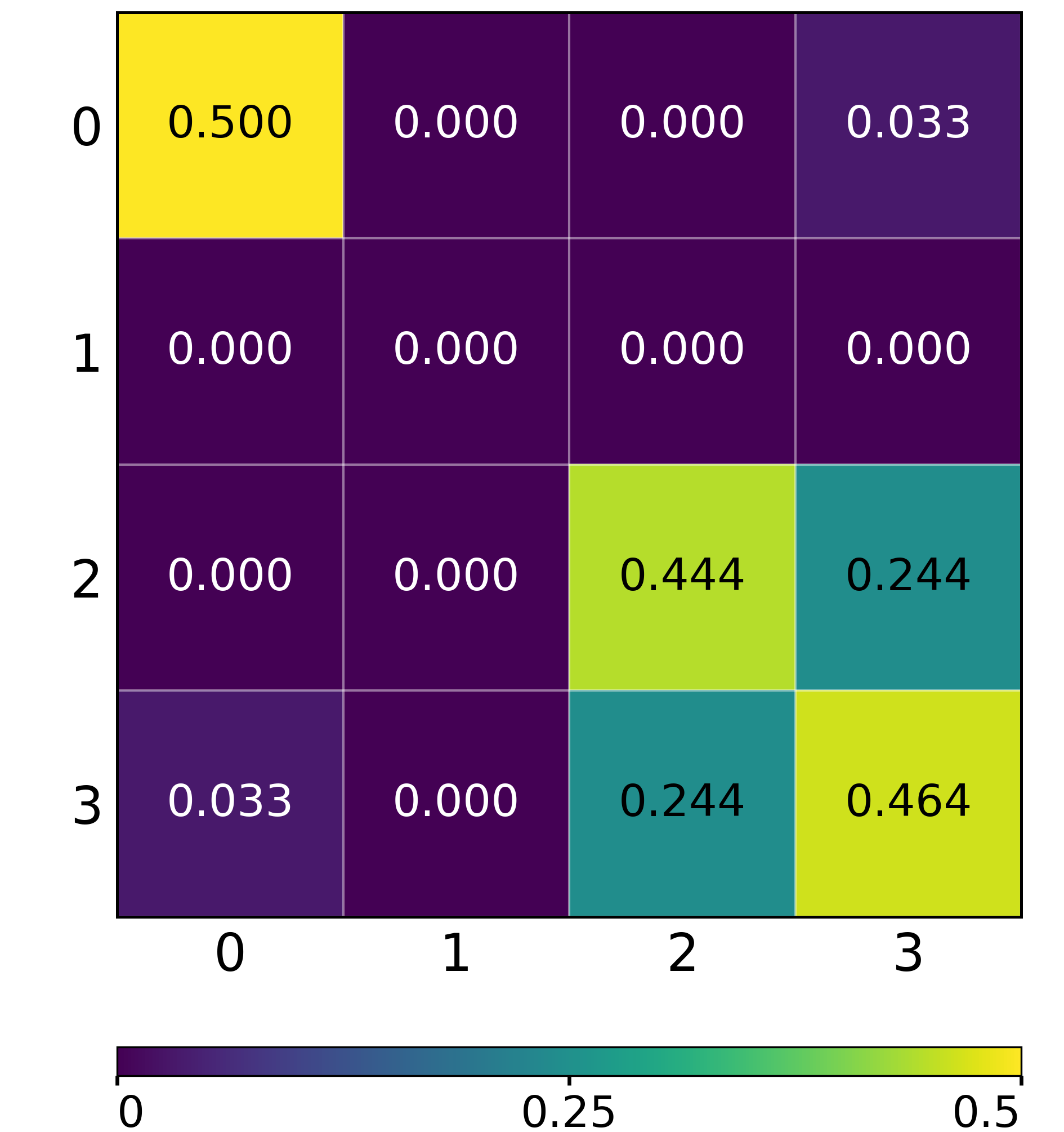}
\caption{CA score}
\end{subfigure}\hspace{0.04\linewidth}
\begin{subfigure}[t]{0.39\linewidth}
\includegraphics[width=\linewidth]{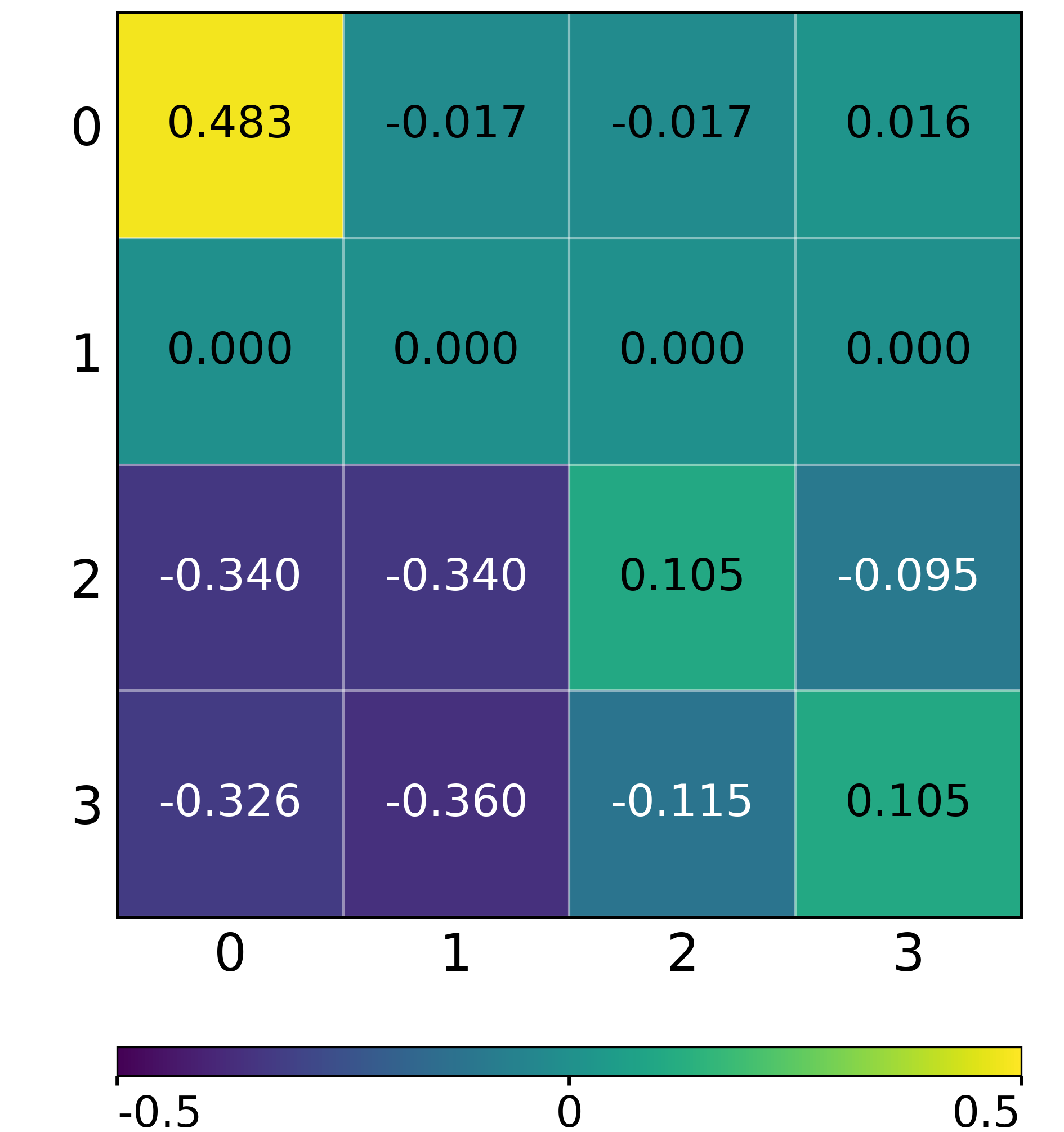}
\caption{CA payment}
\end{subfigure}

\begin{subfigure}[t]{0.39\linewidth}
\includegraphics[width=\linewidth]{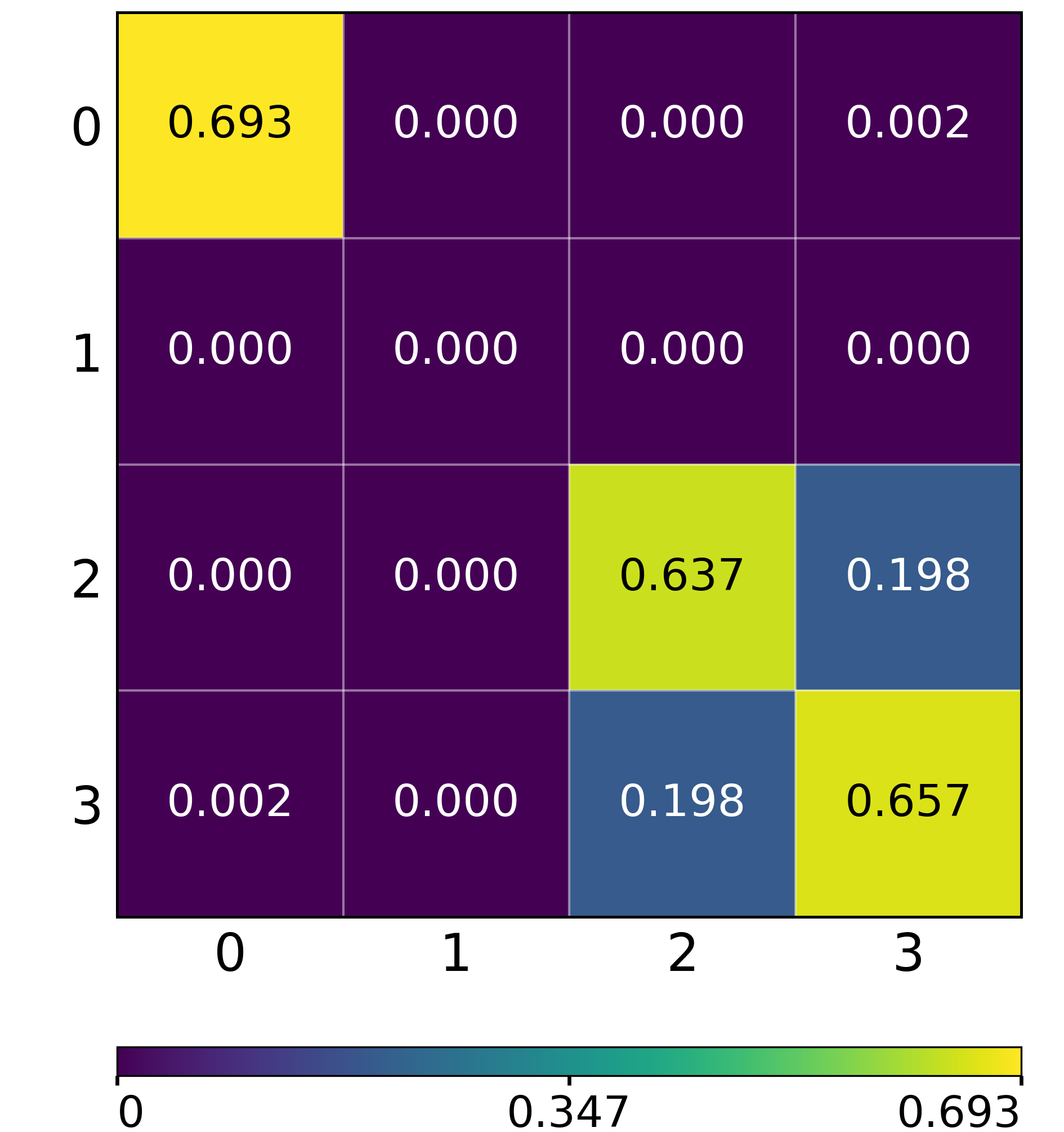}
\caption{Shannon MI score}
\end{subfigure}\hspace{0.04\linewidth}
\begin{subfigure}[t]{0.39\linewidth}
\includegraphics[width=\linewidth]{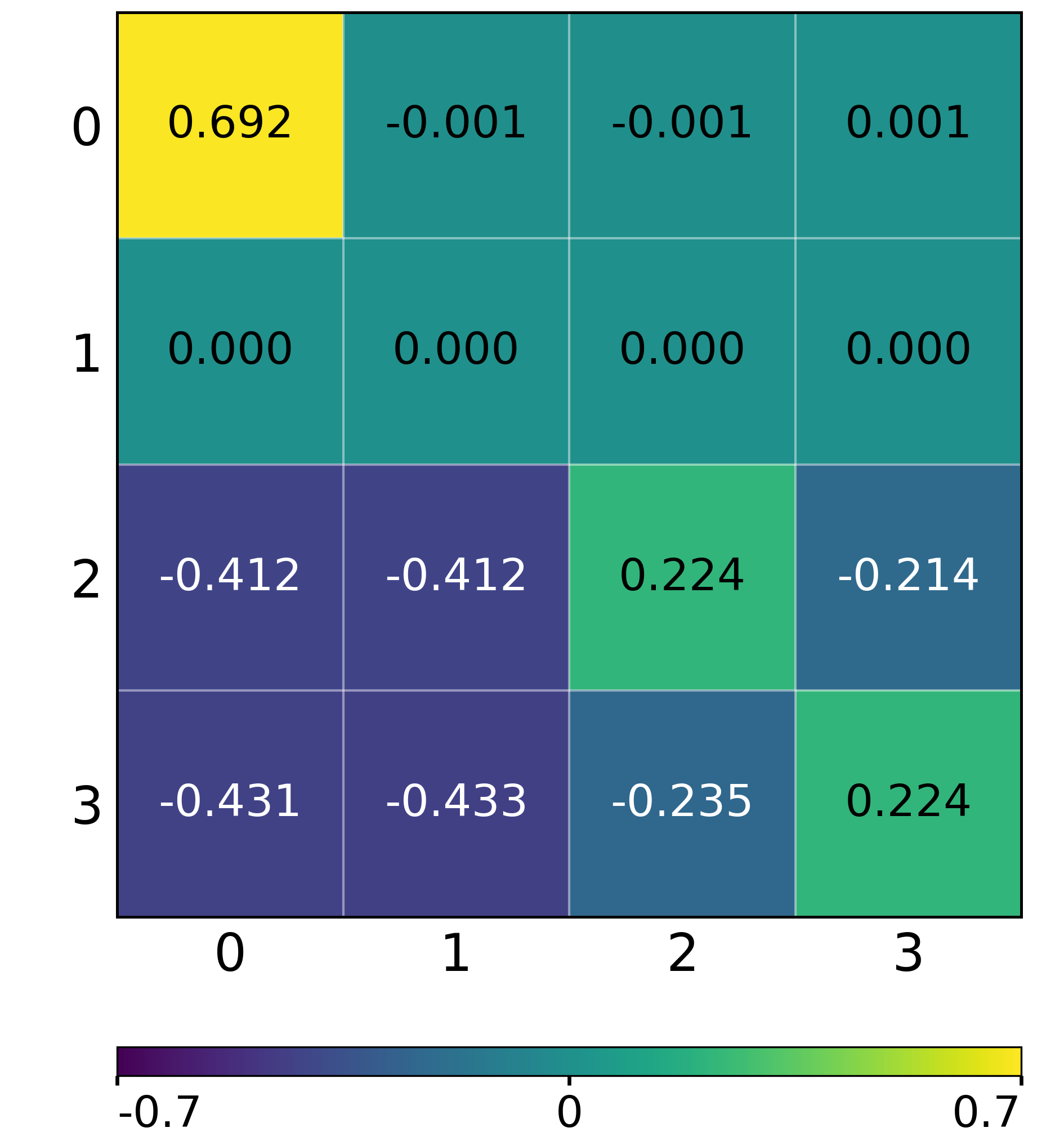}
\caption{Shannon MI payment}
\end{subfigure}
\end{figure}

\begin{figure}[H]
\ContinuedFloat
\centering
\begin{subfigure}[t]{0.39\linewidth}
\includegraphics[width=\linewidth]{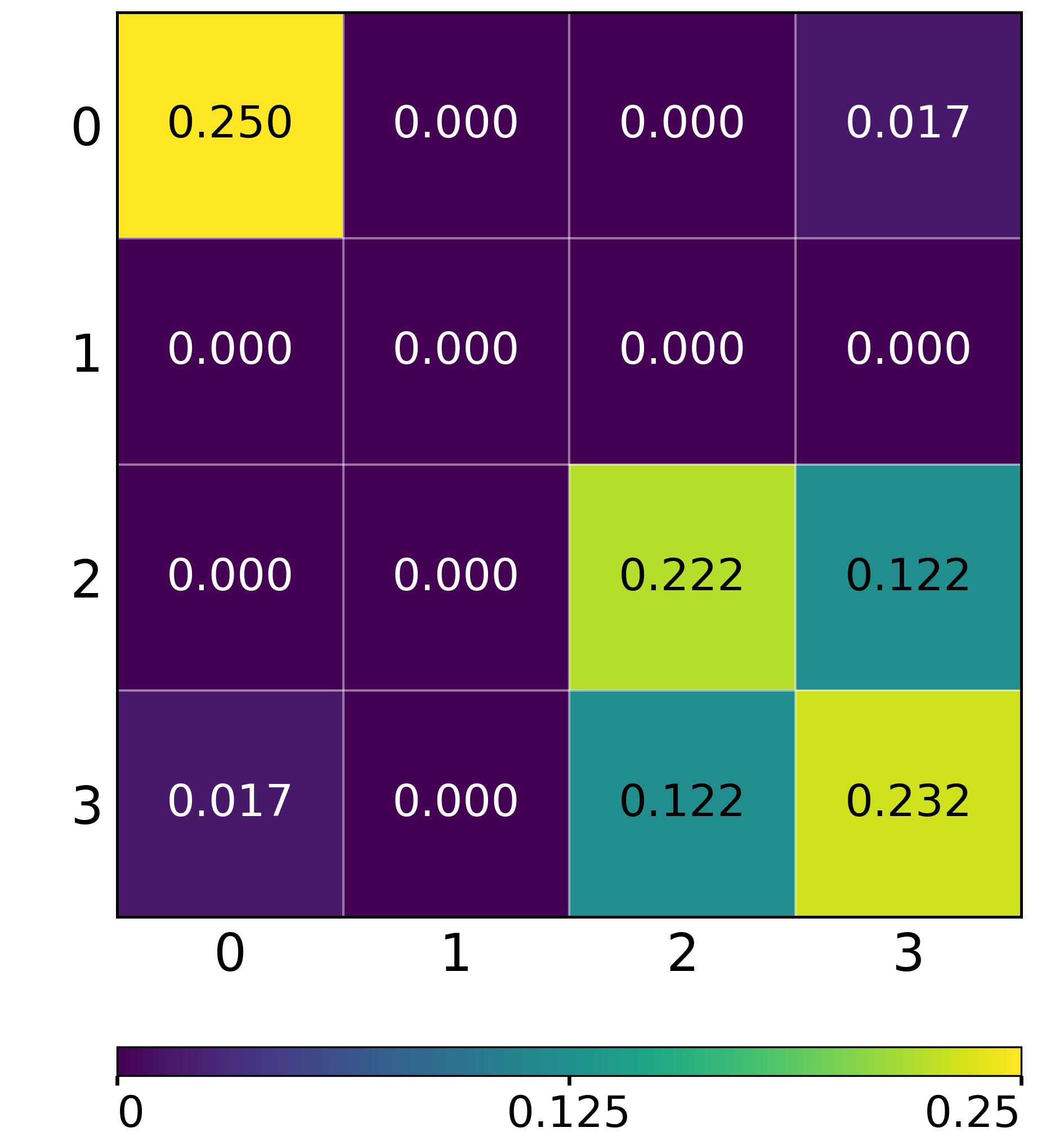}
\caption{DMI score}
\end{subfigure}\hspace{0.04\linewidth}
\begin{subfigure}[t]{0.39\linewidth}
\includegraphics[width=\linewidth]{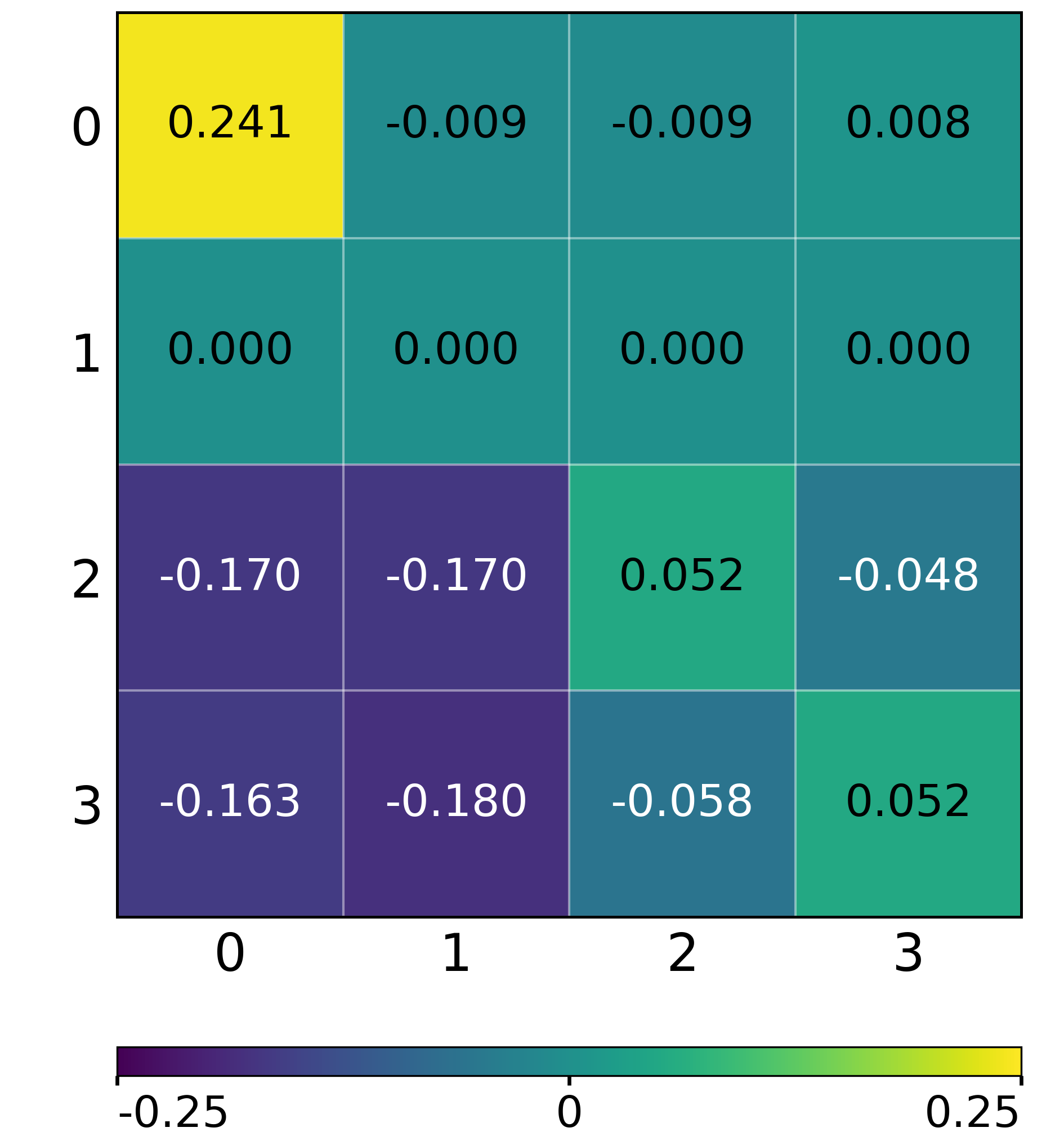}
\caption{DMI payment}
\end{subfigure}

\begin{subfigure}[t]{0.39\linewidth}
\includegraphics[width=\linewidth]{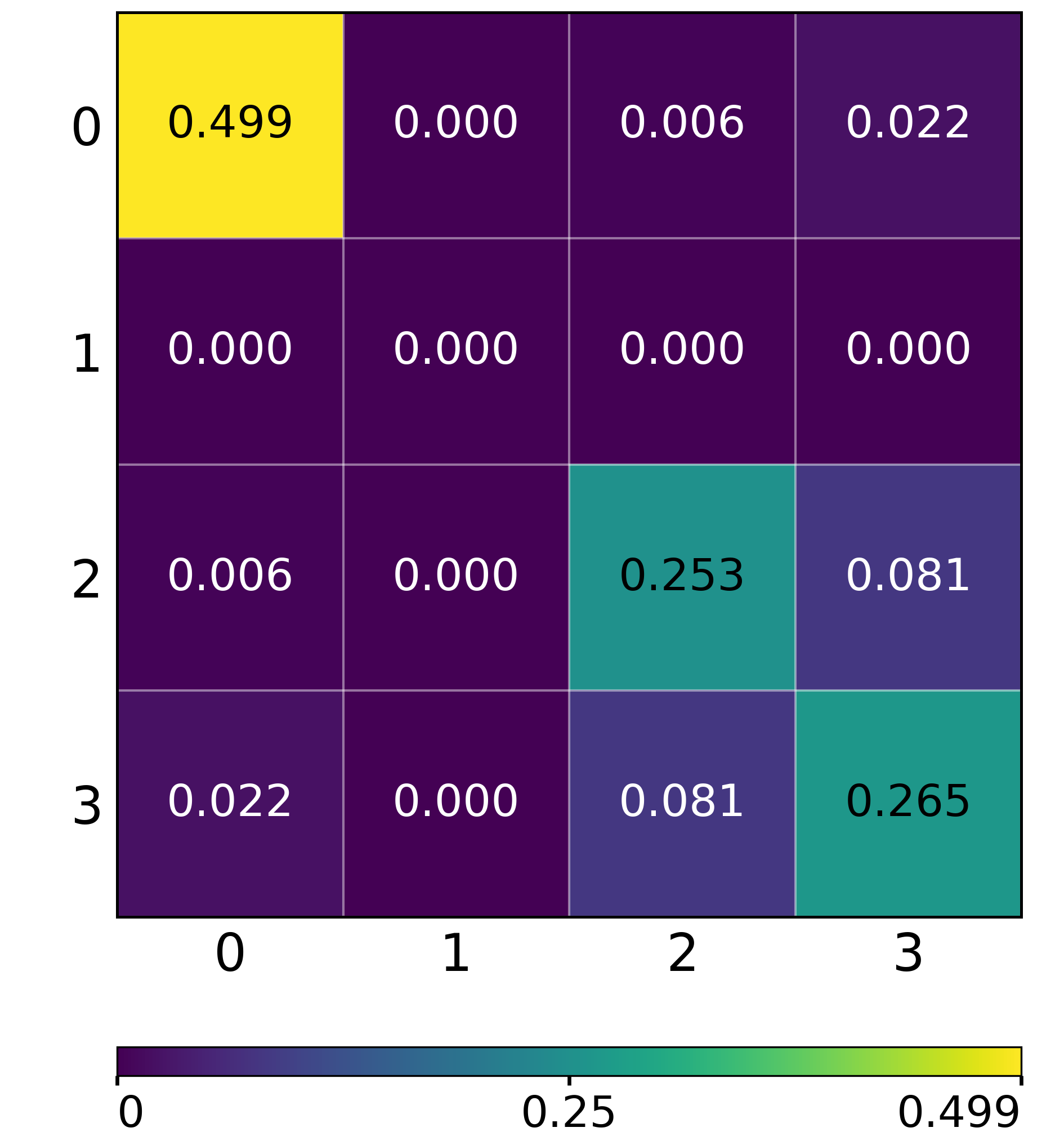}
\caption{CAZ score}
\end{subfigure}\hspace{0.04\linewidth}
\begin{subfigure}[t]{0.39\linewidth}
\includegraphics[width=\linewidth]{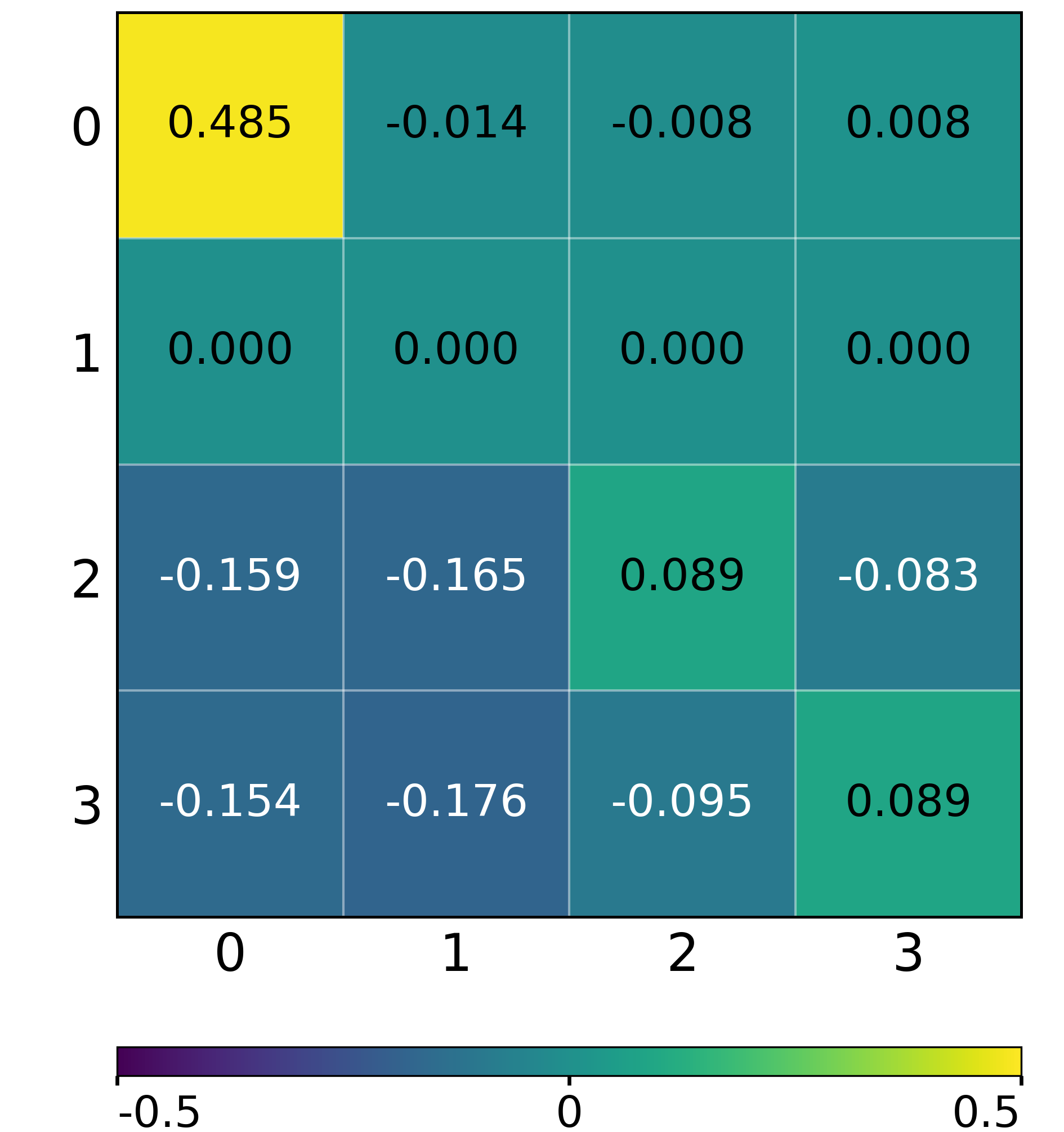}
\caption{CAZ payment}
\end{subfigure}
\caption{HANS score matrices $\mS$ (left) and expected payments $\mP_A$ with zero effort cost (right), with one mechanism in each row. Sources consist of 0~truth, 1~lexical overlap, 2~subsequence, and 3~constituent. CAZ conditions uniformly on the cheap sources, separately from the audit. Entries are raw scores (not normalized). The maximum raw scores are $S_{\max}=1.0000$ (Agreement), $0.5000$ (CA), $0.6931$ (Shannon MI), $0.2500$ (DMI), and $0.4992$ (CAZ).}
\label{fig:all_source_hans}
\end{figure}

The HANS panels use the same 30{,}000 instances as \cref{sec:experiments}, and payments use each mechanism's own strong-tolerance-optimal audit, which need not maximize IC tolerance. In HANS Agreement, all four self-scores equal~1, although the cheap sources agree less with truth; this distinguishes cheap coordination from a unilateral deviation. For both datasets, utilities are $U_A^\lambda=\mP_A-\lambda \ve_0\mathbf1^\top$ and $U_B^\lambda=\mP_B-\lambda\mathbf1\ve_0^\top$, with welfare $W^\lambda=U_A^\lambda+U_B^\lambda$, and Bob's payment matrix is the transpose of Alice's. HANS Agreement pays truth about $0.517$, the best cheap deviation against truth about $-0.183$, and the best cheap diagonal about $0.317$, so its unilateral and per-agent welfare tolerances are $0.70$ and $0.20$; the corresponding audit tolerances are in~\cref{tab:static-tolerances}.

\end{document}